\documentclass[a4paper,11pt]{article}
\usepackage{jheppub} 
\makeatletter
\def\@fpheader{}
\makeatother
\usepackage{units}
\usepackage{xcolor}
\usepackage{array}
\usepackage{graphicx}
\usepackage{subcaption}
\usepackage{longtable}
\usepackage{multicol}
\usepackage{multirow}
\usepackage{comment}
\usepackage{pdfpages}
\usepackage{graphicx}
\usepackage[normalem]{ulem}

\usepackage{amsmath}
\usepackage{amssymb}
\usepackage{bm}
\usepackage{slashed}
\usepackage{multirow} 

\usepackage{tikz}
\usetikzlibrary{arrows.meta,positioning,calc,decorations.markings}

\usetikzlibrary{decorations.pathmorphing}

\usepackage{booktabs}
\usepackage{tabularx}
\usepackage{ragged2e}

\usepackage{hyperref}

\newcommand{\dd}{\mathrm{d}}
\newcommand{\eV}{\ensuremath{\,\mathrm{eV}}}

\newcommand{\MeV}{\ensuremath{\,\mathrm{MeV}}}
\newcommand{\GeV}{\ensuremath{\,\mathrm{GeV}}}
\newcommand{\TeV}{\ensuremath{\,\mathrm{TeV}}}
\newcommand{\Z}[1]{\mathbb{Z}_{#1}}
\newcommand{\cms}{\,{\rm cm^3\,s^{-1}}}
\newcommand{\xn}{x_{95}}
\newcommand{\NRc}[1]{\overline{(N_{#1})^c}}

\usepackage{orcidlink}

\allowdisplaybreaks

\preprint{CETUP 2026-010}

\title{Neutrino-Dark Matter Interactions in Spikes: Matter Potential, Flavor Composition, and  Neutrino Mass}

\author[]{K.S.~Babu$^1$\orcidlink
{0000-0001-6147-5155},
}
\affiliation[1]{Department of Physics, Oklahoma State University, Stillwater, OK 74078, USA}
\emailAdd{babu@okstate.edu}

\author[]{Soumya Bonthu$^1$\orcidlink
{0009-0005-5899-6626},
}
\emailAdd{bsoumya@okstate.edu}

\author[]{P.~S.~Bhupal~Dev$^2$\orcidlink{0000-0003-4655-2866},
}
\affiliation[2]{Department of Physics and McDonnell Center for the Space Sciences, \\
Washington University, St.~Louis, MO 63130, USA}
\emailAdd{bdev@wustl.edu}

\author[]{Anil Thapa$^3$\orcidlink{0000-0003-4471-2336}
}
\affiliation[3]{Department of Physics, Lamar University, Beaumont, TX 77710, USA}
\emailAdd{athapa9@lamar.edu}

\abstract{ 
Coherent forward scattering of neutrinos propagating in a dark matter (DM) background can modify their flavor composition. This effect can be large for high-energy neutrinos from active galactic nuclei, which cross the dense DM spike expected around the central black hole. We derive general expressions for the neutrino matter potential and DM-dependent neutrino mass for the case of fermion, scalar and vector DM with an isotropic momentum distribution, interacting with  spin-$(0,\, \frac{1}{2},\, 1)$ messengers.  We then focus on Yukawa interactions of neutrinos with a dark sector consisting of a complex scalar and a Dirac fermion, with the lighter of the two identified as the DM. We constrain the couplings from cosmology, supernova 1987A,  NGC~1068 neutrino flux, direct detection, decays of mesons, $\tau$-lepton and $Z$ boson, and  from the $W^\pm$ boson mass measurements. We show that the DM spike around the black hole survives only if the DM is an asymmetric relic with an exactly conserved dark $U(1)$ quantum number. Under these conditions we find regions of parameter space where the neutrino flavor composition is modified at a level observable in future neutrino telescope data. Finally, we propose and analyze four radiative neutrino mass models wherein neutrino masses are induced through loop diagrams with dark sector particles, which are compatible with stable DM spikes.
}


\begin{document}

\maketitle

\section{Introduction}
\label{sec:intro}
The existence of dark matter (DM) (see e.g., Refs.~\cite{Bertone:2004pz, 
Planck:2018vyg,Cirelli:2024ssz}) and of nonzero neutrino masses~\cite{Super-Kamiokande:1998kpq,SNO:2002tuh} is firmly established, but the Standard Model (SM) explains neither. Since both neutrino mass and DM require physics beyond the SM, it is intriguing to consider the possibility that they have
a common origin. For instance, in some radiative neutrino mass models (for reviews see Refs.~\cite{Cai:2017jrq,Babu:2019mfe}), neutrino masses arise from loop diagrams involving dark sector particles, and  the same symmetry that keeps the lightest dark sector particle stable also forbids the tree-level neutrino mass terms. The best known example is the scotogenic model~\cite{Tao:1996vb, Ma:2006km}, where neutrinos couple directly to the DM, with a strength that can exceed that
of the weak interactions by several orders of magnitude~\cite{Babu:2025czb}. 

In this paper we show that such neutrino-DM interactions can generate a large matter
potential for neutrinos crossing a dense DM spike, as expected in astrophysical neutrino sources such as active
galactic nuclei (AGN), and that the effect of this potential can be observed in the flavor
composition of high-energy astrophysical neutrinos. We also show how the
conditions for the stability of the spikes may be linked to the origin of neutrino masses. Furthermore, we propose and analyze a new class of radiative neutrino mass models that preserve the stability of the DM spikes.

As the neutrino propagates in a DM background, it develops a potential which arises from coherent forward scattering of neutrinos on  DM, in analogy with the standard MSW effect arising from neutrino interactions with electrons and nuclei in ordinary matter~\cite{Wolfenstein:1977ue,Mikheyev:1985zog}. If the
neutrino-DM interaction depends on neutrino flavor, it will modify neutrino
oscillations~\cite{Nieves:2018vxl,Choi:2019zxy,Choi:2020ydp,Smirnov:2021zgn,Nieves:2022bsl,Salla:2022dxc}. The effect is negligible in the Galactic
halo unless the DM or the mediator is extremely light~\cite{deSalas:2016svi,Reynoso:2016hjr,Farzan:2018pnk,Salla:2022dxc,Arguelles:2024cjj}. For
a DM mass of 10~MeV and a Yukawa coupling of ${\cal O} (0.2)$, for example, the potential
becomes comparable to the vacuum oscillation term only at a DM density of order
$10^{18}~{\rm GeV\,cm^{-3}}$, which is more than 18 orders of magnitude above the local DM density
near the Sun.

Such high densities may, however, be reached around supermassive black holes,  whose adiabatic
growth at the centers of active galaxies can compress the surrounding DM into a spike profile~\cite{Gondolo:1999ef}. IceCube has found
evidence for TeV neutrinos from the active galaxy NGC~1068~\cite{IceCube:2022der}, which are
thought to be produced within 10 to 100 Schwarzschild radii of its central black
hole~\cite{Inoue:2019yfs,Murase:2022dog,Padovani:2024ibi}. There the spike density can reach
$3\times10^{18}~{\rm GeV\,cm^{-3}}$~\cite{Cline:2023tkp}, which could induce  a large and observable matter potential for neutrinos. The flavor composition of the high-energy neutrinos provides a robust
probe of this environment. For standard oscillations, the composition of neutrinos at detectors on Earth
is confined to a small region of the flavor triangle, regardless of  the composition
at the source~\cite{Learned:1994wg,Beacom:2003nh,Bustamante:2015waa}, and a departure from this region would signal new
physics~\cite{Arguelles:2015dca,Rasmussen:2017ert}.\footnote{Standard matter effects at the source can, in principle, also modify the
flavor-ratio predictions~\cite{Dev:2023znd}. However, these effects become
observable only for extremely large column densities,
$N_{\rm H}\gtrsim 10^{30}~{\rm cm}^{-2}$, orders of magnitude higher than the
value inferred for NGC 1068 from $X$-ray studies
($\sim 10^{25}~{\rm cm}^{-2}$)~\cite{Bauer:2014rla}.} Current IceCube data agree with standard
oscillations~\cite{IceCube:2025ole}, and future neutrino telescopes will improve the
precision several-fold~\cite{IceCube-Gen2:2020qha,Song:2020nfh,Bustamante:2026fxa}, thus offering a unique probe of the DM-induced matter effects. Recent studies have shown that DM spikes
can indeed lead to observable changes in the flavor composition of AGN neutrinos~\cite{Abbaslu:2026row,Tseng:2026evn,Dev:2026kqu,Choi:2026rps}, in addition
to attenuating their flux~\cite{Cline:2022qld,Ferrer:2022kei,Cline:2023tkp,Farzan:2026wek,Cline:2026stf}. However, these studies have been carried out with the neutrino-DM interactions taken as  phenomenological parameters. In contrast, in this paper we build a connection between such $\nu-{\rm DM}$  interactions and the origin of neutrino mass, which would enable testing neutrino mass models through $\nu-{\rm DM}$ interaction effects.

Establishing such a connection is challenging, as any signal would require the spike to survive until today, which is a strong
constraint on the DM properties. The interaction that generates the potential in a neutrino mass model also allows
the DM to annihilate into neutrinos and deplete the inner spike~\cite{Gondolo:1999ef,Shapiro:2016ypb}. At
the density quoted above, a 10~MeV thermal relic would annihilate within about
$10^5$~s, which is at least ten orders of magnitude less than the age of the spike. The spike can
survive if the DM is an asymmetric relic~\cite{Kaplan:2009ag,Petraki:2013wwa,Zurek:2013wia} with almost no
antiparticles left to annihilate with. The asymmetry must be protected
by an exactly conserved dark $U(1)$ quantum number, since even a tiny violation
regenerates antiparticles through oscillations~\cite{Buckley:2011ye,Cirelli:2011ac,Tulin:2012re}. The DM is then allowed to
be a complex scalar or a Dirac fermion, but not a real scalar or a Majorana
fermion. This requirement puts severe restrictions on the viable models of neutrino-DM interactions. In fact, most neutrino mass models that exist in the literature do not satisfy this constraint. Here we propose four new models of radiative neutrino masses arising through dark sector loops which are compatible with stable DM spikes.

We first derive the neutrino matter potential and the medium-induced neutrino mass for neutrino propagation in a DM background. We analyze different cases where the DM is a fermion (Dirac or Majorana), scalar (complex or real), or vector, with mediators being any one among spin-($0,\,\frac{1}{2},\,1)$ particles. 
Most earlier studies assumed the DM to be at rest, which, however, fails near the resonance
where the mediator is produced on shell~\cite{Nieves:2022bsl}. Our result holds for any
isotropic momentum distribution, including near the resonance and for
relativistic DM. We then apply the $\nu-{\rm DM}$ potential to a lepton portal framework in which the lepton doublets
couple to a gauge-singlet Dirac fermion and an inert $SU(2)_L$ scalar doublet.  An unbroken dark $U(1)$ symmetry is imposed on the couplings. The neutral
component of the doublet scalar mixes with a gauge singlet scalar~\cite{Farzan:2009ji,Kakizaki:2016dza}  which yields a
light complex scalar. The lighter of this complex scalar and the Dirac fermion is the DM, with the heavier one serving  as the mediator. This setup will be realized in all four of the new models of neutrino masses that we propose in this paper.
Related models of light DM were studied in
Refs.~\cite{Boehm:2006mi,Higuchi:2023kbt,Herms:2023cyy}. In our setup a single Yukawa coupling controls both the $\nu-{\rm DM}$ potential in
the spike and the DM annihilation in the early universe. It must be large enough to
remove the symmetric DM component, yet satisfy the bounds from various cosmological, astrophysical, and laboratory observations~\cite{Dev:2025tdv}.

We find allowed regions of parameters, for DM masses between about 10 and 110~MeV, where the
flavor composition shifts by more than the projected sensitivity of future
neutrino telescopes~\cite{Bustamante:2026fxa}. For normal mass ordering observable shifts arise for the case of complex scalar DM
coupled to $\nu_e$ or $\nu_\tau$, and for the Dirac fermion DM coupled to any one flavor. With a coupling of DM to $\nu_e$, a source that emits only
$\nu_\mu$ can yield a $\nu_e$ fraction on Earth of about $1/2$, compared to $1/5$ without the $\nu-{\rm DM}$ interactions.

Finally, we connect this signal to the origin of neutrino masses. In the minimal
scotogenic model the DM is its own antiparticle, so a light DM candidate with the
required coupling would deplete the spike. An approximate symmetry, as in
pseudo-Dirac DM~~\cite{Babu:2025czb}, does not avoid this conclusion. The spike survives only if the dark sector symmetry is practically an exact $U(1)$. This symmetry forbids the terms that generate the neutrino masses in the minimal scotogenic model, so the dark sector has to be extended. We construct four radiative models of this type, three with Majorana
neutrinos and one with Dirac neutrinos. 
In all four, the
coupling that changes the flavor composition also enters the neutrino mass
matrix, so a measured deviation in the flavor triangle could point to a common
origin of DM and neutrino masses.

The paper is organized as follows. In Section~\ref{sec:flavorstructure} we derive the potential of neutrinos in a DM background. Section~\ref{sec:interaction} introduces the lepton portal and its constraints. In Section~\ref{sec:allowed} we combine these constraints and identify the regions with an observable potential. Section~\ref{sec:models} gives the conditions for the survival of the spike and presents the neutrino mass models. In Section~\ref{sec:flavor} we compute the flavor composition at Earth for both orderings of the neutrino masses. We conclude in Section~\ref{sec:conclusion}. The detailed derivation of the neutrino potential from DM interaction is relegated to Appendix~\ref{app:potential}. 


\section{Neutrino matter potential/mass in a dark matter background}
\label{sec:flavorstructure}

It is well known that neutrinos propagating through a medium made of ordinary matter will acquire a matter potential from coherent forward scattering off of electrons and nuclei~\cite{Wolfenstein:1977ue}. A DM background has a similar effect on neutrino propagation, which can lead to either  a modified potential or a medium-dependent neutrino mass matrix, depending on the type of $\nu-{\rm DM}$ interactions. In this section we derive both contributions for a locally homogeneous and unpolarized DM medium, whose momentum distribution is isotropic in its rest frame but not necessarily thermal. We note that the DM momentum distribution is significant, as the neutrino coherent forward scattering in such a background can go through a resonance, in which case the approximate expressions for potentials usually given with the assumption that the cold DM is at rest fail.  The results derived here are valid even at resonant neutrino energies. 
We then turn to the neutrino-portal interactions, for a complex scalar DM as well as a Dirac fermion DM. We show that the potential they generate is a rank-one matrix in flavor space, for the case of a single DM and a single mediator. We use a notation where the neutrino and the background DM particle have four-momenta given respectively as 
\begin{equation}
k^\mu = (E_\nu, \vec{k}), ~~~ q^\mu = (E_q, \vec{q}),
\end{equation}
and we ignore the small neutrino masses in computing the medium effects so that $E_\nu = |\vec{k}|$.

\subsection{Neutrino coherent forward scattering and the effective Hamiltonian}\label{sec:scattering}
\begin{figure}[tbp]
\centering
\includegraphics[width=0.65\textwidth]{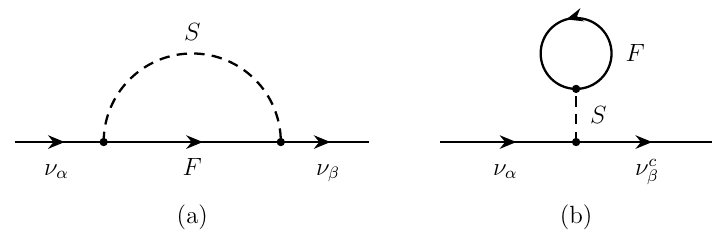}
\caption{One-loop neutrino self-energy in the DM background. (a) Loop of the $s$ and $u$-channels. Either $F$ or $S$ can be the DM, and the other is then the mediator. (b) Tadpole of the $t$-channel. A vector can replace the scalar $S$ in both diagrams, and the outgoing field in (b) is then $\nu_\beta$ instead of $\nu_\beta^c$.
}
\label{fig:selfenergy}
\end{figure}

Coherent forward scattering of neutrinos on a DM background, whether it shifts the neutrino energy or modifies the neutrino mass matrix, is described by the neutrino self-energy in the medium, $\Sigma_{\beta\alpha}(k)$, from which the vacuum contribution is subtracted. One-loop self-energy diagrams arising through the exchange of a fermion and scalar are shown in Fig.~\ref{fig:selfenergy}. 
The virtual scalar here may be replaced by a vector boson as well. 
For a left-handed neutrino of four-momentum $k^\mu$ in a medium with four-velocity $u^\mu$, where $u^\mu=(1,\vec 0)$ in the rest frame of the medium, the part of the self-energy that preserves the chirality has the general form~\cite{Weldon:1982bn,Notzold:1987ik}
\begin{equation}
\Sigma_{\beta\alpha}(k)=\left(a_{\beta\alpha}\,\slashed{k}+b_{\beta\alpha}\,\slashed{u}\right)P_L\,,
\label{eq:Sigmaform}
\end{equation}
where $a$ and $b$ are matrices in flavor space that depend on $k^2$ and $k\cdot u$. The neutrino energy follows from the pole of the propagator, $(\slashed{k} - \Sigma) \nu_L = 0$. To first order in the density the function $a$ only rescales the field, and the dispersion relation of a relativistic neutrino in the rest frame of the medium is $E_\nu = |\vec k| + \Re\, b$~\cite{Weldon:1982bn, Nieves:2018vxl}.  The matter potential is therefore obtained as
\begin{equation}
(V_\nu^{\rm DM})_{\beta\alpha}=\Re\,b_{\beta\alpha}=\frac{1}{2E_\nu}\,\Re\,{\rm Tr}\left[\slashed{k}\,\Sigma_{\beta\alpha}(k)\right],
\label{eq:SigmaV}
\end{equation}
where the trace is over the Dirac indices and is evaluated at $k^2=0$. Here $\Re b = (b+b^\dagger)/2$ is a Hermitian flavor matrix, which includes phases in the couplings. It is obtained from the principal value of the internal propagators. A scalar self-energy diagram (the tadpole diagram of Fig. \ref{fig:selfenergy}) instead changes the neutrino mass matrix by $\delta M_\nu$. We write the vacuum Majorana mass matrix as $M_\nu = U^* {\rm diag}(m_i) U^\dagger$, where $U$ is the lepton mixing matrix and $m_i$ are the neutrino masses. The relativistic flavor Hamiltonian is then \cite{Salla:2022dxc,Babu:2019iml}
\begin{equation}
    H_\nu = \frac{(M_\nu + \delta M_\nu)^\dagger(M_\nu + \delta M_\nu)}{2 E_\nu} + V_\nu^{\rm DM} \, .
    \label{eq:hamiltonian}
\end{equation}
For Dirac neutrinos with the mass term prescribed as $\bar\nu_L M_D \nu_R$ the product $M_D M_D^\dagger$ replaces $M_\nu^\dagger M_\nu$. To evaluate Eq.~\eqref{eq:SigmaV}, we sum the forward amplitude over the occupied states of the background. Consider a DM background species $b$ (the subscript $b$ signifies background) of mass $m$, which can be a fermion $\psi$, a scalar $\phi$ or a vector $B$ (see Table~\ref{tab:potentials}). Let $f_b(\vec{q})$ and $\bar f_b(\vec{q})$ be the particle and antiparticle occupations per spin state. Denoting $d_b$ as the number of spin states, the particle and antiparticle number densities are
\begin{equation}
    n_b = d_b \int \frac{\dd^3q}{(2\pi)^3}\, f_b(\vec q)\,, \qquad
    \bar n_b = d_b \int \frac{\dd^3q}{(2\pi)^3}\, \bar f_b(\vec q)\,, \qquad
    E_q = \sqrt{m^2 + |\vec q|^{\,2}}\,.
    \label{eq:densities}
\end{equation}
In the thermal equilibrium at a temperature $T$ the occupations are the Bose-Einstein and Fermi-Dirac distributions,
\begin{equation}
f_b(\vec q)=\frac{1}{e^{(E_q-\mu_b)/T}\mp1}\,,\qquad \bar f_b(\vec q)=\frac{1}{e^{(E_q+\mu_b)/T}\mp1}\,,
\label{eq:occupations}
\end{equation}
where the sign in front of the $1$ is negative for bosons and positive for fermions. The chemical potential $\mu_b$ enters with opposite signs for particles and antiparticles, so that a nonzero $\mu_b$ gives different densities $n_b$ and $\bar n_b$ in Eq.~\eqref{eq:densities}.

Let us now consider a general topology with a vertex that joins the neutrino and a background field of mass $m$ to a mediator $X$ of mass $M > m$, and define 
\begin{equation}
    \Delta = M^2 - m^2 \, .
\end{equation}
Every interaction in the $s$ and $u$-channels of Table~\ref{tab:potentials} has the form
\begin{equation}
  \mathcal{L}_{\rm int} =  -g_\alpha\bar\nu_\alpha\Gamma X b+\text{h.c.} \, ,
  \label{eq:gen_int}
\end{equation}
where $\Gamma=P_R$ if one of the two fields is a scalar and the other a fermion, and $\Gamma=\gamma^\mu P_L$ if one of them is a vector, whose Lorentz index is contracted with $\gamma^\mu$. The particles of the background contribute in the $u$-channel and its antiparticles in the $s$-channel. For a scalar DM target and a fermion mediator, for example, the chiral projection removes the mediator mass from the numerator, which is then $\slashed{k} \mp \slashed{q}$. In the trace of Eq.~\eqref{eq:SigmaV} the term $\slashed{k}$ vanishes at $k^2=0$ and the term $\slashed{q}$ gives $2 k \cdot q$. The surviving numerators therefore change sign under $q^\mu \to -q^\mu$. Together with the denominators $(k \mp q)^2 - M^2 = -(\Delta \pm 2k\cdot q)$, this gives a common integral over target momenta \cite{Nieves:2018vxl,Nieves:2022bsl}
\begin{equation}
\mathcal{I}_b[f_b,\bar f_b;\Delta]={\rm PV}\!\int\frac{\dd^3q}{(2\pi)^3}\,\frac{k\cdot q}{2E_qE_\nu}\left[\frac{f_b(\vec q)}{\Delta+2k\cdot q}-\frac{\bar f_b(\vec q)}{\Delta-2k\cdot q}\right],
\label{eq:Ib}
\end{equation}
where PV denotes the Cauchy principal value. For an isotropic gas the occupations depend only on $q = |\vec q|$, and the angular integration can be readily performed,  yielding
\begin{align}
  {\cal I}_b [f_b,\bar f_b;\Delta] &= \frac{1}{8\pi^2 E_\nu}\int_0^\infty \dd q\,\frac{q^2}{E_q}
  \big[f_b(q)\,h_+(q) + \bar f_b(q)\,h_-(q)\big], \label{eq:Ib_iso} \\
  \qquad
  h_\pm(q) &= 1 - \frac{\Delta}{4E_\nu q}
  \ln\left|\frac{\Delta \pm 2E_\nu E_q + 2E_\nu q}
                 {\Delta \pm 2E_\nu E_q - 2E_\nu q}\right|.
\label{eq:hpm}
\end{align}
This holds for any target velocity. If the pole of the $s$-channel lies within the angular range, the absolute value in $h_-$ retains only the dispersive part. The absorptive part damps the neutrino flux \cite{Nieves:2022bsl}. We include it in Section~\ref{sec:propagation}.  For a self-conjugate target, $\bar f_b = f_b$. 

Equation~\eqref{eq:Ib} follows from the real-time formalism of finite temperature field theory~\cite{Weldon:1982bn,Notzold:1987ik,Nieves:2018vxl}, in which the medium adds to the propagator of the DM a term proportional to $\delta(q^2-m^2)$ (see Eq.~\eqref{eq:Smed}). Before the integration over $q^0$ the loop integral is
\begin{equation}
\mathcal I_b=\frac{1}{E_\nu}\,{\rm PV}\!\int\!\frac{\dd^4q}{(2\pi)^3}\,\delta(q^2-m^2)\left[\Theta(q^0)\,f_b(\vec q)+\Theta(-q^0)\,\bar f_b(-\vec q)\right]\frac{k\cdot q}{\Delta+2k\cdot q}\,.
\label{eq:Ib_delta}
\end{equation}
The delta function places the DM on shell at $q^0=\pm E_q$ with the weight $1/(2E_q)$. The root $q^0=E_q$ gives the particle term of Eq.~\eqref{eq:Ib}, and the root $q^0=-E_q$ gives the antiparticle term after the substitution $\vec q\to-\vec q$. Equation~\eqref{eq:Ib_iso} then follows from the angular integration.

For nonrelativistic DM we expand Eq.~\eqref{eq:Ib} in the DM velocity. The leading term follows with $E_q \to m$ and $k\cdot q \to mE_\nu$, and the remaining integrals give the number densities of Eq.~\eqref{eq:densities},
\begin{equation}
  {\cal I}_b^{\rm cold}[n_b,\bar n_b;\Delta] = \frac{1}{2d_b}
  \left[\frac{n_b}{\Delta + 2mE_\nu} - \frac{\bar n_b}{\Delta - 2mE_\nu}\right].
  \label{eq:Ib_cold}
\end{equation}
We refer to Eq.~\eqref{eq:Ib_cold} as the `cold non-resonant limit'. Its second term diverges at the pole of the $s$-channel, 
\begin{align}
  E_\nu=E_{\rm res}\equiv \frac{\Delta}{2m} \, ,  \label{eq:res}
\end{align}
whereas Eq.~\eqref{eq:Ib_iso} is finite there for any smooth momentum distribution. The cold limit is thus not valid near the pole, however small the DM velocities are. For an isotropic distribution with mean squared velocity $\langle v^2\rangle$ it holds for $|E_\nu-E_{\rm res}|\gg\langle v^2\rangle^{1/2}E_{\rm res}$ (see Eq.~\eqref{eq:coldnext}). Closer to the pole one must use Eq.~\eqref{eq:Ib_iso}. Well below the pole, $2mE_\nu \ll \Delta$, the leading term $(n_b - \bar n_b)/(2d_b\Delta)$ cancels in a charge-symmetric gas. The potential is then set by the next term, which grows with $E_\nu$.

The mediator can instead couple to two neutrinos at one vertex and to the dark matter at the other. It then carries the momentum transfer, which vanishes in forward scattering ($t$-channel), and its propagator reduces to a constant. A scalar mediator shifts the neutrino mass matrix in Eq.~\eqref{eq:hamiltonian}~\cite{Babu:2019iml} (see Appendix~\ref{app:potential} for more details). A vector mediator gives a potential that is independent of the neutrino energy and proportional to $n_b-\bar n_b$~\cite{Nieves:2018vxl,Salla:2022dxc}, so that it vanishes when particles and antiparticles are equally abundant. 

Table~\ref{tab:potentials} lists the result for each combination of DM and mediator, and Appendix~\ref{app:potential} gives the derivation. In the $s$ and $u$-channels the mediator has the opposite statistics to the background. Every entry is then proportional to $\mathcal{I}_b[f_b,\bar f_b;\Delta]$, so it depends on the full momentum distribution and on $E_\nu$. For a real DM background both channels sample the same population. The leading $1/\Delta$ term then cancels, and below the pole the potential grows linearly with $E_\nu$. In the $t$-channel only the density of the DM enters.

Note that the standard MSW matter potential arising through charged-current $W$ exchange~\cite{Wolfenstein:1977ue,Mikheyev:1985zog} can be obtained from our general result for the Dirac fermion DM and vector mediator in the $s$-channel case (2nd row of Table~\ref{tab:potentials}),  with the identification of $\psi$ as the electron and $X$ as the $W$ boson. Specifically, with the  substitutions $n_b= n_e$, $\bar{n}_b=0$, $m_X= m_W^2$, $d_b=2$ and $C_{\beta\alpha}= g_2^2/2$, we have ${\cal I}_e^{\rm cold} \simeq n_e/(4 m_W^2)$ from Eq.~\eqref{eq:Ib_cold}, leading to $V_\nu^e=\sqrt 2 G_Fn_e$~\cite{Notzold:1987ik, 
Pal:1989xs}. Here $G_F/\sqrt 2=g_2^2/(8m_W^2)$ is the Fermi constant, where $g_2$ is the $SU(2)_L$ gauge coupling. In a similar fashion, the matter-dependent neutrino mass can also be obtained from our general analysis by replacing the Dirac fermion DM with electrons or nucleons~\cite{Ge:2018uhz,Smirnov:2019cae,
Babu:2019iml}.

\subsection{Neutrino portal with a complex scalar and a Dirac fermion}
\label{sec:portal}

We now turn to the effective interaction that we study in the rest of the paper. A gauge-singlet Dirac fermion $F$ and a complex scalar $S_1$ couple to the left-handed neutrinos through
\begin{equation}
\mathcal{L}_{\nu FS}=-Y_\ell\,\bar\nu_\ell P_RF\,S_1^*+{\rm h.c.} ,
\label{eq:portal}
\end{equation}
with the sum over the flavors $\ell = e, \mu, \tau$. Either particle $F$ or $S_1$ can be the DM, and the other is the mediator. Both carry the same charge under a dark $U(1)$, and the neutrinos carry none. For a DM mass $m$ and a heavier mediator of mass $M$, a neutrino or an antineutrino can put the mediator on shell in the $s$-channel. The potential then has a pole at the energy $E_{\rm res}$ of Eq.~\eqref{eq:res}. 

\paragraph{Complex scalar dark matter.} Figure~\ref{fig:selfenergy} (a) shows the one-loop self-energy for DM $S_1$ coupled through $F$. The DM enters through the density-dependent part of the $S_1$ propagator, 
which puts the scalar on shell at $q^0=\pm E_q$. The two roots correspond to the $s$ and $u$-channels. Since Eq.~\eqref{eq:portal} contains $S_1^*$, the particles $S_1$ scatter neutrinos in the $s$-channel and the antiparticles $S_1^*$ in the $u$-channel. The potential is the complex-$\phi$ entry of Table~\ref{tab:potentials} with $\phi=S_1^*$, $C_{\beta\alpha}=Y_\beta Y_\alpha^*$ and $\Delta=\Delta_F\equiv m_F^2-m_{S_1}^2$. In the cold limit we can write the neutrino potential as a matrix in flavor space given as
\begin{equation}
\begin{aligned}
V_\nu^{\rm DM}&=\frac{Y\,Y^\dagger}{2}\left[\frac{n_{S_1}}{2m_{S_1}E_\nu-\Delta_F}+\frac{n_{S_1^*}}{2m_{S_1}E_\nu+\Delta_F}\right],\\
V_{\bar\nu}^{\rm DM}&=\frac{(Y\,Y^\dagger)^T}{2}\left[\frac{n_{S_1}}{2m_{S_1}E_\nu+\Delta_F}+\frac{n_{S_1^*}}{2m_{S_1}E_\nu-\Delta_F}\right],
\end{aligned}
\label{eq:VSgeneral}
\end{equation}
where $V_{\bar\nu}^{\rm DM}$ is the energy shift of antineutrinos. For an asymmetric relic, $n_{S_1}=\rho_{S_1}/m_{S_1}$ and $n_{S_1^*}=0$, only the first term in each line survives. Neutrinos then see the pole and antineutrinos do not. Below the pole the two have opposite signs. Far above it, $E_\nu\gg E_{\rm res}$, both approach $Y\,Y^\dagger\rho_{S_1}/(4m_{S_1}^2E_\nu)$, with $Y\,Y^\dagger\to(Y\,Y^\dagger)^T$ for antineutrinos.
A symmetric relic gives the same limit, since the limit depends only on the total density. For a general momentum distribution our result agrees with Ref.~\cite{Nieves:2022bsl}, and in the cold limit with Ref.~\cite{Choi:2020ydp}.

\paragraph{Fermion dark matter.} For a Dirac fermion $F$ coupled through $S_1$, the potential is the entry of Table~\ref{tab:potentials} for a Dirac $\psi$ and a scalar $S_1$, with $\Delta=m_{S_1}^2-m_F^2$ and $d_F=2$. In the cold limit,
\begin{equation}
\begin{aligned}
V_\nu^{\rm DM}&=\frac{Y\,Y^\dagger}{4}\left[\frac{n_F}{\Delta+2m_FE_\nu}-\frac{n_{\bar F}}{\Delta-2m_FE_\nu}\right],\\
V_{\bar\nu}^{\rm DM}&=\frac{(Y\,Y^\dagger)^T}{4}\left[\frac{n_F}{2m_FE_\nu-\Delta}+\frac{n_{\bar F}}{\Delta+2m_FE_\nu}\right].
\end{aligned}
\label{eq:VFgeneral}
\end{equation}
Particles $F$ scatter neutrinos only in the $u$-channel and antineutrinos only in the $s$-channel, where the pole lies. Antiparticles $\bar F$ do the opposite. For an asymmetric relic, $n_F=\rho_F/m_F$ and $n_{\bar F}=0$, only the first term in each line of Eq.~\eqref{eq:VFgeneral} survives. Antineutrinos now see the pole and neutrinos do not. Far above the pole both give $Y\,Y^\dagger\rho_F/(8m_F^2E_\nu)$, with $Y\,Y^\dagger\to(Y\,Y^\dagger)^T$ for antineutrinos. This limit is half of the scalar result at equal coupling, mass and density, because only one of the two spin states of $F$ couples to the left-handed neutrino. 

\begin{figure}[tbp]
\centering
\includegraphics[width=0.66\textwidth]{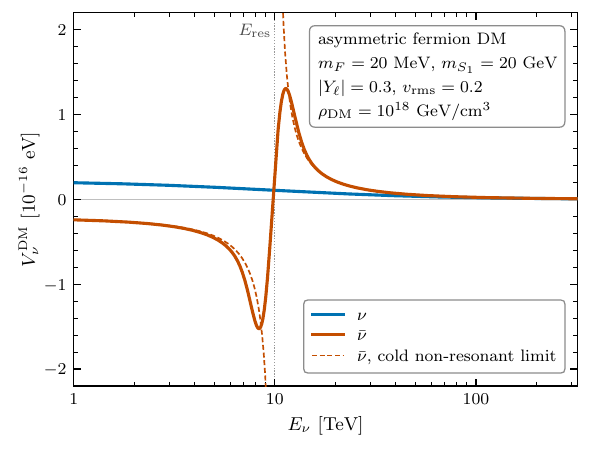}
\caption{Potentials of neutrinos (blue) and antineutrinos (orange) in a background of DM particles $F$ with  $m_F=20\MeV$, mediator mass $m_{S_1}=20\GeV$, a Yukawa coupling of $|Y_\ell|=0.3$ to one flavor and a DM density of $\rho_{\rm DM}=10^{18}\GeV\,{\rm cm^{-3}}$. Solid curves show the full result of Eqs.~\eqref{eq:Ib_iso} and~\eqref{eq:hpm} for a Maxwell-Boltzmann distribution of the DM momenta, $f_F\propto e^{-E_q/T}$, with the root-mean-square speed $v_{\rm rms}=0.2\,c$. The dashed curve shows the cold limit for antineutrinos (Eq.~\eqref{eq:Ib_cold}). The dotted line marks the resonance energy $E_{\rm res}$ of Eq.~\eqref{eq:res}.}
\label{fig:potential}
\end{figure}

Figure~\ref{fig:potential} shows this potential for an asymmetric relic and a heavy mediator, for which the pole lies at the energies of astrophysical neutrinos. Far below the pole the exchange of $S_1$ is a contact interaction, like the exchange of the $W$ boson between neutrinos and electrons in ordinary matter~\cite{Wolfenstein:1977ue}. For one flavor the potential is
\begin{equation}
V_\nu^{\rm DM}=-V_{\bar\nu}^{\rm DM}=\frac{|Y_\ell|^2\,n_F}{4\,m_{S_1}^2}\,.
\label{eq:Vcontact}
\end{equation}
Near the pole the potential of the antineutrinos grows and changes its sign. The cold limit diverges there, whereas the motion of the DM broadens the pole over a fractional width of the order of the DM speed and keeps the potential finite. The decay width of the mediator is much smaller than this broadening, and we neglect it here. Above the pole neutrinos and antineutrinos have potentials of the same sign, which fall as $1/E_\nu$. The term that drives the oscillation in vacuum falls in the same way, so that the mixing at a given density no longer depends on the energy. For a symmetric relic of the same density neutrinos and antineutrinos have the same potential. It vanishes far below the pole and has the same limit far above it. 

\paragraph{Flavor structure.} In the $s$- and $u$-channel entries of Table~\ref{tab:potentials} the flavor dependence sits only in $C_{\beta\alpha}=Y_\beta Y_\alpha^*$. For one DM species coupled through one mediator the potential is therefore a rank-one matrix,
\begin{equation}
V_\nu^{\rm DM}=x_\nu\,\frac{\Delta m^2_{31}}{2E_\nu}\,n\,n^\dagger,\qquad n=\frac{Y}{|Y|}\,,\qquad |Y|^2=\sum_\ell|Y_\ell|^2,
\label{eq:rankone}
\end{equation}
where $x_\nu$ measures the potential of neutrinos in units of the atmospheric oscillation frequency, and $x_{\bar \nu}$ that of antineutrinos. This holds also if all three flavors couple to the DM, because their couplings form one vector $Y$ in flavor space. The rank is higher only if a second dark field couples through a vector that is not parallel to $Y$. An asymmetric relic has $x_\nu=x_-$ and $x_{\bar\nu}=x_+$ for scalar DM, and $x_\nu=x_+$ and $x_{\bar\nu}=x_-$ for fermion DM, with
\begin{equation}
\begin{gathered}
x_\pm=x_0\left\langle\frac{m}{E_q}\,\frac{E'_\nu}{E'_\nu\pm E_{\rm res}}\right\rangle,\qquad E'_\nu=\frac{k\cdot q}{m}\,,\\[4pt]
x_0=\frac{|Y|^2\rho_{S_1}}{2m_{S_1}^2\,\Delta m^2_{31}}\ \ \text{(complex scalar)},\qquad
x_0=\frac{|Y|^2\rho_F}{4m_F^2\,\Delta m^2_{31}}\ \ \text{(Dirac fermion)}.
\end{gathered}
\label{eq:xdef}
\end{equation}
Here $E'_\nu$ is the neutrino energy in the rest frame of the DM particle. The bracket denotes the average over the DM momentum $\vec q$, taken as a principal value at the pole. For DM at rest it gives $x_\pm=x_0E_\nu/(E_\nu\pm E_{\rm res})$, in agreement with Eqs.~\eqref{eq:VSgeneral} and~\eqref{eq:VFgeneral}. Far above the pole $x_\pm\to x_0\,\langle m/E_q\rangle\simeq x_0$.

All of these quantities are proportional to the local DM density. We state the size of a potential by the value of $x_0$ at the radius $r_0$ where the neutrinos are produced (Section~\ref{sec:spike}). The DM acts only on the flavor combination $n$ in the Hamiltonian of Eq.~\eqref{eq:hamiltonian}. A coupling to a single flavor $\ell$ gives $n\,n^\dagger=\Pi_\ell$, the projector on that flavor, which is the case we study in Sections~\ref{sec:interaction} and~\ref{sec:flavor}. The potential then grows with $|Y_\ell|$ and falls with the DM mass, and the next step is to find out how large the coupling can be.

\begin{table}[p]
\centering
{\scriptsize
\renewcommand{\arraystretch}{1.1}
\setlength{\tabcolsep}{4pt}
\newcolumntype{L}[1]{>{\raggedright\arraybackslash\rule{0pt}{3.3ex}}p{#1}<{\rule[-1.7ex]{0pt}{0pt}}}
\begin{tabular}{|L{2.6cm}|L{3.85cm}|L{3.75cm}|L{3.65cm}|}
\hline\hline
\bfseries Background;\newline mediator & \bfseries\boldmath Interaction $\mathcal{L}_{\rm int}$ & \bfseries\boldmath Momentum-averaged $(V_\nu^{\rm DM})_{\beta\alpha}$ or $\delta M_\nu$ & \bfseries Cold non-resonant limit \\
\hline
\multicolumn{4}{|l|}{\textbf{Fermion background} ($d_\psi=2$)}\\
\hline
\underline{Dirac $\psi$}; \mbox{scalar $S$}\newline ($s,u$ channels) &
$-g_\alpha\bar\nu_\alpha P_R\psi S+{\rm h.c.}$ &
$C_{\beta\alpha}\,\mathcal{I}_\psi[f_\psi,\bar f_\psi;\Delta]$ &
$C_{\beta\alpha}\,\mathcal{I}_\psi^{\rm cold}[n_\psi,\bar n_\psi;\Delta]$ \\
\hline
\underline{Dirac $\psi$}; \mbox{vector $X^\mu$}\newline ($s,u$ channels) &
$-g_\alpha\bar\nu_\alpha\gamma^\mu P_L\psi X_\mu+{\rm h.c.}$ &
$C_{\beta\alpha}\,(2+m_\psi^2/m_X^2)$\newline$\times\mathcal{I}_\psi[f_\psi,\bar f_\psi;\Delta]$ &
$C_{\beta\alpha}\,(2+m_\psi^2/m_X^2)$\newline$\times\mathcal{I}_\psi^{\rm cold}[n_\psi,\bar n_\psi;\Delta]$ \\
\hline
\underline{Dirac $\psi$}; \mbox{scalar $S$}\newline ($t$ channel) &
$-\tfrac12\,S\,\overline{\nu^c_\beta}\,(y_S)_{\beta\alpha}P_L\nu_\alpha+{\rm h.c.}$\newline$-\,h_\psi S\bar\psi\psi$ &
$(\delta M_\nu)_{\beta\alpha}=-\dfrac{(y_S)_{\beta\alpha}h_\psi m_\psi}{m_S^2}\,\mathcal{I}_\psi^+[f_\psi,\bar f_\psi]$ &
$(\delta M_\nu)_{\beta\alpha}=-\dfrac{(y_S)_{\beta\alpha}h_\psi}{m_S^2}\,(n_\psi+\bar n_\psi)$ \\
\hline
\underline{Dirac $\psi$}; \mbox{vector $X^\mu$}\newline ($t$ channel) &
$-X_\mu\bar\nu_\beta(G_\nu)_{\beta\alpha}\gamma^\mu P_L\nu_\alpha$\newline$-\,g_\psi X_\mu\bar\psi\gamma^\mu\psi$ &
$\dfrac{(G_\nu)_{\beta\alpha}\,g_\psi}{m_X^2}\,(n_\psi-\bar n_\psi)$ &
$\dfrac{(G_\nu)_{\beta\alpha}\,g_\psi}{m_X^2}\,(n_\psi-\bar n_\psi)$ \\
\hline\hline
\multicolumn{4}{|l|}{\textbf{Scalar background} ($d_\phi=1$)}\\
\hline
\underline{Complex $\phi$}; \mbox{fermion $F$}\newline ($s,u$ channels) &
$-g_\alpha\bar\nu_\alpha P_RF\phi+{\rm h.c.}$ &
$C_{\beta\alpha}\,\mathcal{I}_\phi[f_\phi,\bar f_\phi;\Delta]$ &
$C_{\beta\alpha}\,\mathcal{I}_\phi^{\rm cold}[n_\phi,\bar n_\phi;\Delta]$ \\
\hline
\underline{Real $\phi$}; \mbox{fermion $F$}\newline ($s,u$ channels) &
$-g_\alpha\bar\nu_\alpha P_RF\phi+{\rm h.c.}$ &
$C_{\beta\alpha}\,\mathcal{I}_\phi[f_\phi,f_\phi;\Delta]$ &
$C_{\beta\alpha}\,\mathcal{I}_\phi^{\rm cold}[n_\phi,n_\phi;\Delta]$\newline$=C_{\beta\alpha}\,\dfrac{2n_\phi m_\phi E_\nu}{4m_\phi^2E_\nu^2-\Delta^2}$ \\
\hline
\underline{Scalar $\phi$}; \mbox{scalar $S$}\newline ($t$ channel) &
$-\tfrac12\,S\,\overline{\nu^c_\beta}\,(y_S)_{\beta\alpha}P_L\nu_\alpha+{\rm h.c.}$\newline
Complex: $-\kappa_\phi S\phi^\dagger\phi$\newline Real: $-\kappa_\phi S\phi^2/2$ &
$(\delta M_\nu)_{\beta\alpha}=-\dfrac{(y_S)_{\beta\alpha}\kappa_\phi}{2m_S^2}\,\mathcal{I}_\phi^+[f_\phi,\bar f_\phi]$ &
$(\delta M_\nu)_{\beta\alpha}=-\dfrac{(y_S)_{\beta\alpha}\kappa_\phi}{2m_S^2m_\phi}\,(n_\phi+\bar n_\phi)$  \\
\hline
\underline{Scalar $\phi$}; \mbox{vector $X^\mu$}\newline ($t$ channel) &
$-X_\mu\bar\nu_\beta(G_\nu)_{\beta\alpha}\gamma^\mu P_L\nu_\alpha$\newline
Complex: $-g_\phi X_\mu\,i\phi^\dagger\overleftrightarrow{\partial^\mu}\phi$\newline
Real: no number current &
Complex: $\dfrac{(G_\nu)_{\beta\alpha}\,g_\phi}{m_X^2}\,(n_\phi-\bar n_\phi)$\newline Real: $0$ &
Complex: $\dfrac{(G_\nu)_{\beta\alpha}\,g_\phi}{m_X^2}\,(n_\phi-\bar n_\phi)$\newline Real: $0$ \\
\hline\hline
\multicolumn{4}{|l|}{\textbf{Vector background} ($d_B=3$)}\\
\hline
\underline{Complex $B^\mu$}; \mbox{fermion $F$}\newline ($s,u$ channels) &
$-g_\alpha\bar\nu_\alpha\gamma^\mu P_LFB_\mu+{\rm h.c.}$ &
$C_{\beta\alpha}\,(2+m_F^2/m_B^2)$\newline$\times\mathcal{I}_B[f_B,\bar f_B;\Delta]$\newline
$-\,C_{\beta\alpha}\,\dfrac{n_B-\bar n_B}{6m_B^2}$ &
$C_{\beta\alpha}\,(2+m_F^2/m_B^2)$\newline$\times\mathcal{I}_B^{\rm cold}[n_B,\bar n_B;\Delta]$\newline
$-\,C_{\beta\alpha}\,\dfrac{n_B-\bar n_B}{6m_B^2}$ \\
\hline
\underline{Real $B^\mu$}; \mbox{fermion $F$}\newline ($s,u$ channels) &
$-g_\alpha\bar\nu_\alpha\gamma^\mu P_LFB_\mu+{\rm h.c.}$ &
$C_{\beta\alpha}\,(2+m_F^2/m_B^2)$\newline$\times\mathcal{I}_B[f_B,f_B;\Delta]$ &
$C_{\beta\alpha}\,(2+m_F^2/m_B^2)$\newline$\times\dfrac{2n_Bm_BE_\nu}{3\,(4m_B^2E_\nu^2-\Delta^2)}$ \\
\hline
\underline{Vector $B^\mu$}; \mbox{scalar $S$}\newline ($t$ channel) &
$-\tfrac12\,S\,\overline{\nu^c_\beta}\,(y_S)_{\beta\alpha}P_L\nu_\alpha+{\rm h.c.}$\newline
Complex: $-\kappa_B SB_\mu^\dagger B^\mu$\newline Real: $-\kappa_B SB_\mu B^\mu/2$ &
$(\delta M_\nu)_{\beta\alpha}=+\dfrac{(y_S)_{\beta\alpha}\kappa_B}{2m_S^2}\,\mathcal{I}_B^+[f_B,\bar f_B]$ &
$(\delta M_\nu)_{\beta\alpha}=+\dfrac{(y_S)_{\beta\alpha}\kappa_B}{2m_S^2m_B}\,(n_B+\bar n_B)$  \\
\hline
\underline{Vector $B^\mu$}; \mbox{vector $X^\mu$}\newline ($t$ channel) &
$-X_\mu\bar\nu_\beta(G_\nu)_{\beta\alpha}\gamma^\mu P_L\nu_\alpha$\newline
Complex: $-g_BX_\mu J_B^\mu$\newline Real: no number current &
Complex: $\dfrac{(G_\nu)_{\beta\alpha}\,g_B}{m_X^2}\,(n_B-\bar n_B)$\newline Real: $0$ &
Complex: $\dfrac{(G_\nu)_{\beta\alpha}\,g_B}{m_X^2}\,(n_B-\bar n_B)$\newline Real: $0$ \\
\hline\hline
\end{tabular}
}
\caption{Neutrino matter effects in an isotropic and unpolarized DM background. Entries without a prefix are the potential $(V_\nu^{\rm DM})_{\beta\alpha}$ of Eq.~\eqref{eq:hamiltonian}. Entries marked $(\delta M_\nu)_{\beta\alpha}$ shift the neutrino mass matrix in the same equation. The interaction column gives both vertices of the exchange, with a sum over repeated flavor indices. Here $C_{\beta\alpha}=g_\beta g_\alpha^*$ and $\Delta=M^2-m^2$, with $M$ and $m$ being the masses of the mediator and DM, respectively. The index of a mass names the corresponding particle, for example $\Delta = m_S^2 - m_\psi^2$ in case of Dirac fermion DM $\psi$ and scalar mediator $S$. The functions $\mathcal{I}_b$, $\mathcal{I}_b^{\rm cold}$ and $\mathcal{I}_b^+$ are given in Eqs.~\eqref{eq:Ib_iso}, \eqref{eq:Ib_cold} and \eqref{eq:Iplus}. The cold non-resonant limit holds away from the pole of the $s$-channel. For a real field, $\bar f_b=\bar n_b=0$ in $\mathcal{I}_b^+$. The case of Majorana fermion follows from the Dirac entries of the $s$ and $u$-channels with $\bar f_\psi = f_\psi$.}
\label{tab:potentials}
\end{table}


\section{The lepton-portal interaction and its constraints}
\label{sec:interaction}

Gauge invariance ties Eq.~\eqref{eq:portal} to the charged leptons and to a scalar doublet, and this connection makes the interaction testable. In this section we introduce the minimal model that contains Eq.~\eqref{eq:portal} and determine how large the couplings $Y_\ell$ can be. The singlet fermion $F$ must then couple to the lepton doublet through a scalar doublet. The simplest choice is the inert doublet $\eta$ of the scotogenic model~\cite{Tao:1996vb,Ma:2006km}, with the coupling $y_\ell\overline{L_\ell}\tilde\eta F_R$, where $\tilde\eta=i\sigma_2\eta^*,$ $L_\ell=(\nu_{\ell},\ell)_L^T$ and $\sigma_2$ is the second Pauli matrix. The neutral component $\eta^0$ of the doublet cannot itself be the light scalar $S_1$. A complex $\eta^0$ much lighter than $m_Z/2$ would add about half a neutrino species to the invisible width of the $Z$ and is ruled out by LEP (see Section~\ref{sec:Zwidth}). 

The oblique parameters limit the splitting between $\eta^0$ and the charged component $H^\pm$~\cite{Barbieri:2006dq,Babu:2025czb}, so a light complex $\eta^0$ would also require $H^\pm$ below its LEP limit. Ref.~\cite{Babu:2025czb} avoids these bounds by making only one component of $\eta^0$ light. A large quartic coupling $\lambda_5(H^\dagger\eta)^2$ splits $\eta^0$ into two real fields, and the $Z$ couples the light field only to the heavy one. This splitting is not compatible with the existence of a DM spike. A real scalar DM particle is its own antiparticle, so the DM annihilates and the inner spike is depleted. For fermion DM the real scalar is the mediator. Since $\lambda_5$ violates the dark $U(1)$ by two units, its exchange allows the annihilation $FF\to\nu\nu$, which depletes the spike as well. We therefore keep $\eta^0$ complex and nearly degenerate with $H^\pm$, and add a complex singlet $s$ that mixes with it\footnote{The light scalar can also be a mixture of two dark doublets with opposite dark $U(1)$ charge $D$, without a singlet. This is Model D of Section~\ref{sec:modelD}.}. The light scalar $S_1$ is then mostly singlet and couples to the neutrinos only through its small doublet component.

The new fields and their quantum numbers are
\begin{equation}
F\sim(\mathbf1,\mathbf1)_0\,,\qquad s\sim(\mathbf1,\mathbf1)_0\,,\qquad\eta\sim(\mathbf1,\mathbf2)_{1/2}\,,
\label{eq:fields}
\end{equation}
where the brackets give the representation under $SU(3)_c\times SU(2)_L$ and the subscript is the hypercharge. All three fields carry one unit of an exactly conserved dark $U(1)$ charge $D$, under which the SM fields are neutral. We impose a global $U(1)_D$. For these fields its subgroup $\Z{n}$ with $n\geq 5$ allows the same renormalizable interactions (see Section~\ref{sec:requirements}). The Lagrangian contains
\begin{equation}
-\mathcal{L}\supset y_\ell\,\overline{L_\ell}\,\tilde\eta\,F_R+m_F\,\overline{F_L}F_R+{\rm h.c.}+V(H,\eta,s),
\label{eq:Lportal}
\end{equation}
with the scalar potential 
\begin{align}
V={}&\mu_H^2|H|^2+\mu_\eta^2|\eta|^2+\mu_s^2|s|^2+\lambda_1|H|^4+\lambda_2|\eta|^4+\lambda_s|s|^4\nonumber\\
&+\lambda_3|H|^2|\eta|^2+\lambda_4|H^\dagger\eta|^2+\lambda_{Hs}|H|^2|s|^2+\lambda_{\eta s}|\eta|^2|s|^2\nonumber\\
&+(\mu\,s^*H^\dagger\eta+{\rm h.c.}).
\label{eq:scalarpotential}
\end{align}
The conservation of $D$ forbids the term $\lambda_5(H^\dagger\eta)^2$, so $\eta^0$ and $s$ can remain complex fields. We write the doublets as
\begin{equation}
H=\begin{pmatrix}G^+\\(v+h+iG^0)/\sqrt2\end{pmatrix},\qquad
\eta=\begin{pmatrix}H^+\\\eta^0\end{pmatrix},
\label{eq:doublets}
\end{equation}
with $v\simeq 246.2\GeV$ being the standard electroweak vacuum expectation value (VEV), and choose the phase of $s$ such that $\mu$ is real and negative. After electroweak symmetry breaking the trilinear term $\mu\,s^*H^\dagger\eta$ mixes $s$ and $\eta^0$. In the basis $(s,\eta^0)$ their mass matrix is
\begin{equation}
\mathcal{M}^2=\begin{pmatrix}m_s^2&\mu v/\sqrt2\\\mu v/\sqrt2&m_{\eta^0}^2\end{pmatrix}.
\label{eq:masses}
\end{equation}
Its diagonal entries and the mass of $H^\pm$ are
\begin{align}
m_s^2&=\mu_s^2+\frac{\lambda_{Hs}v^2}{2}\,,\label{eq:ms}\\
m_{\eta^0}^2&=\mu_\eta^2+\frac{(\lambda_3+\lambda_4)v^2}{2}\,,\label{eq:meta}\\
m_{H^\pm}^2&=\mu_\eta^2+\frac{\lambda_3v^2}{2}\,.\label{eq:mHpm}
\end{align}
The eigenstates of $\mathcal M^2$ are the light $S_1$ and the heavy $S_2$ defined as
\begin{align}
S_1&=c_\theta\,s+s_\theta\,\eta^0\,,\label{eq:S1}\\
S_2&=-s_\theta\,s+c_\theta\,\eta^0\,,\label{eq:S2}
\end{align}
with $s_\theta\equiv\sin\theta$ and $c_\theta\equiv\cos\theta$. The mixing angle is given by
\begin{equation}
\tan2\theta=\frac{\sqrt2\,\mu v}{m_s^2-m_{\eta^0}^2}\,.
\label{eq:mixing}
\end{equation} 
In terms of the mass eigenstates the Yukawa coupling of Eq.~\eqref{eq:Lportal} then becomes
\begin{equation}
-\mathcal{L}\supset Y_\ell\,\overline{\nu_{\ell L}}\,F_R\,S_1^*+c_\theta\,y_\ell\,\overline{\nu_{\ell L}}\,F_R\,S_2^*-y_\ell\,\overline{\ell_{L}}\,F_R\,H^-+{\rm h.c.},
\label{eq:Ymix}
\end{equation}
where $Y_\ell\equiv s_\theta\,y_\ell$. The first term is the interaction of Eq.~\eqref{eq:portal}, with a coupling reduced by the mixing. The heavy states $S_2$ and $H^\pm$ couple with larger couplings $c_\theta y_\ell$ and $y_\ell$, respectively.

We consider two cases. In the first, $S_1$ is the DM and $F$ the mediator, with $m_F>m_{S_1}$. In the second, $F$ is the DM and $S_1$ the mediator, with $m_{S_1}>m_F$. We also take only one coupling $Y_\ell$ to be nonzero at a time. The free parameters of the model are then
\begin{equation}
    \{ Y_\ell,\ m_{S_1},\ m_F,\ s_\theta,\ m_{S_2},\ m_{H^\pm} \} \, ,
\end{equation} 
together with the couplings of $S_1$ to the SM Higgs boson. We take $m_{S_2}=m_{H^\pm}=600\GeV$ and $s_\theta=0.2$ as our benchmark unless stated otherwise. The perturbativity condition $|y_\ell|<\sqrt{4\pi}$ then requires $|Y_\ell|<0.71$.


\subsection{Relic abundance of asymmetric dark matter}
\label{sec:thermal}

As discussed in the introduction, the spike survives only if the antiparticles of the DM have disappeared. We assume that the DM particles carry an excess over their  antiparticles.\footnote{Such an excess can be generated in many ways, see Refs.~\cite{Kaplan:2009ag,Petraki:2013wwa,Zurek:2013wia}. } The observed DM relic density \mbox{$\Omega h^2=0.12$}~\cite{Planck:2018vyg} fixes this excess, and the annihilation through the portal only has to remove the symmetric part. This gives a lower limit on the coupling.

For complex scalar DM the annihilation $S_1S_1^*\to\nu_\ell\bar\nu_\ell$ proceeds with $F$ in the $t$-channel, and for Dirac fermion DM the annihilation $F\bar F\to\nu_\ell\bar\nu_\ell$ proceeds with $S_1$ in the $t$-channel. For a DM mass $m$ and a mediator mass $M$ the cross sections are \cite{Dev:2025tdv}
\begin{align}
\sigma(\hat s)&=\frac{|Y_\ell|^4}{16\pi\hat s\,\beta^2}\left[A\ln\frac{A+\beta}{A-\beta}-2\beta\right]&&\text{(complex scalar DM)},
\label{eq:sigmaann}\\
\sigma(\hat s)&=\frac{|Y_\ell|^4}{64\pi\hat s\,\beta^2}\left[\beta\left(1+\frac{(A-1)^2}{A^2-\beta^2}\right)-(A-1)\ln\frac{A+\beta}{A-\beta}\right]&&\text{(fermion DM)},
\label{eq:sigmaannF}
\end{align}
where $\hat s$ is the squared center-of-mass energy, $\beta=\sqrt{1-4m^2/\hat s}$ is the velocity of the DM particle in that frame and $A=1+2(M^2-m^2)/\hat s$. The fermion cross section is averaged over the spins. Near threshold~\cite{Bai:2014osa,Olivares-DelCampo:2017feq},
\begin{align}
\sigma v_{\rm rel}&=\frac{|Y_\ell|^4\,m^2\,v_{\rm rel}^2}{48\pi\,(m^2+M^2)^2}+O(v_{\rm rel}^4)&&\text{(complex scalar DM)},
\label{eq:dwave}\\
\sigma v_{\rm rel}&=\frac{|Y_\ell|^4\,m^2}{32\pi\,(m^2+M^2)^2}+O(v_{\rm rel}^2)&&\text{(fermion DM)} ,
\label{eq:svF}
\end{align}
where $v_{\rm rel} = 2 \beta$ is the relative speed of the two DM particles in the center-of-mass frame. For scalar DM the chiral coupling removes the $s$ wave for massless neutrinos, while for fermion DM the $s$ wave is present. Since $D$ is conserved, the channel $FF\to\nu\nu$ is absent.

We average the full cross sections over the thermal distribution~\cite{Gondolo:1990dk} and solve the Boltzmann equations for the yields of particles and antiparticles~\cite{Graesser:2011wi,Iminniyaz:2011yp}, with the entropy density of the SM plasma from Ref.~\cite{Borsanyi:2016ksw}. Light DM freezes out after the neutrinos have decoupled from the plasma, which we treat as instantaneous at the temperature $T_{\rm dec}=2.3\MeV$. The dark states then share the temperature of the neutrinos and pass their entropy to them. The relic density is~\cite{Iminniyaz:2011yp}
\begin{equation}
\Omega h^2=2.744\times10^8\,\frac{m}{\rm GeV}\,\mathcal Y_\infty\,,
\label{eq:omeganum}
\end{equation}
where $\mathcal Y_\infty$ is the final ratio of the number density of particles and antiparticles together to the entropy density. We include the entropy that the dark states pass to the neutrinos, which raises $\Omega h^2$ by at most $3\%$ for the DM masses that we consider.

We define the relic line as the smallest $|Y_\ell|$ for which the remaining antiparticles are at most $1\%$ of the particles. For a mediator much heavier than the DM, the cross sections of Eqs.~\eqref{eq:dwave} and~\eqref{eq:svF} fall as the fourth power of the mass ratio, and the relic line rises in proportion to this ratio. The mediator can therefore not be much heavier than the DM. We use mediators with a mass 12 to 40 times that of the DM.


\subsection{Constraints from the effective number of neutrinos}
\label{sec:bbn}

Light DM gives the largest potential, but cosmology limits how light it can be. If the DM is in chemical equilibrium with the neutrinos when they decouple, its later annihilation heats the neutrinos and not the photons~\cite{Serpico:2004nm,Boehm:2013jpa}. This raises the effective number of neutrino species $N_{\rm eff}$. For an instantaneous decoupling at $T_{\rm dec}$ the entropy of the dark states goes to the neutrinos alone, and~\cite{Boehm:2013jpa}
\begin{equation}
\Delta N_{\rm eff}\simeq3\left\{\left[1+\frac{g_{*s}^{\rm dark}(T_{\rm dec})}{21/4}\right]^{4/3}-1\right\}.
\label{eq:neffentropy}
\end{equation}
Here $21/4$ counts the entropy degrees of freedom of the three neutrino flavors, and $g_{*s}^{\rm dark}$ counts those of $S_1$ and $S_1^*$ for scalar DM and of the four states of $F$ and $\bar F$ for fermion DM.

The CMB data of Planck, ACT and SPT, combined with those of DESI, give $N_{\rm eff}=3.01\pm0.11$~\cite{Goldstein:2026iuu}. With the gradual decoupling of the neutrinos~\cite{Escudero:2018mvt} we find that this requires $m_{S_1}\gtrsim10\MeV$ and $m_F\gtrsim13\MeV$ at $2\sigma$. We call these values the $N_{\rm eff}$ limits. The limit is stronger for the fermion, because a Dirac fermion has four degrees of freedom and a complex scalar two. The earlier limits from the light elements and the Planck data are somewhat weaker~\cite{Sabti:2021reh}. The $N_{\rm eff}$ limits hold on the relic lines, where the DM is in equilibrium with the neutrinos at $T_{\rm dec}$ by a wide margin.

\subsection{Constraints from meson decays}
\label{sec:meson}

\begin{figure}[tbp]
  \centering
  \includegraphics[width=\textwidth]{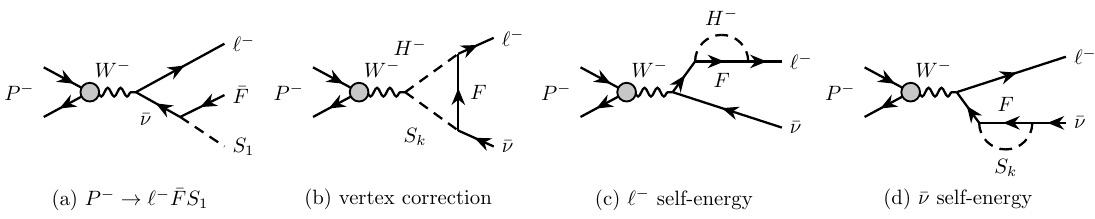}
  \caption{Leptonic decays of a charged pseudoscalar meson at order $|y_\ell|^2$.
Diagram (a) is the three-body decay $P^-\to\ell^-\bar FS_1$. Diagrams (b) to (d) are the one-loop corrections to $P^-\to\ell^-\bar\nu$ from the $W\ell\nu$ vertex and from the self-energies of the charged lepton and the neutrino, with $S_k=S_1,S_2$. A three-body diagram in which the $W^-$ turns into $H^-S_1$ is suppressed by $m_P^2/m_{H^\pm}^2$ and is not shown.}
  \label{fig:mesondiagrams}
\end{figure}

The coupling $Y_\ell$ acts on neutrinos, which leave no trace in most laboratory experiments. It can still be tested through the charged lepton that is produced together with the neutrino. The leptonic decays of charged pseudoscalar mesons $P$ are well suited for this test, because the ratios of their rates are measured precisely and the SM predicts them with very small uncertainties~\cite{Cirigliano:2007xi}. The coupling changes these decays in the two ways shown in Fig.~\ref{fig:mesondiagrams}. It corrects the rate of the two-body decay $P^-\to\ell^-\bar\nu$ at one loop. It also opens the three-body decay $P^-\to\ell^-\bar FS_1$, in which the virtual antineutrino turns into the dark pair $\bar FS_1$.
With the loop correction, the width of the two-body decay is
\begin{equation}
 \Gamma(P^-\to\ell^-\bar\nu)=\frac{G_F^2f_P^2|V_{qq'}|^2m_Pm_\ell^2}{8\pi}\left(1-\frac{m_\ell^2}{m_P^2}\right)^2\left(1+2\delta_\ell\right),
 \label{eq:mesonSM}
\end{equation}
where $f_P$ is the meson decay constant, $V_{qq'}$ the relevant element of the Cabibbo-Kobayashi-Maskawa (CKM) matrix and $\delta_\ell$ the finite sum of the diagrams (b) to (d)~\cite{Okawa:2025sak}. The contribution of a neutral scalar vanishes when it is degenerate with $H^\pm$, as the Ward identity of the $W$ current at zero momentum transfer requires. For $m_{S_2}=m_{H^\pm}$ only $S_1$ therefore contributes, through $Y_\ell$, and the larger coupling $c_\theta y_\ell$ of $S_2$ drops out. For $m_{S_1},m_F\ll m_{H^\pm}$ the result of Ref.~\cite{Okawa:2025sak} reduces to
\begin{align}
 2\delta_\ell&\simeq-\frac{|Y_\ell|^2}{32\pi^2}\,\mathcal{B}\,,\label{eq:mesonvirtual}\\
 \mathcal{B}&=\ln\frac{m_{H^\pm}^2}{m_F^2}-\frac{m_F^2-2m_{S_1}^2}{m_F^2-m_{S_1}^2}-\frac{m_{S_1}^2(2m_F^2-m_{S_1}^2)}{(m_F^2-m_{S_1}^2)^2}\ln\frac{m_F^2}{m_{S_1}^2}\,.
 \label{eq:calB}
\end{align}
The function $\mathcal{B}$ depends only logarithmically on the masses. It tends to $\ln(m_{H^\pm}^2/m_F^2)-1$ for $m_F\gg m_{S_1}$ and to $\ln(m_{H^\pm}^2/m_{S_1}^2)-2$ for $m_{S_1}\gg m_F$, so a heavier mediator gives a smaller correction. The same function enters the $\tau$ decays, the $W$ mass and CKM unitarity discussed below.

The three-body decay, diagram (a) of Fig.~\ref{fig:mesondiagrams}, is open for $m_F+m_{S_1}<m_P-m_\ell$. The dark pair escapes detection, and its invariant mass is the missing mass $M_{\rm miss}$ of the event. The width of the decay is an integral over this mass~\cite{Okawa:2025sak},
\begin{equation}
\begin{aligned}
 \Gamma(P^-\to\ell^-\bar FS_1)={}&\frac{|Y_\ell|^2G_F^2f_P^2|V_{qq'}|^2}{256\pi^3m_P^3}
 \int_{(m_F+m_{S_1})^2}^{(m_P-m_\ell)^2}\frac{\dd M_{\rm miss}^2}{M_{\rm miss}^6}
 \\
 &\times\sqrt{\lambda\big(m_P^2,m_\ell^2,M_{\rm miss}^2\big)\,\lambda\big(M_{\rm miss}^2,m_F^2,m_{S_1}^2\big)}\\
 &\times\big(M_{\rm miss}^2+m_F^2-m_{S_1}^2\big)\Big[m_P^2\big(M_{\rm miss}^2+m_\ell^2\big)-\big(M_{\rm miss}^2-m_\ell^2\big)^2\Big],
\end{aligned}
 \label{eq:mesonreal}
\end{equation}
with $\lambda(a,b,c)=(a-b-c)^2-4bc$.
The two-body decay is helicity suppressed by the factor $m_\ell^2$ in Eq.~\eqref{eq:mesonSM}. The three-body decay does not have this suppression, because the antineutrino is off shell, and its width in Eq.~\eqref{eq:mesonreal} stays finite for $m_\ell\to0$. It is therefore most important for $\ell=e$. The mass of the mediator sets its threshold. For heavier dark states only the loop correction remains.

The loop correction is tested by the ratio of the rates into two lepton flavors, in which $f_P$ and $V_{qq'}$ cancel. A measurement of $P^-\to\ell^-\bar\nu$ also counts the fraction $\varepsilon_{\rm sel}$ of the three-body decays that pass its event selection. The measured ratio is then
\begin{align}
 R^P_{\ell/\ell'}\equiv\frac{\Gamma(P^-\to\ell^-\bar\nu)}{\Gamma(P^-\to\ell^{\prime-}\bar\nu)}
 &=R^{P,\rm SM}_{\ell/\ell'}\left(1+\Delta_\ell-\Delta_{\ell'}\right),
 \label{eq:mesonratio}\\
 \Delta_\ell&=2\delta_\ell+\varepsilon_{\rm sel}\,\frac{\Gamma(P^-\to\ell^-\bar FS_1)}{\Gamma(P^-\to\ell^-\bar\nu)}\,.
 \label{eq:Deltal}
\end{align}
The SM predicts $R^{\pi,\rm SM}_{e/\mu}=1.2352(1)\times10^{-4}$ and $R^{K,\rm SM}_{e/\mu}=2.477(1)\times10^{-5}$~\cite{Cirigliano:2007xi}. We exclude couplings that move a ratio  more than two standard deviations from the measurement; see Table~\ref{tab:mesoninputs}. The two terms of Eq.~\eqref{eq:Deltal} have opposite signs and can cancel, and the experiments do not quote $\varepsilon_{\rm sel}$ for these decays. We therefore use a ratio only where this cancellation is impossible or where the event selection fixes $\varepsilon_{\rm sel}$. For $Y_\mu$ the loop correction in the kaon ratio is larger than the three-body term for any $\varepsilon_{\rm sel}$. For $Y_e$ this holds only close to the threshold of the three-body decay. At smaller DM masses we use the NA62 measurement of $R^K_{e/\mu}$~\cite{NA62:2012lny} where all three-body events have $M_{\rm miss}>200\MeV$. These events lie far outside its selection, so that $\varepsilon_{\rm sel}=0$. The ratios of the $D$ and $D_s$ mesons~\cite{BESIII:2024vlt,BESIII:2026zkt} exclude only couplings that are not perturbative.

\begin{table}[tbp]
 \centering
 \small
 \renewcommand{\arraystretch}{1.25}
 \setlength{\tabcolsep}{6pt}
 \begin{tabular}{|l|c|}
 \hline\hline
 \bfseries Observable & \bfseries Measured \\
 \hline
\multirow{2}{*}{$R^\pi_{e/\mu}$} & $1.2327(23)\times10^{-4}$ (average)~\cite{ParticleDataGroup:2026mpi} \\
 & $1.2344(30)\times10^{-4}$ (PIENU)~\cite{PiENu:2015seu} \\ \hline
\multirow{2}{*}{ $R^K_{e/\mu}$} & $2.488(9)\times10^{-5}$ (average)~\cite{ParticleDataGroup:2026mpi} \\
 & $2.488(10)\times10^{-5}$ (NA62)~\cite{NA62:2012lny} \\ \hline
 $K^+\to e^++{\rm inv.}$ & $144\MeV <M_{\rm miss}<462\MeV$~\cite{NA62:2020mcv} \\
 $K^+\to\mu^++{\rm inv.}$ & $316\MeV <M_{\rm miss}<385\MeV$~\cite{NA62:2021bji} \\
 \hline\hline
 \end{tabular}
 \caption{Measurements used for the meson decay bounds. For the kaon decays with missing mass we give the range of the search. We use the averages of the ratios, and the values of the single experiments where their event selection matters.}
 \label{tab:mesoninputs}
\end{table}

Where the three-body decay is open, dedicated searches are more sensitive. The NA62 searches for $K^+$ decays into a charged lepton and invisible particles test it directly~\cite{NA62:2020mcv,NA62:2021bji}. At fixed $M_{\rm miss}$ the lepton in $K^+\to\ell^+FS_1^*$ has the kinematics of a decay to a heavy neutral lepton of that mass. We therefore use the NA62 acceptance and resolution for that decay and fit the signal together with the background to the published spectra. We exclude couplings more than two standard deviations above the best fit. For electrons we also require that the signal alone does not exceed the data in any bin by more than two standard deviations, and for muons we include the NA62 limits on the number of signal events. The bounds vary rapidly with the mass, because the threshold of the signal moves across the bins of the spectra. In Figs.~\ref{fig:allowed} and~\ref{fig:fermion_allowed} we therefore draw smooth curves that lie on or above them at every mass.

For the pion decay $\pi^+\to e^+FS_1^*$ we use the PIENU search for $\pi^+\to e^+\nu X$ with an invisible particle $X$~\cite{PIENU:2021clt}. We apply its limit at the mass of $X$ for which the positron has the same mean energy as in our decay, and correct for the remaining difference in the shape of the spectrum. The NA62 search for $\pi^+\to e^+N$~\cite{NA62:2025csa} is weaker, because its background fit absorbs most of a broad three-body spectrum.

\subsection{Lepton flavor universality in \texorpdfstring{$\tau$}{tau} decays}
\label{sec:taulfu}

A coupling $Y_\ell$ changes every leptonic decay $\ell_a^-\to\ell_b^-\bar\nu_b\nu_a$ in which $\nu_\ell$ is one of the two neutrinos. It does so in the same two ways as for the meson decays, through the one-loop correction to the $W\ell\nu_\ell$ vertex and through real emission, in which the off-shell $\nu_\ell$ turns into the dark pair~\cite{Brdar:2020nbj,Okawa:2025sak}. The decays of the $\tau$ are therefore sensitive to all three couplings, while muon decay, which we discuss in Section~\ref{sec:mw}, is sensitive only to $Y_e$ and $Y_\mu$. We begin with $Y_\tau$, which affects both leptonic decays of the $\tau$. The width of $\tau^-\to\ell^-\bar\nu_\ell\nu_\tau$, with $\ell=e,\mu$, then changes by the fraction
\begin{equation}
 \Delta_{\tau\ell}=2\delta_\tau+\frac{\Gamma(\tau^-\to\ell^-\bar\nu_\ell FS_1^*)}{\Gamma(\tau^-\to\ell^-\bar\nu_\ell\nu_\tau)},
 \label{eq:taushift}
\end{equation}
where $\delta_\tau$ is given by Eq.~\eqref{eq:mesonvirtual}. In the four-body decay the $FS_1^*$ pair, of invariant mass squared $\hat s$, acts as a left-handed neutral fermion of mass $\sqrt{\hat s}$, so that
\begin{align}
 \frac{\Gamma(\tau^-\to\ell^-\bar\nu_\ell FS_1^*)}{\Gamma(\tau^-\to\ell^-\bar\nu_\ell\nu_\tau)}
 &=\frac{|Y_\tau|^2}{16\pi^2}\int_{(m_F+m_{S_1})^2}^{(m_\tau-m_\ell)^2}\frac{\dd\hat s}{\hat s}\;\frac{\hat s+m_F^2-m_{S_1}^2}{2\hat s}
 \frac{\lambda^{1/2}(\hat s,m_F^2,m_{S_1}^2)}{\hat s}\;\mathcal{F}\Big(\frac{\hat s}{m_\tau^2}\Big),
 \label{eq:taureal}
\end{align}
with $\mathcal{F}(u)=1-8u+8u^3-u^4-12u^2\ln u$ for $m_\ell\to0$~\cite{Shrock:1981wq,Pich:2013lsa}. We count every such decay as $\tau\to\ell\nu\bar\nu$, which weakens the bound. For $m_F+m_{S_1}\ll m_\tau\ll m_{H^\pm}$ the logarithms of the dark masses cancel, and
\begin{equation}
 \Delta_{\tau\ell}\simeq-\frac{|Y_\tau|^2}{32\pi^2}\left(\ln\frac{m_{H^\pm}^2}{m_\tau^2}+\frac{25}{12}\right).
 \label{eq:tauclosed}
\end{equation}
The coupling thus reduces the leptonic width, by an amount that does not depend on the masses of the light dark states.

The $\tau$ decays determine the ratios of the $W$ couplings to the charged leptons~\cite{HeavyFlavorAveragingGroupHFLAV:2024ctg},
\begin{align}
 g_\tau/g_\mu&=1.0016\pm0.0014,\nonumber\\
 g_\tau/g_e&=1.0018\pm0.0014,\label{eq:hflav}\\
 g_\mu/g_e&=1.0002\pm0.0011.\nonumber
\end{align}
With $Y_\tau$ alone, $g_\tau/g_\mu=1+\Delta_{\tau e}/2$ and $g_\tau/g_e=1+\Delta_{\tau\mu}/2$, because the first ratio follows from $\tau\to e\nu\bar\nu$ and the second from $\tau\to\mu\nu\bar\nu$~\cite{Pich:2013lsa}. Both measured ratios lie slightly above one, whereas $Y_\tau$ lowers them. We therefore combine them, with their correlation of $0.67$, into a CL$_s$ limit at $95\%$ confidence~\cite{Read:2002hq}, which reduces the influence of such a fluctuation of the data. This gives
\begin{equation}
 -\Delta_{\tau\ell}<3.3\times10^{-3}.
 \label{eq:taubound}
\end{equation}
Once the emission of the dark pair is closed only the smaller loop correction of Eq.~\eqref{eq:mesonvirtual} remains, and the bound on $|Y_\tau|$ weakens.

The couplings $Y_e$ and $Y_\mu$ act on the antineutrino $\bar\nu_\ell$ instead of the $\nu_\tau$. A coupling $Y_e$ therefore changes only the decay $\tau\to e\nu\bar\nu$, and $Y_\mu$ changes only $\tau\to\mu\nu\bar\nu$. The fractional change of the width follows from Eqs.~\eqref{eq:taushift} and~\eqref{eq:taureal} with $Y_\tau$ replaced by $Y_e$ or $Y_\mu$. It is tested by the ratio $g_\mu/g_e$ in Eq.~\eqref{eq:hflav}, for which $g_\mu/g_e=1+(\Delta_{\tau\mu}-\Delta_{\tau e})/2$. 
Since $\Delta_{\tau\ell}$ is negative, $Y_e$ raises this ratio and $Y_\mu$ lowers it. At two standard deviations the data allow $-\Delta_{\tau e}<4.8\times10^{-3}$ and $-\Delta_{\tau\mu}<4.0\times10^{-3}$. The resulting bounds are weaker than those from the $W$ mass in Section~\ref{sec:mw}. Figures~\ref{fig:allowed} and~\ref{fig:fermion_allowed} show both.

\subsection{Constraints from the \texorpdfstring{$W$}{W} mass and CKM unitarity}
\label{sec:mw}

A coupling $Y_e$ or $Y_\mu$ also changes the rate of muon decay, from which the Fermi constant is determined. Every prediction that takes this constant as input therefore shifts~\cite{Coutinho:2019aiy,Crivellin:2020lzu}. The fractional change $\Delta_\mu$ of the rate follows from Eqs.~\eqref{eq:taushift} and~\eqref{eq:taureal} with the $\tau$ replaced by the muon and $Y_\tau$ by $Y_e$ or $Y_\mu$. For $m_F+m_{S_1}>m_\mu-m_e$ the emission of the dark pair is closed, and $\Delta_\mu=2\delta_\ell$ is given by Eq.~\eqref{eq:mesonvirtual}. The bounds of this section therefore remain when the dark states are too heavy to be emitted. The constant extracted from the rate is
\begin{equation}
 G_\mu=G_F\left(1+\frac{\Delta_\mu}{2}\right),
 \label{eq:Gmu}
\end{equation}
which is smaller than its value without the correction, $G_F=1/(\sqrt2\,v^2)$. We consider the $W$ mass and the unitarity of the first row of the CKM matrix.

The $W$ mass, predicted from $\alpha$, $G_\mu$ and $m_Z$, shifts by~\cite{Peskin:1991sw,ParticleDataGroup:2026mpi}
\begin{equation}
 \frac{\delta m_W}{m_W}=-\frac{s_W^2}{c_W^2-s_W^2}\,\frac{\Delta_\mu}{4}+\frac{\alpha}{2(c_W^2-s_W^2)}\left(c_W^2\,T-\frac{S}{2}\right),
 \label{eq:dmw}
\end{equation}
with $c_W^2=1-s_W^2=m_W^2/m_Z^2$. The oblique parameters $S$ and $T$~\cite{Peskin:1990zt,Peskin:1991sw} describe the contribution of the dark scalars to the self-energies of the gauge bosons~\cite{Grimus:2008nb}. They would vanish for degenerate heavy states without mixing. With the mixing and $m_{S_2}=m_{H^\pm}\gg m_{S_1}$ the dominant term is
\begin{equation}
 T\simeq\frac{s_\theta^4\,m_{H^\pm}^2}{16\pi s_W^2m_W^2}\,.
 \label{eq:Tmix}
\end{equation}
Since $\Delta_\mu<0$, both terms of Eq.~\eqref{eq:dmw} raise $m_W$. The measured mass, $m_W=80362.5\pm7.7~\mathrm{MeV}$, is the world average of the results from LEP2, the D0 experiment at the Tevatron, ATLAS, CMS and LHCb~\cite{ParticleDataGroup:2026mpi}.\footnote{We have not included the anomalous CDF measurement of the $W$ mass~\cite{CDF:2022hxs}, which is incompatible with the other measurements, including the latest one from CMS~\cite{CMS:2024lrd}.} It lies $5.5~\mathrm{MeV}$ above the value of the electroweak fit, $80357\pm6~\mathrm{MeV}$~\cite{ParticleDataGroup:2026mpi}. At two standard deviations this difference allows an upward shift of $25~\mathrm{MeV}$. The oblique parameters take $4~\mathrm{MeV}$ of it at the benchmark, and the rest requires
\begin{equation}
 -\Delta_\mu<2.6\times10^{-3},\qquad|Y_\ell|<0.90\,\mathcal{B}^{-1/2},
 \label{eq:mwbound}
\end{equation}
where the second inequality follows from Eq.~\eqref{eq:mesonvirtual}. Without a Yukawa coupling the mixing alone requires $s_\theta<0.32$.

For $Y_\mu$ the CKM matrix gives a stronger bound. The elements $V_{ud}$ and $V_{us}$ are extracted from $\beta$ and kaon decays with $G_\mu$ as input. They come out too large, because $G_\mu$ is smaller than $G_F$, and the first row then seems to violate unitarity by
\begin{equation}
 \Delta_{\rm CKM}\equiv|V_{ud}|^2+|V_{us}|^2+|V_{ub}|^2-1\simeq-\Delta_\mu\,.
 \label{eq:ckmsum}
\end{equation}
For $Y_e$ this shift nearly cancels, because $\beta$ decay slows down in the same way as muon decay~\cite{Crivellin:2020lzu}. A coupling $Y_\mu$ makes $\Delta_{\rm CKM}$ positive, whereas the measured value is negative, $\Delta_{\rm CKM}^{\rm exp}=-0.0016\pm0.0007$~\cite{ParticleDataGroup:2026mpi}. This deficit of $2.3$ standard deviations is known as the Cabibbo angle anomaly~\cite{Coutinho:2019aiy}. The coupling considered here cannot explain it and moves the prediction further away from the data.

The deficit also determines how we set the bound. The criterion of two standard deviations would exclude every value of $Y_\mu$ including zero, because the SM itself does not satisfy it, and it would therefore say nothing about the coupling. The useful question is how much $Y_\mu$ worsens the agreement, and the CL$_s$ method~\cite{Read:2002hq} answers it. This method divides the probability to measure a value as low as the observed one for a given $Y_\mu$ by the same probability in the SM, which is $1.1\%$. The SM is then never excluded, and only the additional disagreement caused by the coupling counts. We exclude a coupling if this ratio is below $5\%$. This defines a limit at $95\%$ confidence, the level that corresponds to the two standard deviations of our other bounds and that the collider searches use as well. With the cumulative normal distribution $\Phi$ and the uncertainty $\sigma_{\rm CKM}=0.0007$ the condition reads
\begin{equation}
 \frac{\Phi\big[(\Delta_{\rm CKM}^{\rm exp}+\Delta_\mu)/\sigma_{\rm CKM}\big]}{\Phi\big[\Delta_{\rm CKM}^{\rm exp}/\sigma_{\rm CKM}\big]}>0.05
 \label{eq:ckmcls}
\end{equation}
and gives
\begin{equation}
 -\Delta_\mu<6.8\times10^{-4},\qquad|Y_\mu|<0.46\,\mathcal{B}^{-1/2}.
 \label{eq:ckmbound}
\end{equation}
The deficit can thus grow by about one standard deviation, which is also the criterion of Ref.~\cite{Babu:2026cma}. The choice of the data for $V_{us}$ changes the limit on $|Y_\mu|$ by about $10\%$. If the deficit is due to an underestimated uncertainty, the limit weakens by at most a factor of two, where the bound from the $W$ mass in Eq.~\eqref{eq:mwbound} takes over.

\subsection{\texorpdfstring{$Z$}{Z} and Higgs boson decay constraints}
\label{sec:Zwidth}

The $Z$ couples to the neutral scalars only through $\eta^0=s_\theta S_1+c_\theta S_2$, so its coupling to $S_1S_1^*$ is $s_\theta^2$ times that to $\eta^0$. Of the decays into two scalars only $Z\to S_1S_1^*$ can be open, because $S_2$ is heavy. A coupling $Y_\ell$ also opens the decays $Z\to\nu_\ell\bar FS_1$ and $Z\to\bar\nu_\ell FS_1^*$ and corrects $Z\to\nu_\ell\bar\nu_\ell$ at one loop, as for other scalars that couple to neutrinos~\cite{Brdar:2020nbj,Dev:2024ygx,Okawa:2025sak}. All these final states are invisible, since the DM escapes and the mediator decays into the DM and a neutrino. The invisible width thus changes by
\begin{equation}
 \delta\Gamma_{\rm inv}=\Gamma(Z\to S_1S_1^*)+\Gamma(Z\to\nu_\ell\bar FS_1)+\Gamma(Z\to\bar\nu_\ell FS_1^*)+2\Gamma_0\,{\rm Re}\,\delta g_Z,
 \label{eq:zinv}
\end{equation}
where $\Gamma_0=G_Fm_Z^3/(12\sqrt2\,\pi)$ is the tree-level width into one neutrino flavor and $\delta g_Z$ the relative one-loop correction to the $Z\nu_\ell\bar\nu_\ell$ coupling. For $m_F,m_{S_1}\ll m_Z\ll m_{S_2}$ the logarithms of $m_F$ and $m_{S_1}$ cancel between the three-body widths and $\delta g_Z$, and we find
\begin{equation}
 \delta\Gamma_{\rm inv}\simeq\Gamma_0\left[\frac{s_\theta^4}{2}\left(1-\frac{4m_{S_1}^2}{m_Z^2}\right)^{3/2}-\frac{c_\theta^2\,|Y_\ell|^2}{16\pi^2}\left(\ln\frac{m_{S_2}^2}{m_Z^2}+\frac56\right)\right].
 \label{eq:dnnu}
\end{equation}
The first term is $Z\to S_1S_1^*$ at tree level. The second term is the effect of the coupling, which lowers the width. The measured invisible width is $499.3\pm1.5\MeV$, and the SM predicts $501.445 \pm 0.047\MeV$~\cite{ParticleDataGroup:2026mpi}. The first term alone then requires $s_\theta<0.39$ at two standard deviations, which is weaker than the bound from the $W$ mass. At the benchmark the measured width allows couplings up to $|Y_\ell|\simeq1$, which is beyond the perturbative range, and the total width of the $Z$ gives no stronger bound. The $Z$ decays therefore restrict the mixing but not the Yukawa coupling.

For $m_{S_1}<m_h/2$ the Higgs boson decays to $S_1S_1^*$ through the coupling $-\lambda_{hSS}\,v\,h|S_1|^2$, with
\begin{equation}
 \lambda_{hSS}=c_\theta^2\,\lambda_{Hs}+s_\theta^2\,(\lambda_3+\lambda_4)+\frac{\sqrt2\,s_\theta c_\theta\,\mu}{v}
 =\frac{2c_\theta^2\,(m_{S_1}^2-\mu_s^2)}{v^2}+s_\theta^2\,(\lambda_3+\lambda_4)\,.
 \label{eq:lhss}
\end{equation}
The width is~\cite{Arhrib:2012ia}
\begin{equation}
 \Gamma(h\to S_1S_1^*)=\frac{\lambda_{hSS}^2v^2}{16\pi m_h}\sqrt{1-\frac{4m_{S_1}^2}{m_h^2}}\,.
 \label{eq:hinv}
\end{equation}
The limit ${\rm BR}(h\to{\rm inv})<10.7\%$~\cite{ATLAS:2023tkt} requires $|\lambda_{hSS}|<0.0071$. The trilinear term alone gives $-0.46$ at the benchmark, so $\lambda_{Hs}$ must cancel it to about $1.5\%$. The second form of Eq.~\eqref{eq:lhss}, which follows from the eigenvalue equation of $\mathcal M^2$, shows what this means. The limit restricts one combination of $\mu_s$ and $\lambda_3+\lambda_4$ and holds for example if both are small. The mass of the singlet then comes from the Higgs VEV.

The coupling $Y_\ell$ opens two further decays of the Higgs boson into invisible particles, $h\to S_1\nu_\ell\bar F$ and $h\to S_1^*\bar\nu_\ell F$, through a virtual $S_2$. For $\lambda_{hSS}=\lambda_3+\lambda_4=0$ and $m_{S_1},m_F\ll m_h\ll m_{S_2}$ we find
\begin{equation}
 \Gamma(h\to S_1\nu_\ell\bar F)+\Gamma(h\to S_1^*\bar\nu_\ell F)\simeq\frac{c_\theta^4\,|Y_\ell|^2\,m_h^3}{768\pi^3v^2}\,.
 \label{eq:hthree}
\end{equation}
At the benchmark the limit on invisible decays then requires $|Y_\ell|<0.6$, which is weaker than the bounds from the $W$ mass and the $\tau$ decays. The charged scalar also enters the loop of $h\to\gamma\gamma$~\cite{Djouadi:2005gi,Djouadi:2005gj,Arhrib:2012ia}. At the benchmark this changes the rate by less than $1\%$, well within the uncertainty of the measured signal strength, $1.10\pm0.06$~\cite{ParticleDataGroup:2026mpi}.

\subsection{Collider search limits}
\label{sec:collider}

\begin{figure}[t]
\centering
\includegraphics[width=0.65\textwidth]{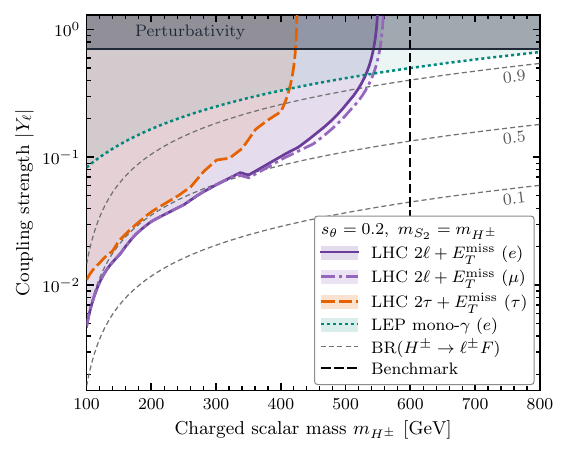}
\caption{Couplings excluded by collider searches for $s_\theta=0.2$, $m_{S_2}=m_{H^\pm}$ and $m_F,m_{S_1}\ll m_{H^\pm}$. The LHC searches for two leptons and missing momentum exclude the region above the solid line for $\ell=e$, above the dash-dotted line for $\ell=\mu$~\cite{ATLAS:2019lff,CMS:2026iaw} and above the orange dashed line for $\ell=\tau$~\cite{ATLAS:2024fub,CMS:2022syk}. Mono-photon events at LEP exclude the region above the dotted line for $\ell=e$~\cite{Higuchi:2023kbt,Fox:2011fx}. The gray dashed lines give ${\rm BR}(H^\pm\to\ell^\pm F)$. Couplings in the gray band, $|Y_\ell|>\sqrt{4\pi}\,s_\theta=0.71$, are not perturbative. The vertical line marks the benchmark mass used in our subsequent analysis.}
\label{fig:collider}
\end{figure}

At the LHC the doublet scalars are produced in pairs through electroweak gauge bosons. The charged scalar decays to $\ell^\pm F$, with $F$ invisible, or to $W^\pm S_1$~\cite{Djouadi:2005gj},
\begin{align}
 \Gamma(H^\pm\to\ell^\pm F)&=\frac{|Y_\ell|^2m_{H^\pm}}{16\pi s_\theta^2}\left(1-\frac{m_F^2}{m_{H^\pm}^2}\right)^2,\label{eq:Hlep}\\
 \Gamma(H^\pm\to W^\pm S_1)&=\frac{s_\theta^2\,\lambda^{3/2}(m_{H^\pm}^2,m_W^2,m_{S_1}^2)}{8\pi v^2m_{H^\pm}^3}\,.
 \label{eq:Hwidths}
\end{align}
The leptonic decay dominates for the larger couplings of interest here. The process $H^+H^-\to\ell^+\ell^-+{}$missing momentum then resembles the pair production of a left-handed slepton that decays to a massless neutralino~\cite{Fiaschi:2018xdm}. We recast the ATLAS and CMS slepton searches~\cite{ATLAS:2019lff,CMS:2026iaw,ATLAS:2024fub,CMS:2022syk} by comparing $\sigma(pp\to H^+H^-)\,{\rm BR}(H^\pm\to\ell^\pm F)^2$ with the stronger of their limits on the cross section at each mass. CMS gives one limit for selectrons and smuons of equal mass. We use it for each flavor, which assumes a similar acceptance for electrons and muons. Above $300\GeV$ the tabulated CMS limits at neighboring masses differ by a factor of two. We attribute this to values for one and for two slepton flavors and correct for it. For ATLAS we fix the limit for each flavor with its separate exclusions of selectrons and smuons. Figure~\ref{fig:collider} shows the excluded couplings for $s_\theta=0.2$. They reach up to $m_{H^\pm}\simeq560\GeV$ for electrons and muons and up to $430\GeV$ for $\tau$ leptons, and at larger masses our recast allows every branching ratio of $H^\pm$. This motivates our benchmark mass of $600\GeV$. The other laboratory bounds depend on $m_{H^\pm}$ only through the logarithm of Eq.~\eqref{eq:calB}.

At LEP, the limit on the pair-production cross section~\cite{OPAL:2003nhx,
OPAL:2003wxm} requires $m_{H^\pm}\gtrsim70$ to $90\GeV$~\cite{Pierce:2007ut}. The monophoton process $e^+e^-\to F\bar F\gamma$ through the exchange of $H^\pm$ gives $|Y_e|<0.50$ at the benchmark~\cite{Higuchi:2023kbt,Fox:2011fx,L3:1998uub,L3:2003yon}, which is weaker than the bound from the $W$ mass.

\subsection{Constraints from direct detection}
\label{sec:DD}

The scattering of the DM on nuclei and electrons differs for scalar and fermion DM, because $S_1$ contains a doublet component and $F$ is a pure singlet. The searches quote limits on the spin-independent cross section per nucleon, for equal couplings to protons and neutrons.\footnote{Indirect searches give no bound. The relic is asymmetric, so today at most $1\%$ of the DM consists of antiparticles, and only these find partners to annihilate. The remaining annihilation rate lies below the limits on annihilation into neutrinos~\cite{Arguelles:2019ouk}.}

\subsubsection*{Scalar dark matter}
\label{sec:DDscalar}

\begin{figure}[t]
  \centering
  \includegraphics[scale=0.75]{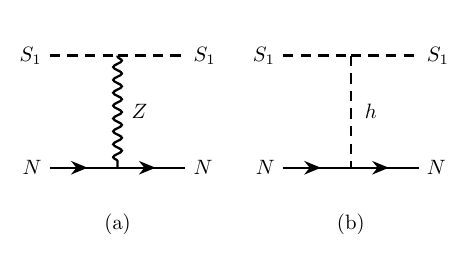}
  \caption{Scattering of scalar DM on nucleons $N$ through (a) the $Z$, which couples to the doublet component of $S_1$, and (b) the Higgs boson.}
  \label{fig:ddscalardiagrams}
\end{figure}

Scalar DM scatters on nucleons at tree level through the $Z$ and the Higgs boson, as shown in Fig.~\ref{fig:ddscalardiagrams}. The conservation of $D$ forbids $\lambda_5$, so the real and imaginary parts of $S_1$ are degenerate and the $Z$ exchange is elastic, unlike in the scotogenic model~\cite{Barbieri:2006dq}. The cross section per nucleon on a nucleus with mass number $A_N$ and charge $Z_N$ is~\cite{Falk:1994es}
\begin{equation}
 \sigma_N^{Z}=\frac{G_F^2\,\mu_N^2\,s_\theta^4}{2\pi}\,\frac{\big[(A_N-Z_N)-(1-4s_W^2)Z_N\big]^2}{A_N^2}\,,
 \label{eq:ddZ}
\end{equation}
where $\mu_N$ is the reduced mass of $S_1$ and the nucleon. The Higgs boson couples through $\lambda_{hSS}$ of Eq.~\eqref{eq:lhss} and gives
\begin{equation}
 \sigma_N^{h}=\frac{\lambda_{hSS}^2\,f_N^2\,m_N^2\,\mu_N^2}{4\pi\,m_h^4\,m_{S_1}^2}\,,
 \label{eq:ddh}
\end{equation}
with the nucleon mass $m_N$ and the matrix element $f_N\simeq0.3$~\cite{Hoferichter:2017olk}. Neither depends on the Yukawa couplings.

For $s_\theta=0.2$ the $Z$ exchange reaches the limit of DarkSide-50 with the Migdal effect~\cite{DarkSide:2022dhx} at $m_{S_1}\simeq2\GeV$. At larger masses it exceeds the limits of PandaX-4T, XENONnT and LZ~\cite{PandaX:2025rrz,XENON:2026gxb,LZ:2025igz,LZ:2024zvo}, by a factor of $20$ already at $3\GeV$. Direct detection therefore excludes scalar DM heavier than about $2\GeV$ for any $Y_\ell$. The Higgs exchange changes this mass by less than $10\%$, and the scattering on electrons is far too weak to be observed.

\subsubsection*{Fermion dark matter}
\label{sec:DDfermion}

\begin{figure}[t]
  \centering
  \includegraphics[scale=0.75]{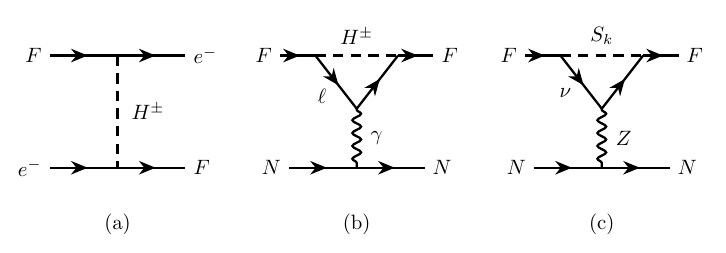}
  \caption{Scattering of fermion DM (a) on electrons through $H^\pm$ exchange, and on nucleons $N$ through (b) the photon and (c) the $Z$ exchange, which couple to the loops of $\ell$ and $H^\pm$ and of $\nu_\ell$ and $S_k$, respectively. Each also attaches to the scalar line.}
  \label{fig:ddfermiondiagrams}
\end{figure}

The singlet $F$ does not couple to the $Z$ or the Higgs boson at tree level. With $Y_e\neq0$ it scatters on electrons through $H^\pm$ exchange, as shown in Fig.~\ref{fig:ddfermiondiagrams}, with
\begin{equation}
 \sigma_e=\frac{\mu_e^2\,|y_e|^4}{16\pi\,m_{H^\pm}^4}\,,
 \label{eq:dde}
\end{equation}
where $\mu_e$ is the reduced mass of $F$ and the electron. Even at the perturbativity limit this lies more than three orders of magnitude below the limit from electron recoils~\cite{PandaX:2025rrz}. On nucleons the leading term is the charge-radius operator from the loop of $\ell$ and $H^\pm$~\cite{Bai:2014osa},
\begin{equation}
 \mathcal{L}\supset c_\ell\big[\bar F\gamma^\mu(1+\gamma_5)\,\partial^\nu F+{\rm h.c.}\big]F_{\mu\nu}\,,\qquad
 c_\ell=-\frac{e\,|y_\ell|^2}{64\pi^2m_{H^\pm}^2}\left[\frac12+\frac23\ln\frac{m_\ell^2}{m_{H^\pm}^2}\right],
 \label{eq:ddgamma}
\end{equation}
which gives $\sigma_p=c_\ell^2e^2\mu_p^2/\pi$ on a proton and $(Z_N/A_N)^2\sigma_p$ per nucleon on a nucleus. Equation~\eqref{eq:ddgamma} holds for momentum transfers below $m_\ell$. For the electron we therefore replace $m_e$ in the logarithm by the typical momentum transfer to the nucleus. The loops also couple $F$ to the $Z$. For $m_{S_2}=m_{H^\pm}$ these couplings cancel at zero momentum transfer up to a term proportional to the mixing. We do not include this term, although it can be comparable to the photon amplitude, so that our bound is just an estimate.

The cross sections scale as $|Y_\ell|^4$, while the limits strengthen rapidly with the mass. With the same searches as for scalar DM, the charge radius gives a bound only for $m_F$ above about $3\GeV$ (Fig.~\ref{fig:fermion_allowed}). For lighter fermion DM, which gives the larger potential, direct detection leaves the coupling free.

\subsection{Constraints from the neutrino flux of NGC~1068}
\label{sec:nuDM}

The coupling $Y_\ell$ also lets neutrinos scatter on the DM spike at the source, and the scattering removes them from the beam. Only the flavor combination that couples to the DM scatters. IceCube observed neutrinos from NGC~1068~\cite{IceCube:2022der} (and also from TXS 0506+056~\cite{IceCube:2018dnn}), and this limits the scattering cross section from above~\cite{Cline:2023tkp}. 

In the $s$-channel with the pole, the cross section is, for both scalar and fermion DM,
\begin{equation}
\sigma_s=\frac{|Y|^4\,(s-m^2)^2}{32\pi\,s\,\big[(s-M^2)^2+M^2\Gamma_M^2\big]}\,,
\label{eq:sigmas}
\end{equation}
where $s=m^2+2mE_\nu$ for DM at rest. The width $\Gamma_M$ of the mediator is
\begin{align}
\Gamma_F&=\frac{|Y|^2m_F}{32\pi}\left(1-\frac{m_{S_1}^2}{m_F^2}\right)^2&&\text{(scalar DM)},
\label{eq:GammaF}\\
\Gamma_{S_1}&=\frac{|Y|^2m_{S_1}}{16\pi}\left(1-\frac{m_F^2}{m_{S_1}^2}\right)^2&&\text{(fermion DM)}.
\label{eq:GammaS}
\end{align}
In the $u$-channel, the cross sections are~\cite{Olivares-DelCampo:2017feq}
\begin{align}
\sigma_u&=\frac{|Y|^4}{16\pi}\left[\frac{s\,L}{(s-m^2)^2}-\frac{1}{s+M^2-2m^2}\right]&&\text{(scalar DM)},
\label{eq:sigmauS}\\
\sigma_u&=\frac{|Y|^4}{32\pi}\left[\frac1s+\frac{(M^2-m^2)^2}{(sM^2-m^4)(s+M^2-2m^2)}-\frac{2(M^2-m^2)\,L}{(s-m^2)^2}\right]&&\text{(fermion DM)},
\label{eq:sigmauF}
\end{align}
with
\begin{equation}
L=\ln\left[1+\frac{(s-m^2)^2}{sM^2-m^4}\right].
\label{eq:Lu}
\end{equation}
In the allowed regions of Section~\ref{sec:allowed} the pole lies far below the energies of the observed neutrinos. In this limit all of these cross sections except Eq.~\eqref{eq:sigmauS} become
\begin{equation}
\sigma\simeq\frac{|Y|^4}{64\pi\,m\,E_\nu}\,,
\label{eq:sigmanu}
\end{equation}
independent of the mediator mass. Equation~\eqref{eq:sigmauS}, which holds for antineutrinos on scalar DM, is larger by the factor $2[\ln(2mE_\nu/M^2)-1]$. The neutrinos leave the spike from a radius $r_0$ outward, and the optical depth of the state that couples to the DM is
\begin{equation}
\tau=\frac{\sigma}{m}\int_{r_0}^\infty\rho_{\rm DM}\,\dd r\simeq\frac{|Y|^4}{64\pi\,m^2E_\nu}\int_{r_0}^\infty\rho_{\rm DM}\,\dd r\,.
\label{eq:taungc}
\end{equation}
The integral is $1.4\times10^{32}\GeV\,{\rm cm^{-2}}$ for the spike of Section~\ref{sec:spike}. A limit on $\tau$ therefore bounds $|Y|$ in proportion to $m^{1/2}$. The bound depends only weakly on the density of the spike, through its fourth root.

Following Ref.~\cite{Cline:2023tkp} we require that the DM remove less than $30\%$ of the $\nu_\mu$ flux that IceCube observes between $1.5$ and $15\TeV$. We evolve the neutrinos of a pion-decay source through the spike with both the potential and the absorption, as in Section~\ref{sec:propagation}, and weight the energies with the observed spectrum. The flux that the source emits is not measured, and the condition assumes that it is close to the observed flux. If the source emits ten times as many neutrinos as arrive, the bound on $|Y|$ weakens by a factor of two to four. The 2025 analysis of IceCube is most sensitive to lower energies, $0.3$ to $3.9\TeV$~\cite{IceCube:2025gdd}, where the spike absorbs more. The same condition at these energies would strengthen the bound by $20\%$ to $35\%$, and it would then lie below the relic lines in some of the windows of Section~\ref{sec:allowed}. A strict bound would need an independent upper limit on the emitted flux. We therefore show this bound as a dotted line in Figs.~\ref{fig:allowed} and~\ref{fig:fermion_allowed}, and do not shade the region above it.

\subsection{Supernova SN~1987A constraints}
\label{sec:SN}

Neutrinos in the core of a supernova produce pairs of DM particles through $\nu_\ell\bar\nu_\ell$ annihilation~\cite{Fayet:2006sa,Manzari:2023gkt,Cappiello:2025tws,Cappiello:2026yzb}. The DM changes the cooling of the core and with it the neutrino burst of SN~1987A~\cite{Raffelt:1987yt,Burrows:1992ec}. This burst lasted about ten seconds~\cite{Loredo:2001rx,Vissani:2014doa}, as expected if neutrinos carry away the heat of the core. If the DM carried away more energy than the neutrinos, the burst would have been shorter than observed. We therefore require~\cite{Caputo:2021rux}
\begin{equation}
L_{\rm DM}<L_\nu\,,
\label{eq:SNcrit}
\end{equation}
where $L_{\rm DM}$ and $L_\nu$ are the luminosities in DM and in neutrinos of all flavors for a distant observer, one second after the bounce. We obtain $L_{\rm DM}$ from the stationary transport equation of the DM, with pair production and annihilation, scattering on neutrinos and the gravitational redshift. For scalar DM we add the production and the scattering through the $Z$ boson. We use two models of the core, the $20\,M_\odot$ model used in  Refs.~\cite{Cappiello:2025tws,Cappiello:2026yzb} and the $18.8\,M_\odot$ model used in Refs.~\cite{Bollig:2020xdr,Caputo:2021rux}. Their highest temperatures are $58$ and $39\MeV$, and their neutrino luminosities are $7.1\times10^{52}$~\cite{Cerdeno:2026rgq} and $4.4\times10^{52}\,{\rm erg\,s^{-1}}$~\cite{Caputo:2021rux}, respectively. A coupling is excluded only if it violates Eq.~\eqref{eq:SNcrit} in both models, so that the figures show the weaker of the two bounds\footnote{Our supernova code is available at \url{https://github.com/aathapa5/SN1987A-NuDM}.}.

\begin{figure}[t]
  \centering
  \includegraphics[width=\textwidth]{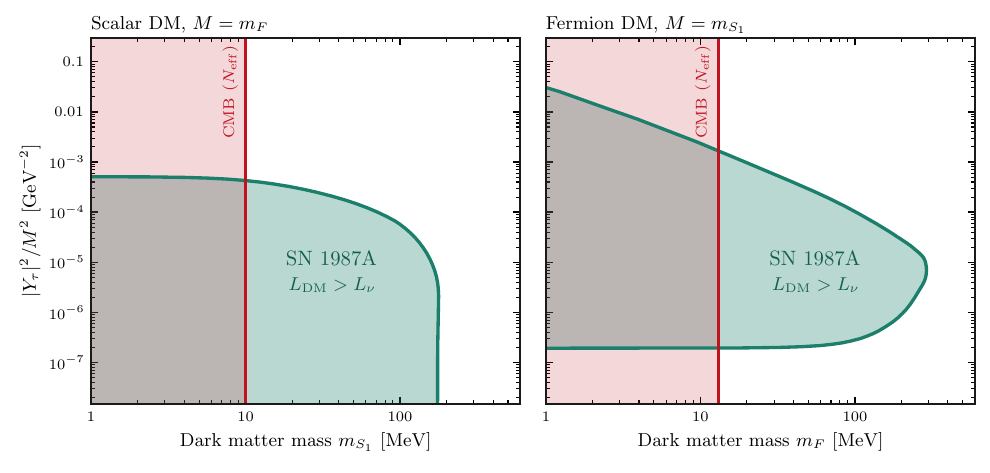}
  \caption{Region excluded by SN~1987A through Eq.~\eqref{eq:SNcrit} for a mediator of mass $M$ far above the energies in the core, for scalar DM (left, $M=m_F$) and Dirac fermion DM (right, $M=m_{S_1}$) coupled to $\nu_\tau$. For scalar DM the region includes the exchange of the $Z$ boson with $s_\theta=0.2$. Above the region the DM is trapped in the core. The red lines are the $N_{\rm eff}$ limits. }
  \label{fig:SNheavy}
\end{figure}

For small couplings $L_{\rm DM}$ grows as $|Y_\ell|^4$. For larger couplings the DM scatters on the neutrinos and annihilates before it leaves, and $L_{\rm DM}$ falls again. Equation~\eqref{eq:SNcrit} thus excludes a range of couplings, and above this range the DM is trapped in the core. Figure~\ref{fig:SNheavy} shows the excluded region for a mediator much heavier than the energies in the core, for which the rates depend only on $|Y_\ell|^2/M^2$. The region continues to lighter DM and closes where the DM becomes too heavy to be produced. For scalar DM the exchange of the $Z$ also produces pairs of $S_1$, at a rate that does not depend on $Y_\ell$. Every coupling below the upper edge is then excluded up to $m_{S_1}\simeq 175\MeV$. For a mediator of $10\GeV$ and the same limit on the luminosity, our upper edge for fermion DM between $17$ and $130\MeV$ agrees with that of Ref.~\cite{Cappiello:2026yzb} to within $10\%$ in the coupling.

If the mediator is lighter, the neutrinos in the core can reach the pole of Eq.~\eqref{eq:sigmas}. The DM is then trapped at much smaller couplings, and the excluded range moves down. We include this effect in Section~\ref{sec:allowed}. Trapped DM can still conduct heat inside the core and shorten the burst, which we do not include in the excluded region. At the couplings of the relic lines the DM and the neutrinos move as one fluid~\cite{Fiorillo:2023ytr,Fiorillo:2023cas}. We have followed the cooling of the core for three DM masses on each relic line in the windows of Section~\ref{sec:allowed}, and the arrival times of the observed neutrinos~\cite{Loredo:2001rx,Pagliaroli:2008ur,Vissani:2014doa} exclude none of them. This calculation contains no convection. It compares the cooling with and without DM and does not predict the length of the burst. A more detailed investigation of the supernova limit in the light mediator case is left as future work.

\section{Allowed parameter space and DM-induced neutrino potentials}
\label{sec:allowed}
\begin{figure}[tbp]
\centering
\includegraphics[width=0.5\textwidth]{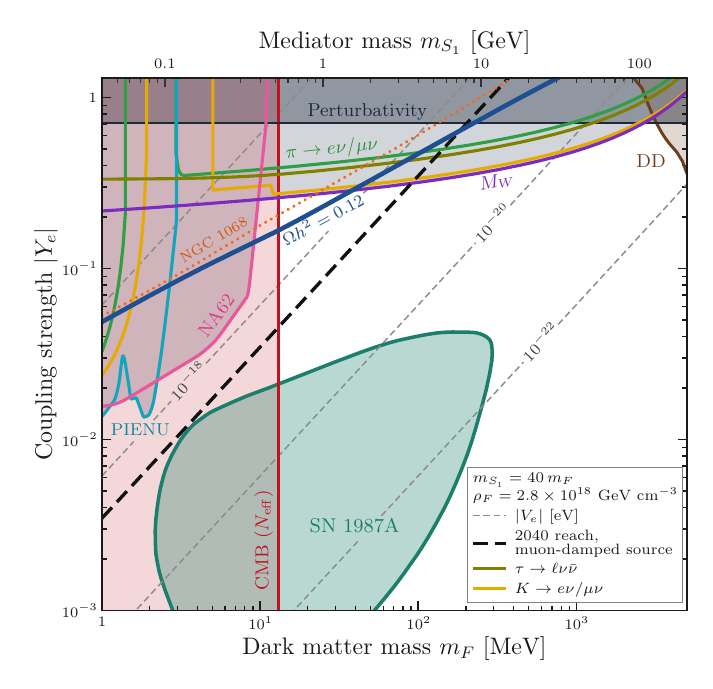}\hfill
\includegraphics[width=0.5\textwidth]{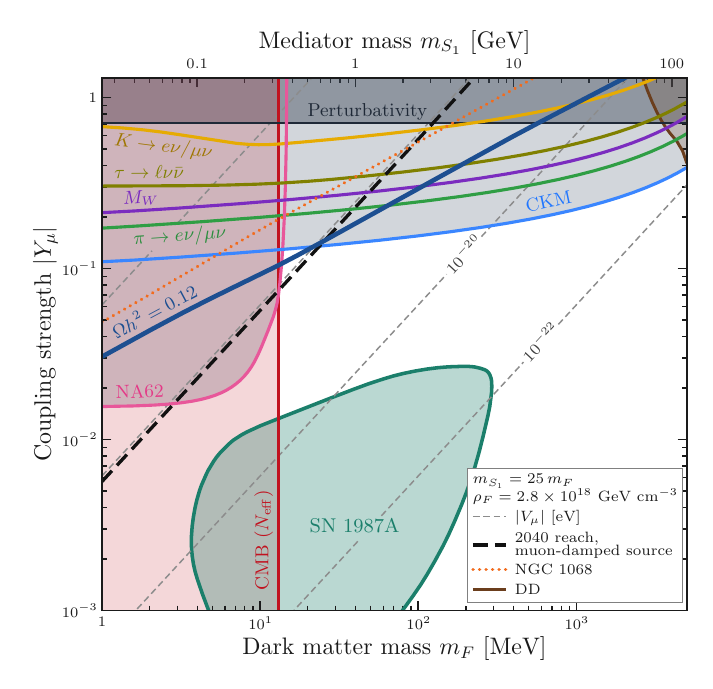}\\[2pt]
\includegraphics[width=0.5\textwidth]{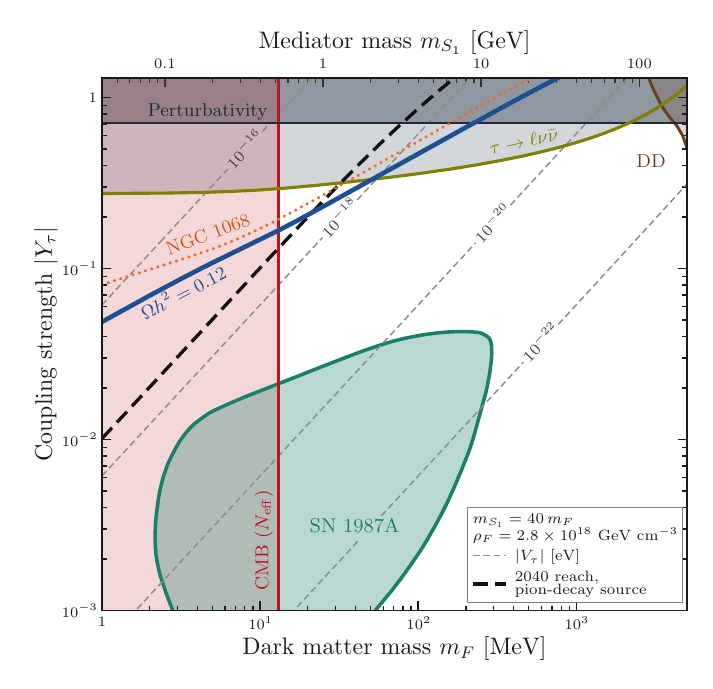}
\caption{Constraints on Dirac fermion DM for one coupling at a time, $Y_e$ (top left), $Y_\mu$ (top right) and $Y_\tau$ (bottom), with $m_{S_1}=40$, $25$ and $40\,m_F$, $m_{S_2}=m_{H^\pm}=600\GeV$ and $s_\theta=0.2$. The shaded regions are excluded, and the brown line DD in the upper right corner is the bound from direct detection. The bound from NGC~1068 (dotted) depends on the flux of the source, and we do not shade the region above it. The thick dark blue line gives the observed relic abundance, and the thick dashed black line is the 2040 reach. The thin dashed lines are contours of $|V_\ell|$ in eV at $E_\nu=100\TeV$. The reach and the contours contain the exchange of $S_1$ alone. The exchange of $S_2$ changes the reach in the windows by less than $5\%$. }
\label{fig:fermion_allowed}
\end{figure}

We now combine the bounds of Section~\ref{sec:interaction} and ask whether the DM-induced neutrino potential can still be large enough to be observed. This is the central question of the paper. Figures~\ref{fig:allowed} and~\ref{fig:fermion_allowed} show the bounds on $Y_e$, $Y_\mu$ and $Y_\tau$ for scalar and fermion DM, together with contours of the potential for $E_\nu=100\TeV$. Two lines in each panel are of particular importance. The relic line (thick dark blue) marks the smallest coupling for which the annihilation through the portal is efficient enough to remove the symmetric component of the DM, so that the asymmetry determines the observed relic abundance (see Section~\ref{sec:thermal}). Larger couplings reproduce the same abundance, because it is fixed by the asymmetry. The 2040 reach (thick dashed black) marks the smallest coupling for which the flavor composition at Earth lies outside the $95\%$ C.L.\ region projected for future neutrino telescopes~\cite{Bustamante:2026fxa} (see Section~\ref{sec:flavorresults}). Here the composition is averaged over neutrino energies between $50$ and $200\TeV$, and we have assumed that all high-energy neutrino emitters contributing to the flavor triangle analysis are AGN-type with a DM spike.\footnote{A recent analysis~\cite{Jain:2026jdh}  estimates that gamma-ray-obscured AGNs contribute between 11.2\% and the entirety of IceCube's total diffuse neutrino flux.} We denote the corresponding value of $x_0$ [see Eq.~\eqref{eq:xdef}] by $\xn$ and assume normal ordering of the neutrino masses throughout this section.\footnote{According to a recent global fit, normal mass ordering is favored over inverted ordering at a nominal $3.8\sigma$~\cite{Esteban:2026few}.} For the pole far below these energies, we find $\xn=0.026$ for $Y_e$ and $\xn=0.069$ for $Y_\mu$ with a muon-damped source and $\xn=0.22$ for $Y_\tau$ with a pion-decay source.

We are interested in the DM masses for which the relic line lies above the reach and outside all shaded regions. In such an allowed window, the same coupling determines the relic abundance and produces an observable potential. Here we assume the benchmark spike of Section~\ref{sec:spike} and a source of known flavor composition. The allowed window of the model depends on the ratio of the mediator and DM masses. The coupling required for the relic density grows in proportion to this ratio, whereas the flavor triangle reach is almost independent of it. The most stringent laboratory bounds of Section~\ref{sec:interaction} depend on the ratio only logarithmically and through the thresholds of the decays into the dark pair. For a small ratio, the relic line therefore lies below the reach, and for a large ratio, it lies above the laboratory bounds. For each coupling, we choose an intermediate ratio as shown in Figures~\ref{fig:allowed} and~\ref{fig:fermion_allowed}. 

The solid colored lines show the individual laboratory bounds, and the region above the strongest of them is shaded in gray. The red regions are excluded by the $N_{\rm eff}$ limits, the brown regions by direct detection, and the green regions by SN~1987A through Eq.~\eqref{eq:SNcrit}. The dotted orange line shows the bound from the neutrino flux of NGC~1068. This bound depends on the flux emitted by the source, and we therefore do not shade the region above it.

The supernova excludes only couplings below the relic lines. For scalar DM the production through the $Z$ does not depend on $Y_\ell$, and every small coupling is excluded for DM masses between about $20$ and $175\MeV$. At smaller masses the mediator is light enough for the neutrinos in the core to reach the pole. The DM is then trapped at much smaller couplings, and the green regions end close to the $N_{\rm eff}$ limit. For fermion DM the excluded range also has a lower end (see Fig.~\ref{fig:SNheavy}), which for light DM lies below the couplings shown. In the windows the relic lines exceed the excluded couplings by a factor of more than $20$ for scalar DM and more than $7$ for fermion DM. On the relic lines the DM is therefore trapped in the core, and the neutrino burst remains compatible with the data (see Section~\ref{sec:SN}).

The scattering of neutrinos on DM in the early universe also constrains the coupling~\cite{Boehm:2000gq,Wilkinson:2014ksa,Akita:2023yga}, but for DM masses above the $N_{\rm eff}$ limits this constraint is weaker than the perturbativity limit. The reach includes the absorption of neutrinos in the spike, which removes less than $2\%$ of the flux at $50$ to $200\TeV$ on the relic lines.


\subsection{Complex scalar dark matter}
\label{sec:allowedscalar}

\begin{figure}[tbp]
\centering
\includegraphics[width=0.5\textwidth]{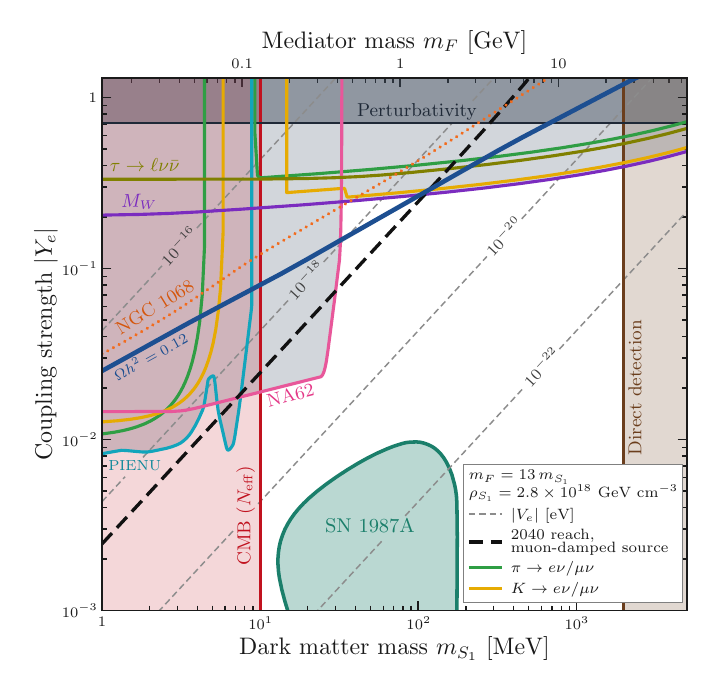}\hfill
\includegraphics[width=0.5\textwidth]{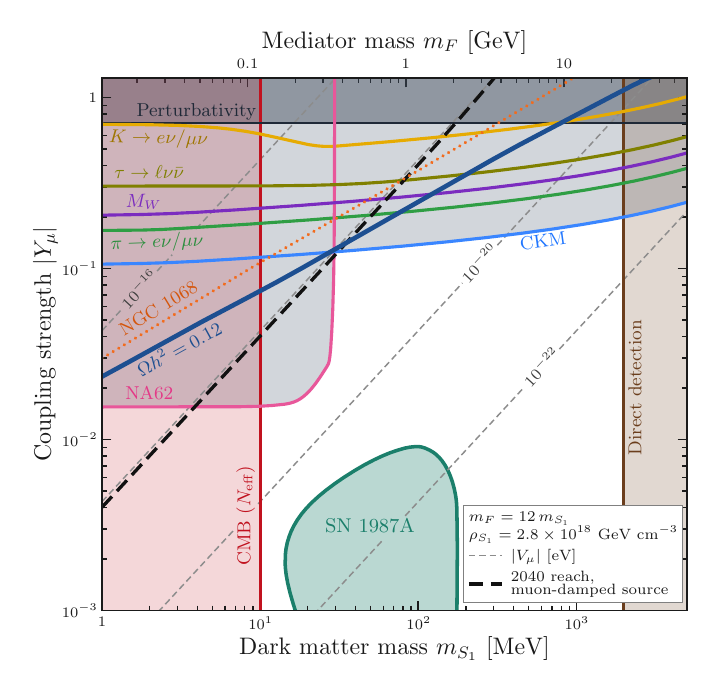}\\[2pt]
\includegraphics[width=0.5\textwidth]{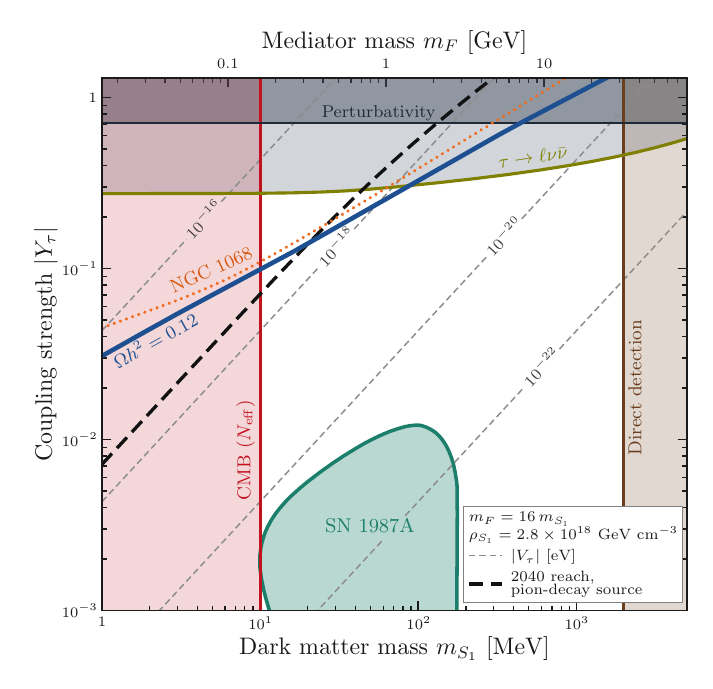}
\caption{Constraints on complex scalar DM for one coupling at a time, $Y_e$ (top left), $Y_\mu$ (top right) and $Y_\tau$ (bottom), with $m_F=13$, $12$ and $16\,m_{S_1}$, $m_{S_2}=m_{H^\pm}=600\GeV$ and $s_\theta=0.2$. The shaded regions are excluded. The bound from NGC~1068 (dotted) depends on the flux of the source, and we do not shade the region above it. The thick dark blue line gives the observed relic abundance, and the thick dashed black line is the 2040 reach. The thin dashed lines are contours of $|V_\ell|$ in eV at $E_\nu=100\TeV$. }
\label{fig:allowed}
\end{figure}

Figure~\ref{fig:allowed} shows the results for scalar DM with $m_F=13$, $12$ and $16\,m_{S_1}$ for $Y_e$, $Y_\mu$ and $Y_\tau$, respectively. Direct detection excludes DM masses above about $2\GeV$ for every coupling, because the exchange of $Z$ does not depend on $Y_\ell$. At smaller masses, the laboratory bounds determine the allowed region.

For $Y_e$ the NA62 search for $K^+\to e^++{\rm inv.}$ gives the strongest laboratory bound just above the $N_{\rm eff}$ limit. This bound ends near the threshold of the decay into the dark pair, where the window begins. The window extends from $32$ to $102\MeV$. At its lower end $x_0$ exceeds $x_{95}$ by more than a factor of three, and at its upper end the relic line meets the bound from the $W$ mass. A window exists for mediators between about $8$ and $36$ times as heavy as the DM, and it is widest close to the ratio shown. For $Y_\mu$ the kaon search ends at a similar mass, but there the relic line already lies slightly above the bound from CKM unitarity. The ratio shown therefore gives no window. For a slightly smaller ratio a narrow window appears close to $31\MeV$. Its existence depends on the data used for $V_{us}$ and on the end of the range of the NA62 search.

For $Y_\tau$ the $\tau$ decays give the only laboratory bound in the figure, and this bound lies well above the relic line at small masses. The window therefore starts at the $N_{\rm eff}$ limit. It extends to $20\MeV$, where the relic line meets the reach. Within the window $x_0$ is at most about twice $x_{95}$. The bound from NGC~1068 lies only slightly above the relic line, so that a robust measurement of the total neutrino flux emitted by this Seyfert galaxy would test this coupling directly.

\subsection{Dirac fermion dark matter}
\label{sec:allowedfermion}

Figure~\ref{fig:fermion_allowed} shows the results for fermion DM with $m_{S_1}=40$, $25$ and $40\,m_F$ for $Y_e$, $Y_\mu$ and $Y_\tau$, respectively. For the same coupling and DM mass the potential is half as large as for scalar DM, and for the same ratio the relic coupling is smaller. The windows therefore require larger ratios. With a heavier mediator the thresholds of the kaon decays into the dark pair lie at smaller DM masses, close to the $N_{\rm eff}$ limit, and the NA62 searches constrain only a small part of the remaining mass range. Direct detection becomes relevant only above a few GeV.

Each of the three couplings has an allowed window. For $Y_e$ it extends from the $N_{\rm eff}$ limit to $38\MeV$, where the relic line meets the bound from the $W$ mass. At its lower end $x_0$ exceeds $x_{95}$ by more than a factor of ten, the largest margin in Figs.~\ref{fig:allowed} and~\ref{fig:fermion_allowed}. For $Y_\mu$ the window extends from $14$ to $22\MeV$, between the NA62 search and the bound from CKM unitarity, and $x_0$ is at most about twice $x_{95}$. For $Y_\tau$ it extends from the $N_{\rm eff}$ limit to $21\MeV$, where the relic line meets the reach. The bound from NGC~1068 again lies close to the relic lines for $Y_e$ and $Y_\tau$.

An observable potential is therefore compatible with the bounds of Section~\ref{sec:interaction} for both scalar and fermion DM. The windows correspond to DM masses of $10$ to $100\MeV$, couplings between $0.1$ and $0.3$ and mediator masses between $0.2$ and $1.5\GeV$. They require the dark fields of Eq.~\eqref{eq:fields} and an exactly conserved dark charge. In the next section we show that models of neutrino mass can provide both.

\section{Neutrino mass models with stable dark matter spikes}
\label{sec:models}
Neutrino masses and DM both require fields beyond the SM, and the minimal field content of $\eta$, $s$, and $F$ given in Eq.~\eqref{eq:fields} can serve both purposes. In this section, we connect the interaction between neutrinos and DM to the origin of neutrino masses. If the dark particles that couple to the neutrinos run in a loop, they generate the neutrino masses radiatively~\cite{Tao:1996vb,Ma:2006km,Cai:2017jrq}. The dark $U(1)$ charge that keeps the DM stable also forbids the coupling $\overline L\tilde HF_R$, which would give a mass at tree level. This helps to explain why neutrino masses are so small. The same couplings $y_\ell$ then enter the neutrino mass matrix and the potential in the spike. The flavor composition of astrophysical neutrinos thus becomes a probe of the origin of neutrino masses. The stability of the spikes in turn restricts the possible models. We first derive the conditions that it imposes. We then present four models that meet them, both for scalar and for fermion DM.

\subsection{Conditions for a stable spike}
\label{sec:requirements}

The natural extension of the interaction in Eq.~\eqref{eq:Lportal} to a model of neutrino masses is the scotogenic model~\cite{Tao:1996vb,Ma:2006km}, in which the DM is a real scalar, a pseudoscalar or a Majorana fermion. The model contains the same doublet $\eta$, and Majorana fermions $N$ take the place of $F$. The  quartic scalar coupling $\lambda_5(H^\dagger\eta)^2$ splits $\eta^0$ into the real scalar and the pseudoscalar, and the neutrino masses arise at one loop in proportion to $\lambda_5$ and to the Majorana masses. Both $\lambda_5$ and the Majorana masses change the dark $U(1)$ quantum  number by two units. Each of the three DM candidates is therefore its own antiparticle and annihilates with itself in the spike. Annihilation with a cross section $\langle\sigma v\rangle$ reduces the density to at most $m/(\langle\sigma v\rangle t)$ after a time $t$~\cite{Gondolo:1999ef}. The density $\rho_{\rm DM}(r_0)$ at the radius where the neutrinos are produced (see Section~\ref{sec:spike}) therefore survives for the age of the spike, for which we take $t_{\rm BH}=10^8$ years, only if
\begin{equation}
\langle\sigma v\rangle<\frac{m}{\rho_{\rm DM}(r_0)\,t_{\rm BH}}=1.1\times10^{-36}\cms\,\left(\frac{m}{10\MeV}\right).
\label{eq:svmax}
\end{equation}
This is ten orders of magnitude below the rate at freeze-out. For $m=10\MeV$ a DM particle with the observed thermal abundance depletes the spike at $r_0$ within about $10^5\,$s if it annihilates in an $s$ wave, and within about $10^6\,$s if it annihilates in a $d$ wave. The spike therefore does not survive in the minimal scotogenic model. 
A model that keeps the spike must meet three conditions.
\begin{itemize}
\item The dark charge $D$ must be exactly conserved. A term with $\Delta D=2$, however small, splits the DM into two states that are their own antiparticles and have a mass difference $\delta m$. A DM particle that propagates freely then turns into its antiparticle with the probability $\sin^2(\delta m\,t/2)$ and annihilates with another DM particle. This is avoided within the age of the universe $t_U$ only if
\begin{equation}
\delta m\lesssim\hbar/t_U=1.5\times10^{-33}\eV.
\label{eq:dm}
\end{equation}
An approximate lepton number, which makes the DM a pseudo-Dirac pair~\cite{Babu:2025czb,Fan:2023cml}, is therefore not sufficient. An exact lepton number is not sufficient either, because two DM particles can still annihilate into two neutrinos or two antineutrinos.
\item The relic must be asymmetric (Section~\ref{sec:thermal}). The spike then contains only a small fraction of antiparticles, and their annihilation has almost no effect on it. 
\item The neutrino mass generation needs a new field. With $F$, $\eta$ and $s$ alone, every renormalizable term that conserves $D$ also conserves lepton number, and the neutrinos stay massless. The new field must break lepton number without breaking $D$, or it must give the neutrinos Dirac masses.
\end{itemize}

The symmetry behind the dark charge can be an exact global $U(1)_D$ or its discrete subgroup $\Z{n}$, under which a field with dark charge $D$ is multiplied by $e^{2\pi iD/n}$. With $\Z{n}$ alone, terms that change $D$ by $n$ units will in general be present. For scalar DM the lowest such term is $s^n+{\rm h.c.}$~\cite{Belanger:2014bga}, and $\Z5$ is the smallest symmetry that forbids all renormalizable terms of this kind. It still allows the term $s^5/\Lambda$, which turns three DM particles into two antiparticles, and it may be problematic if  $\Lambda$ is of the order of the electroweak scale. For fermion DM, $\Z2$ allows a Majorana mass of $F$, and $\Z3$ allows the coupling $s\,\overline{F^c}F$, through which two DM particles annihilate into an antiparticle and a neutrino. In this case a $\Z4$ is sufficient for the spike, but it also allows $\lambda_D\,s^4$, which must be very small to preserve the DM excess in the early universe. With $\Z5$ and the fields of Eq.~\eqref{eq:fields} no small coupling is needed for either type of DM, and a global $U(1)_D$ corresponds to the limit $n\to\infty$. If quantum gravity breaks global symmetries~\cite{Kallosh:1995hi,Banks:2010zn}, the symmetry must be a $\Z{n}$ that arises from a gauge symmetry broken at a high scale~\cite{Krauss:1988zc}.

\begin{table}[!t]
\centering
\footnotesize
\renewcommand{\arraystretch}{1.3}
\setlength{\tabcolsep}{3.6pt}
\newcommand{\Y}{$\checkmark$}
\newcommand{\up}{\rule{0pt}{3.1ex}}
\newcommand{\dn}{\rule[-1.7ex]{0pt}{0pt}}
\newcolumntype{C}[1]{>{\centering\arraybackslash}m{#1}}
\begin{tabular}{|l|*{3}{C{0.56cm}}|*{4}{C{0.56cm}}|>{\raggedright\arraybackslash}m{5.7cm}|C{1.5cm}|}
\hline\hline
 & \multicolumn{3}{c|}{\bfseries Fermions} & \multicolumn{4}{c|}{\bfseries Scalars} & \multirow{2}{*}{\bfseries Relevant Lagrangian} & \bfseries Neutrino\\
 & \boldmath$N$ & \boldmath$\nu_R$ & \boldmath$\Psi$ & \boldmath$s$ & \boldmath$\sigma$ & \boldmath$\eta$ & \boldmath$\eta'$ & & \bfseries masses\\
\hline
$SU(2)_L$ & $\mathbf1$ & $\mathbf1$ & $\mathbf2$ & $\mathbf1$ & $\mathbf1$ & $\mathbf2$ & $\mathbf2$ & \multirow{4}{*}{$-\mathcal L_{\eta N}=M_N\,\overline{N_L}N_R+y\,\overline L\,\tilde\eta N_R$} & \\
$U(1)_Y$ & $0$ & $0$ & $-\tfrac12$ & $0$ & $0$ & $\tfrac12$ & $\tfrac12$ & & \\
$D$ & $1$ & $0$ & $-1$ & $1$ & $2$ & $1$ & $-1$ & & \\
$L$ & $1$ & $1$ & $1$ & $0$ & $2$ & $0$ & $-2$ & & \\
\hline
Model A & \Y & & & \Y & \Y & \Y & & \up$-\mathcal L_{\eta N}+\mu\,s^*H^\dagger\eta+\mu's^{*2}\sigma+\lambda''s^*\eta^\dagger H\,\sigma$\newline$+\,\big(\kappa^R\,\NRc{R}N_R+\kappa^L\,\NRc{L}N_L\big)\sigma^*$\dn & Majorana\linebreak 2 loops\\
\hline
Model B & \Y & \Y & & \Y & & \Y & & $-\mathcal L_{\eta N}+\mu\,s^*H^\dagger\eta+h\,\overline{N_L}\,\nu_R\,s$ & Dirac\linebreak 1 loop\\
\hline
Model C & \Y & & \Y & \Y & & \Y & & \up$-\mathcal L_{\eta N}+\mu\,s^*H^\dagger\eta+M_\Psi\overline{\Psi_L}\Psi_R+y'\,\overline L\,\Psi_Rs$\newline$+\,\lambda_R\overline{(\Psi_R)^c}\,i\sigma_2HN_R+\lambda_L\overline{(\Psi_L)^c}\,i\sigma_2HN_L$\dn & Majorana\linebreak 1 loop\\
\hline
Model D & \Y & & & & & \Y & \Y & $-\mathcal L_{\eta N}+y'\,\overline L\,\tilde\eta'(N_L)^c+\lambda\,(H^\dagger\eta)(H^\dagger\eta')$ & Majorana\linebreak 1 loop\\
\hline\hline
\end{tabular}
\caption{Fields, relevant terms of the Lagrangian and neutrino masses of the four models. The part $\mathcal L_{\eta N}$ is common to all of them. All fields are color singlets, and there are three copies of $N$ and $\nu_R$. The dark charge $D$ is exactly conserved, and Models A, C and D break the lepton number $L$ by two units. Flavor indices and hermitian conjugates are not shown.}
\label{tab:models}
\end{table}

The four models of Table~\ref{tab:models} meet these conditions. In each of them three Dirac singlets $N_a=N_{aL}+N_{aR}$ with $a=1,2,3$ and $D=L=1$ take the place of $F$, while $\eta$ and $s$ carry no lepton number. Equations~\eqref{eq:Lportal} and~\eqref{eq:scalarpotential} then hold with $F\to N_a$, $m_F\to M_a$ and $y_\ell\to y_{a\ell}$, summed over $a$. We denote the flavor indices of the mass matrices by $\alpha$ and $\beta$. For each model we give all further renormalizable terms that the symmetries allow. The lighter of $S_1$ and $N_1$ is the DM, and the other one is the mediator.

\subsection{Model A: Two-loop Majorana neutrino  masses}
\label{sec:modelA}

Model A generates Majorana neutrino masses at two loops. The conservation of $D$ forbids Majorana masses of the $N_a$, but it allows a complex singlet $\sigma$ with $D=2$ to couple to pairs of $N_a$ and to pairs of scalars with $D=1$~\cite{Ho:2017fte}. Together these couplings break lepton number. The fields of the model are
\begin{equation}
\begin{aligned}
N_a&\sim(\mathbf1,\mathbf1)_0, & D&=1,\ L=1, &\qquad\quad s&\sim(\mathbf1,\mathbf1)_0, & D&=1,\ L=0,\\
\sigma&\sim(\mathbf1,\mathbf1)_0, & D&=2,\ L=2, & \eta&\sim(\mathbf1,\mathbf2)_{1/2}, & D&=1,\ L=0,
\end{aligned}
\label{eq:fieldsA}
\end{equation}
in the notation of Eq.~\eqref{eq:fields}. In addition to the terms of Eqs.~\eqref{eq:Lportal} and~\eqref{eq:scalarpotential}, now with the couplings $y_{a\alpha}$ and the Dirac masses $M_a$ of the $N_a$, the Lagrangian contains
\begin{equation}
\begin{aligned}
-\mathcal L_{\rm A}\supset{}&\bigg[\sum_{a,b}\Big(\kappa^R_{ab}\NRc{aR}N_{bR}+\kappa^L_{ab}\NRc{aL}N_{bL}\Big)\sigma^*+\mu'\,s^{*2}\sigma+\lambda''\,s^*\,\eta^\dagger H\,\sigma+{\rm h.c.}\bigg]\\
&+\mu_\sigma^2|\sigma|^2+\lambda_\sigma|\sigma|^4+\lambda_{H\sigma}|H|^2|\sigma|^2+\lambda_{\eta\sigma}|\eta|^2|\sigma|^2+\lambda_{s\sigma}|s|^2|\sigma|^2,
\end{aligned}
\label{eq:VA}
\end{equation}
where $(N_{aR})^c$ and $(N_{aL})^c$ are the charge-conjugate fields. The Yukawa matrices $\kappa^R$ and $\kappa^L$ are symmetric, $\mu'$ has the dimension of a mass, and $\lambda''$, $\lambda_\sigma$, $\lambda_{H\sigma}$, $\lambda_{\eta\sigma}$ and $\lambda_{s\sigma}$ are quartic couplings. With $v$ from Eq.~\eqref{eq:doublets},  the mass of $\sigma$ is
\begin{equation}
m_\sigma^2=\mu_\sigma^2+\frac{\lambda_{H\sigma}v^2}{2}\,.
\label{eq:msigma}
\end{equation}
Lepton number is broken only if one of $\kappa^{R,L}$ and one of $\mu'$ and $\lambda''$ are nonzero, so small values of these couplings are technically natural. If the symmetry is only a $\Z{n}$ with $n\leq 8$, renormalizable terms that change $D$ by $n$ units are also allowed, such as $s \sigma^2$ and $s^3 \sigma$ for $\Z5$. They must be small enough to preserve the excess of DM in the early universe.
\begin{figure}[t]
\centering
\includegraphics[scale=0.8]{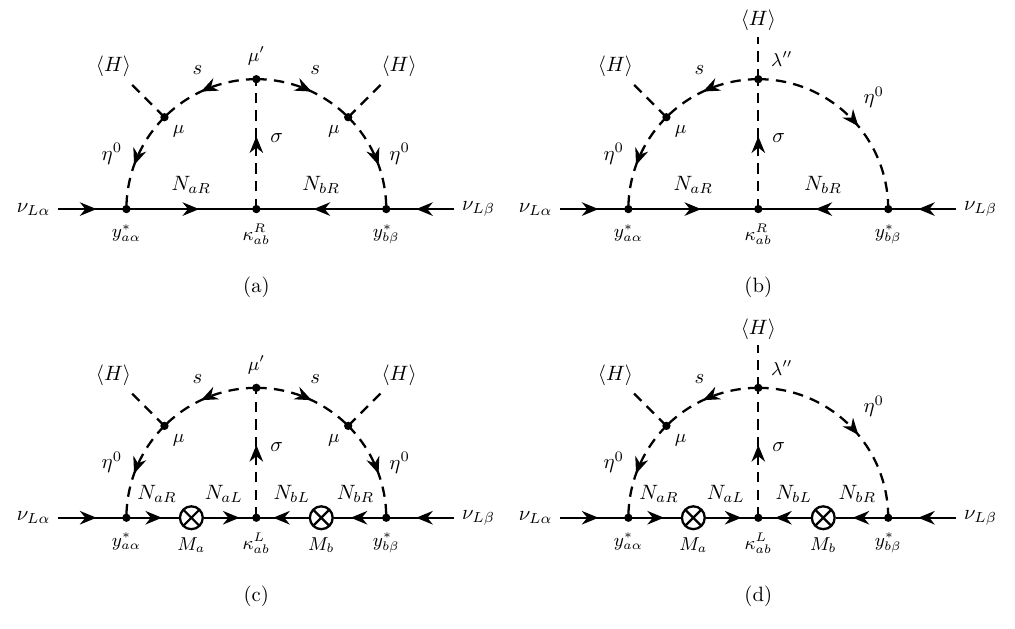}
\caption{Two-loop diagrams for the Majorana neutrino masses of Model A. The crossed circles are the Dirac masses $M_a$ and $M_b$.}
\label{fig:diagA}
\end{figure}
The neutrino masses arise from the diagrams of Fig.~\ref{fig:diagA}. The mass matrix $M_\nu$, defined by $-\mathcal L\supset\frac12\,\overline{(\nu_{\alpha L})^c}\,(M_\nu)_{\alpha\beta}\,\nu_{\beta L}+{\rm h.c.}$, is
\begin{equation}
\begin{aligned}
(M_\nu)_{\alpha\beta}=4\sum_{a,b}y_{a\alpha}^*y_{b\beta}^*\Big\{&\kappa^R_{ab}\Big[\mu'(s_\theta c_\theta)^2I_{ab}+\frac{\lambda''v}{\sqrt2}\,s_\theta c_\theta\,J_{ab}\Big]\\
+\,&\kappa^L_{ab}M_aM_b\Big[\mu'(s_\theta c_\theta)^2\tilde I_{ab}+\frac{\lambda''v}{\sqrt2}\,s_\theta c_\theta\,\tilde J_{ab}\Big]\Big\},
\end{aligned}
\label{eq:MA}
\end{equation}
where $\theta$ is the mixing angle of Eq.~\eqref{eq:mixing}. The integrals over the Euclidean loop momenta $p$ and $q$ are
\begin{align}
I_{ab}&=\int\!\frac{\dd^4p\,\dd^4q}{(2\pi)^8}\,\frac{\mathcal P_-(p)\,\mathcal P_-(q)\;p\cdot q}{(p^2+M_a^2)(q^2+M_b^2)\big[(p+q)^2+m_\sigma^2\big]}\,,\label{eq:KL}\\
J_{ab}&=\frac12\int\!\frac{\dd^4p\,\dd^4q}{(2\pi)^8}\,\frac{\big[\mathcal P_-(p)\,\mathcal P_+(q)+\mathcal P_+(p)\,\mathcal P_-(q)\big]\,p\cdot q}{(p^2+M_a^2)(q^2+M_b^2)\big[(p+q)^2+m_\sigma^2\big]}\,,\label{eq:Jab}\\
\mathcal P_-(p)&=\frac1{p^2+m_{S_1}^2}-\frac1{p^2+m_{S_2}^2}\,,\label{eq:Pminus}\\
\mathcal P_+(p)&=\frac{s_\theta^2}{p^2+m_{S_1}^2}+\frac{c_\theta^2}{p^2+m_{S_2}^2}\,.\label{eq:Pplus}
\end{align}
Here $m_{S_1}$ and $m_{S_2}$ are the masses of the scalars of Eqs.~\eqref{eq:S1} and~\eqref{eq:S2}. The integrals $\tilde I_{ab}$ and $\tilde J_{ab}$ follow from Eqs.~\eqref{eq:KL} and~\eqref{eq:Jab} with $p\cdot q$ replaced by 1. All four integrals are finite. The $\kappa^L$ terms carry the factor $M_aM_b$ and matter mainly for heavy $N_a$.
The Yukawa couplings $y_{a\alpha}$ can be of order one, with each $N_a$ coupled to a single flavor. The products of $\kappa^{R,L}_{ab}$ with $\mu'$ and $\lambda''$ can then be chosen small enough to reproduce the neutrino oscillation data~\cite{Esteban:2026few}.

The model of Ref.~\cite{Ho:2017fte} has the same fields. Its symmetry is a $\Z5$, and the DM is the light scalar with a symmetric relic, whose abundance is set by the annihilation of three DM particles into two antiparticles. At its benchmark points, the annihilation into neutrinos would deplete the spike at $r_0$ in less than $10^3$ years. Here, the relic is asymmetric, so the spike survives with $S_1$ or $N_1$ as the DM. The model of Ref.~\cite{Ma:2007gq} has the same topology with a $\Z3$ symmetry.

\subsection{Model B: Dirac neutrino masses induced at one-loop}
\label{sec:modelB}
\begin{figure}[t]
\centering
\includegraphics[scale=0.8]{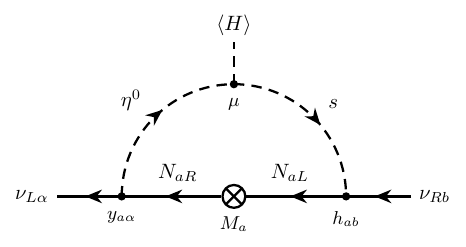}
\caption{One-loop diagram for the Dirac neutrino masses of Model B. The crossed circle is the Dirac mass $M_a$.}
\label{fig:diagB}
\end{figure}

Model B gives the neutrinos Dirac masses at one loop, so lepton number can remain exact~\cite{Farzan:2012sa,Ma:2019coj}. It contains three right-handed neutrinos $\nu_{Ra}$, which carry no dark charge. In the notation of Eq.~\eqref{eq:fieldsA} the fields of the model are
\begin{equation}
\begin{aligned}
N_a&\sim(\mathbf1,\mathbf1)_0, & D&=1,\ L=1, &\qquad\quad s&\sim(\mathbf1,\mathbf1)_0, & D&=1,\ L=0,\\
\nu_{Ra}&\sim(\mathbf1,\mathbf1)_0, & D&=0,\ L=1, & \eta&\sim(\mathbf1,\mathbf2)_{1/2}, & D&=1,\ L=0.
\end{aligned}
\label{eq:fieldsB}
\end{equation}
In addition to the terms of Eqs.~\eqref{eq:Lportal} and~\eqref{eq:scalarpotential}, with the couplings $y_{a\alpha}$ and the Dirac masses $M_a$ of the $N_a$, the Lagrangian contains a single term,
\begin{equation}
-\mathcal L_{\rm B}\supset\sum_{a,b}h_{ab}\,\overline{N_{aL}}\,\nu_{Rb}\,s+{\rm h.c.},
\label{eq:LB}
\end{equation}
where $h$ is a matrix of Yukawa couplings. Lepton number forbids Majorana masses of the $\nu_{Ra}$ and the coupling $\overline{(N_{aR})^c}\,\nu_{Rb}\,s^*$. A $\Z2'$ symmetry under which $s$ and the $\nu_{Ra}$ are odd forbids the mass term $\overline L\tilde H\nu_R$ at tree level. This symmetry is broken only softly, by the coupling $\mu$ of Eq.~\eqref{eq:scalarpotential}. The neutrino masses arise from the diagram of Fig.~\ref{fig:diagB}, which is finite. The mass matrix $M_D$, defined by $-\mathcal L\supset\overline{\nu_{\alpha L}}\,(M_D)_{\alpha b}\,\nu_{Rb}+{\rm h.c.}$, is
\begin{equation}
(M_D)_{\alpha b}=\frac{s_\theta c_\theta}{16\pi^2}\sum_aM_a\,y_{a\alpha}h_{ab}\left[\frac{m_{S_1}^2}{m_{S_1}^2-M_a^2}\,\ln\frac{m_{S_1}^2}{M_a^2}-\frac{m_{S_2}^2}{m_{S_2}^2-M_a^2}\,\ln\frac{m_{S_2}^2}{M_a^2}\right],
\label{eq:MB}
\end{equation}
where $\theta$ is the mixing angle of Eq.~\eqref{eq:mixing}, and $m_{S_1}$ and $m_{S_2}$ are the masses of the scalars of Eqs.~\eqref{eq:S1} and~\eqref{eq:S2}. The Yukawa couplings $y_{a\alpha}$ can again be of order one, and the $h_{ab}$ can be chosen small enough to reproduce the neutrino oscillation data.

The decays $N_1\to S_1\nu_R$ for scalar DM and $S_1\to N_1\bar\nu_R$ for fermion DM produce right-handed neutrinos in the early universe, which add to $N_{\rm eff}$. Their rate is proportional to $|h_1|^2=\sum_b|h_{1b}|^2$. For $|h_1|\gtrsim10^{-7}$ these decays are in thermal equilibrium, and the right-handed neutrinos add at least $0.3$ to $N_{\rm eff}$ for every DM mass in the windows of Figs.~\ref{fig:allowed} and~\ref{fig:fermion_allowed}. The measured value of $N_{\rm eff}$ excludes this at $3\sigma$~\cite{Goldstein:2026iuu}. For $|h_1|=5\times10^{-10}$ we estimate that the lower limits on the DM mass rise by no more than about $2\MeV$. Such small couplings are compatible with the oscillation data, because $N_2$ and $N_3$ are sufficient to generate the masses of two neutrinos. At least one of the two must then couple to more than one flavor, because all three flavors mix. For $M_{2,3}\gtrsim20\GeV$ and Yukawa couplings $y_{2\alpha}$ and $y_{3\alpha}$ of at least $0.03$ these heavier singlets add at most $0.01$ to $N_{\rm eff}$. Both $S_1$ and $N_1$ can then be the DM.

\subsection{Model C: Neutrino masses from vector-like lepton doublet}
\label{sec:modelC}
\begin{figure}[t]
\centering
\includegraphics[scale=0.8]{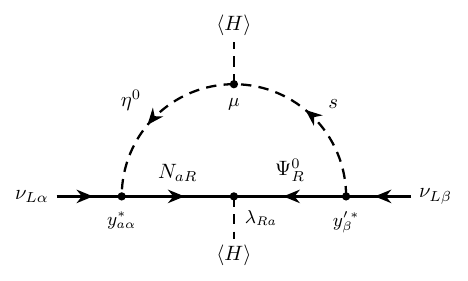}
\caption{One-loop diagram for the Majorana neutrino masses of Model C.}
\label{fig:diagC}
\end{figure}

Majorana neutrino masses can also arise at one loop. Model C achieves this with a vector-like lepton doublet $\Psi=(\Psi^0,\Psi^-)^T$, which couples to the SM lepton doublets through $s$ and to the $N_a$ through the Higgs doublet. In the notation of Eq.~\eqref{eq:fieldsA} the fields of the model are
\begin{equation}
\begin{aligned}
N_a&\sim(\mathbf1,\mathbf1)_0, & D&=1,\ L=1, &\qquad\quad s&\sim(\mathbf1,\mathbf1)_0, & D&=1,\ L=0,\\
\Psi&\sim(\mathbf1,\mathbf2)_{-1/2}, & D&=-1,\ L=1, & \eta&\sim(\mathbf1,\mathbf2)_{1/2}, & D&=1,\ L=0.
\end{aligned}
\label{eq:fieldsC}
\end{equation}
In addition to the terms of Eqs.~\eqref{eq:Lportal} and~\eqref{eq:scalarpotential}, with the couplings $y_{a\alpha}$ and the Dirac masses $M_a$ of the $N_a$, the Lagrangian contains
\begin{equation}
\begin{aligned}
-\mathcal L_{\rm C}\supset{}&M_\Psi\overline{\Psi_L}\Psi_R+\sum_\alpha y'_\alpha\,\overline{L_\alpha}\,\Psi_R\,s\\
&+\sum_a\Big(\lambda_{Ra}\overline{(\Psi_R)^c}\,i\sigma_2H\,N_{aR}+\lambda_{La}\overline{(\Psi_L)^c}\,i\sigma_2H\,N_{aL}\Big)+{\rm h.c.},
\end{aligned}
\label{eq:LC}
\end{equation}
where $M_\Psi$ is the Dirac mass of $\Psi$, and $y'_\alpha$, $\lambda_{Ra}$ and $\lambda_{La}$ are Yukawa couplings. The couplings $\lambda_{Ra}$ and $\lambda_{La}$ break lepton number by two units.

The neutrino masses arise from the diagram of Fig.~\ref{fig:diagC}. It has no chirality flip on the $N$ line, so a small $M_1$ does not suppress it. For $m_{S_1}\ll m_{S_2},M_\Psi$ the mass matrix is
\begin{equation}
\begin{aligned}
(M_\nu)_{\alpha\beta}={}&\frac{s_\theta c_\theta\,v}{16\sqrt2\,\pi^2}\,\frac{m_{S_2}^2}{M_\Psi^2-m_{S_2}^2}\sum_a\lambda_{Ra}\big(y_{a\alpha}^*\,y_{\beta}^{\prime\,*}+y_{\alpha}^{\prime\,*}\,y_{a\beta}^*\big)\\
&\times\left[\frac{M_\Psi^2}{M_\Psi^2-M_a^2}\,\ln\frac{M_\Psi^2}{M_a^2}-\frac{m_{S_2}^2}{m_{S_2}^2-M_a^2}\,\ln\frac{m_{S_2}^2}{M_a^2}\right].
\end{aligned}
\label{eq:MC}
\end{equation}
The contribution of $\lambda_{La}$ has the same flavor structure with a different loop function and can be absorbed in $\lambda_{Ra}$. With a single $\Psi$ the mass matrix has rank two, so that one neutrino is massless at this order. The Yukawa couplings $y_{a\alpha}$ can again be of order one, and $y'_\alpha$ and $\lambda_{Ra}$ can be chosen small enough to reproduce the neutrino oscillation data. The $\Z2$ version of this model, with Majorana DM, is that of Ref.~\cite{Esch:2018ccs}. A version in which the dark symmetry is a gauged $U(1)$ is listed in Ref.~\cite{deBoer:2023phz}.

\subsection{Model D: Scotogenic model with two inert doublets}
\label{sec:modelD}

Model D generates Majorana neutrino masses at one loop without the singlet $s$. A second doublet $\eta'$ with the opposite dark charge takes its place, as in Refs.~\cite{Ma:2013yga,Hagedorn:2018spx,Okada:2020oxh,Herms:2023cyy}. In the notation of Eq.~\eqref{eq:fieldsA} the fields of the model are
\begin{equation}
\begin{aligned}
N_a&\sim(\mathbf1,\mathbf1)_0, & D&=1,\ L=1, &\qquad\quad \eta&\sim(\mathbf1,\mathbf2)_{1/2}, & D&=1,\ L=0,\\
&&&& \eta'&\sim(\mathbf1,\mathbf2)_{1/2}, & D&=-1,\ L=-2.
\end{aligned}
\label{eq:fieldsD}
\end{equation}
The terms with $s$ in Eq.~\eqref{eq:scalarpotential} are absent, and the further terms of the Lagrangian are
\begin{equation}
\begin{aligned}
-\mathcal L_{\rm D}\supset{}&\bigg[\sum_{a,\alpha}y'_{a\alpha}\,\overline{L_\alpha}\,\tilde\eta'(N_{aL})^c+\lambda\,(H^\dagger\eta)(H^\dagger\eta')+{\rm h.c.}\bigg]+\mu_{\eta'}^2|\eta'|^2+\lambda'_2|\eta'|^4\\
&+\lambda'_3|H|^2|\eta'|^2+\lambda'_4|H^\dagger\eta'|^2+\lambda_{\eta\eta'}|\eta|^2|\eta'|^2+\lambda'_{\eta\eta'}|\eta^\dagger\eta'|^2,
\end{aligned}
\label{eq:VD}
\end{equation}
with $\tilde\eta'=i\sigma_2\eta^{\prime*}$, the Yukawa couplings $y'_{a\alpha}$ and the quartic couplings $\lambda$, $\lambda'_{2,3,4}$, $\lambda_{\eta\eta'}$ and $\lambda'_{\eta\eta'}$. The phase of $\eta'$ is chosen such that $\lambda$ is real and negative. The coupling $\lambda$ breaks lepton number by two units. It also mixes $\eta^0$ with $\chi\equiv\eta^{\prime0*}$, which has $D=1$. Equations~\eqref{eq:masses} and~\eqref{eq:S1} to~\eqref{eq:mixing} then hold with $s\to\chi$, $\mu\to\lambda v/\sqrt2$ and $m_s^2\to\mu_{\eta'}^2+(\lambda'_3+\lambda'_4)v^2/2$. The light scalar is $S_1=c_\theta\,\chi+s_\theta\,\eta^0$, so that $Y_\ell=s_\theta\,y_{1\ell}$. Its coupling through $\eta'$, $c_\theta\,y'_{1\ell}$, is negligible in the potential.

\begin{figure}[t]
\centering
\includegraphics[scale=0.8]{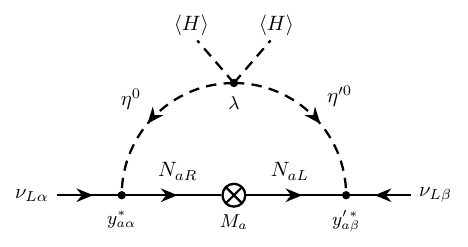}
\caption{One-loop diagram for the Majorana neutrino masses of Model D. The crossed circle is the Dirac mass $M_a$.}
\label{fig:diagD}
\end{figure}

The neutrino masses arise from the diagram of Fig.~\ref{fig:diagD}. The mass matrix is
\begin{equation}
\begin{aligned}
(M_\nu)_{\alpha\beta}=\frac{s_\theta c_\theta}{16\pi^2}\sum_aM_a\big(y_{a\alpha}^*\,y_{a\beta}^{\prime\,*}+y_{a\alpha}^{\prime\,*}\,y_{a\beta}^*\big)\bigg[&\frac{m_{S_1}^2}{m_{S_1}^2-M_a^2}\,\ln\frac{m_{S_1}^2}{M_a^2}\\
&-\frac{m_{S_2}^2}{m_{S_2}^2-M_a^2}\,\ln\frac{m_{S_2}^2}{M_a^2}\bigg].
\end{aligned}
\label{eq:MD}
\end{equation}
The Yukawa couplings $y_{a\alpha}$ can again be of order one, and the $y'_{a\alpha}$ can be chosen small enough to reproduce the neutrino oscillation data. 
The benchmark values $s_\theta=0.2$ and $m_{S_2}=m_{H^\pm}=600\GeV$ have to be changed for this model. Both components of $S_1$ now belong to doublets, and the invisible width of the $Z$ in Eq.~\eqref{eq:zinv} requires nearly maximal mixing, $s_\theta\simeq1/\sqrt2$, for which the $Z$ does not couple to $S_1S_1^*$. The limit on the width $\Gamma(h\to S_1S_1^*)$ of Eq.~\eqref{eq:hinv}, the measured rate of $h \to \gamma \gamma$, perturbative quartic couplings and the stability of the vacuum then require one of the two charged scalars to be lighter than about $200\GeV$.

In all four models the couplings $y_{a\alpha}$ can be large, while a second set of small couplings determines the scale of the neutrino masses. The large couplings can act on a single flavor and determine the relic abundance and the potential in the spike. The spike survives in each of the models, so that a measured change of the flavor composition would probe the dark particles that generate the neutrino masses. 

\subsection{Self-scattering of dark matter}
\label{sec:selfscattering}

The conservation of $D$ forbids the annihilation of two DM particles, but it allows them to scatter off each other. Many collisions within the age of the spike would flatten its density profile~\cite{Shapiro:2014oha}, although the number of DM particles does not change. The interaction of Eq.~\eqref{eq:portal} generates this process at one loop through box diagrams. For scalar DM their divergence and constant part can be absorbed in the quartic coupling of $S_1$, so that only a part that grows with the relative speed remains. For fermion DM the diagrams are finite. With a heavy mediator $S_1$ in the spike of Section~\ref{sec:spike}, the cross section and the condition of less than one collision at $r_0$~\cite{BetancourtKamenetskaia:2025ivl,Chiang:2026dmc} are
\begin{equation}
\sigma_{\rm self}=\frac{|Y_\ell|^8\,m_F^2}{(8\pi)^5\,m_{S_1}^4}\,,\qquad
|Y_\ell|<0.074\left(\frac{m_{S_1}}{0.4\GeV}\right)^{1/2}\left(\frac{10\MeV}{m_F}\right)^{1/8}.
\label{eq:selfbox}
\end{equation}
The couplings on the relic lines of Fig.~\ref{fig:fermion_allowed} exceed this limit by a factor of about two.

This limit is less robust than the condition on the annihilation in Eq.~\eqref{eq:svmax}. One collision marks only the onset of the flattening, and other interactions of the dark sector contribute to the same amplitude. In Model A, for example, the exchange of $\sigma$ has the opposite sign and can cancel the box diagrams. For scalar DM an accuracy of about $30\%$ is sufficient, in addition to a tuning of the quartic coupling. For fermion DM the tuning is about $5\%$ for $Y_e$ and $Y_\tau$, and about $10\%$ for $Y_\mu$. Without fine-tuning the model requires Yukawa coupling relatively small which may not lead to observable effect on flavor triangle. However, other astrophysical effects such as rethermalization~\cite{Alonso-Alvarez:2024gdz} and gravothermal collapse~\cite{Kong:2026piq} can in principle stabilize the spike in presence of self-interactions. A detailed analysis is beyond the scope of this paper, and in the following we assume that self-scattering does not change the spike. In the next section we compute the flavor change that a neutrino telescope would observe. 

\section{Neutrino flavor composition} \label{sec:flavor}
Figures~\ref{fig:allowed} and~\ref{fig:fermion_allowed} show, for one ratio of the mediator and DM masses per coupling, that the coupling that sets the relic abundance can give a potential above the projected reach. The potential itself is not observable, but it changes the flavor composition of the neutrinos. In this section we scan the whole allowed parameter space and compute the flavor composition at Earth of neutrinos produced inside a DM spike. We first describe the spike of NGC~1068 and follow the neutrinos through it. We then scan over the masses and the couplings and compare the composition at Earth with the sensitivity of future neutrino telescopes. We take an asymmetric relic, which does not annihilate, so that the spike stays intact.

\subsection{Gondolo--Silk dark matter spike}
\label{subsec:dm-spike-background}\label{sec:spike}
The adiabatic growth of a supermassive black hole at the center of a galaxy~\cite{Quinlan:1994ed} compresses the surrounding DM into a spike~\cite{Gondolo:1999ef}. We assume that the spike of NGC~1068 formed in this way inside a Navarro-Frenk-White (NFW) halo~\cite{Navarro:1996gj}. The inner cusp of this halo, $\rho\propto r^{-\gamma}$ with $\gamma=1$, then steepens to a spike with the index $\gamma_{\rm sp}=(9-2\gamma)/(4-\gamma)=7/3$. Including the capture of DM by the black hole, the density is~\cite{Dev:2026kqu}
\begin{equation}
\rho_{\rm DM}(r)=\begin{cases}
\rho_{\rm sp}\left(1-\dfrac{4R_{\rm S}}{r}\right)^{3}\left(\dfrac{R_{\rm sp}}{r}\right)^{\gamma_{\rm sp}}, & 4R_{\rm S}\le r\le R_{\rm sp},\\[10pt]
\dfrac{\rho_s}{(r/r_s)(1+r/r_s)^2}\,, & r>R_{\rm sp},
\end{cases}
\label{eq:neutrino-spike-profile}
\end{equation}
and it vanishes for $r<4R_{\rm S}$. Here $R_{\rm S}=2GM_{\rm BH}$ is the Schwarzschild radius of the black hole of mass $M_{\rm BH}$, $R_{\rm sp}$ is the radius of the spike, and $\rho_s$ and $r_s$ are the scale density and the scale radius of the halo. Continuity at $R_{\rm sp}$ fixes $\rho_{\rm sp}$. We use the benchmark of Ref.~\cite{Dev:2026kqu}, with $M_{\rm BH}=10^7M_\odot$, $R_{\rm sp}=700\,{\rm pc}$, $r_s=13\,{\rm kpc}$ and $\rho_s=0.35\GeV\,{\rm cm^{-3}}$, in which the neutrinos are produced at $r_0=10^{-5}\,{\rm pc}\simeq10\,R_{\rm S}$. This radius lies just outside the maximum of the density at $8.75\times10^{-6}\,{\rm pc}$. The density at $r_0$, $\rho_{\rm DM}(r_0)\simeq2.78\times10^{18}\GeV\,{\rm cm^{-3}}$, enters $x_0$ in Eq.~\eqref{eq:xdef}.

The DM in the inner spike moves at a sizable fraction of the speed of light. For its occupation $f_b$ in Eq.~\eqref{eq:densities} we take the isotropic form that reproduces $\rho_{\rm DM}\propto r^{-\gamma_{\rm sp}}$ around a point mass~\cite{Gondolo:1999ef,Shapiro:2016ypb},
\begin{equation}
f_b\propto\left(v_{\rm esc}^2-v^2\right)^{\gamma_{\rm sp}-3/2},\qquad v_{\rm esc}=\left(\frac{R_{\rm S}}{r}\right)^{1/2},
\label{eq:fspike}
\end{equation}
where $v$ is the speed of the DM and $v_{\rm esc}$ is the escape speed. This form neglects the effect of the capture on the orbits and relativistic corrections of order $R_{\rm S}/(2r_0)\simeq0.05$. At $r_0$ it gives $v_{\rm esc}=0.31\,c$. The motion broadens the pole, but far above the pole it lowers the potential at $r_0$ by only $2\%$.

\subsection{Neutrino flavor conversion in the dark matter spike}
\label{sec:propagation}
We follow the neutrinos outward from $r_0$ at fixed energy. They evolve with the Hamiltonian of Eq.~\eqref{eq:hamiltonian} and the potential of Eq.~\eqref{eq:rankone}, which decreases along the path in proportion to $\rho_{\rm DM}(r)$. For fermion DM we also include the exchange of $S_2$, which multiplies $x_\nu$ and $x_{\bar\nu}$ by $1\pm2m_FE_\nu c_\theta^2/(s_\theta^2m_{S_2}^2)$, with the upper sign for neutrinos and the lower sign for antineutrinos. The DM also scatters neutrinos and antineutrinos of the flavor $\ell$ that couples to it out of the beam. We include this loss as an imaginary part $-i\,\Gamma\,n\,n^\dagger/2$ of the potential~\cite{Naumov:2001ci,Nieves:2019izk}. Here $n\,n^\dagger$ is the projector on this flavor, $\Gamma=\rho_{\rm DM}\,\sigma/m$ is the scattering rate, $m$ is the DM mass and $\sigma$ is the cross section of Eqs.~\eqref{eq:sigmas} to~\eqref{eq:sigmauF}. At each radius we average the potential over the momentum distribution of Eq.~\eqref{eq:fspike}, which is essential close to the pole. At $50$ to $200\TeV$ the loss changes the flavor fractions by at most $0.04$, and the average over the DM momenta changes them by less than $0.01$, because the pole lies far below these energies.

The matrix $n\,n^\dagger$ does not commute with the vacuum term, so the DM changes the propagation eigenstates. Let $\widetilde U(r)$ be the matrix whose columns are the eigenvectors of the Hamiltonian at the radius $r$, ordered so that the $i$-th column becomes the mass state $\nu_i$ when the potential vanishes. If the density changes slowly over an oscillation length, a neutrino that starts in the $i$-th eigenstate emerges from the spike as $\nu_i$. On the way to Earth the phases between the mass states average out~\cite{Dev:2026kqu}. A neutrino produced with flavor $\alpha$ then arrives with flavor $\beta$ with the probability~\cite{Abbaslu:2026row}
\begin{equation}
P_{\beta\alpha}=\sum_{i=1}^3|U_{\beta i}|^2\,|\widetilde U_{\alpha i}(r_0)|^2 .
\label{eq:neutrino-spike-adiabatic-probability}
\end{equation}
Without DM $\widetilde U=U$, the standard PMNS mixing matrix. In this adiabatic limit the DM acts only at production, where it changes the share of each mass state in the flux.

The evolution is adiabatic if the oscillation length is much shorter than $r_0$, the scale on which the density changes. The relevant ratio is
\begin{equation}
\frac{|\Delta m^2_{31}|\,r_0}{2E_\nu}\simeq20\left(\frac{100\TeV}{E_\nu}\right)
\label{eq:adiabaticity}
\end{equation}
for the larger mass splitting. The evolution is therefore adiabatic for $\nu_3$. For $\Delta m^2_{21}$ the ratio is only $0.6$ at $100\TeV$, and transitions between $\nu_1$ and $\nu_2$ change the flavor fractions by up to $0.07$ at $50$ to $200\TeV$. We therefore solve the evolution equation numerically and use Eq.~\eqref{eq:neutrino-spike-adiabatic-probability} only to interpret the results.

Neutrino telescopes do not distinguish neutrinos from antineutrinos. We assume that the source emits both in equal amounts and average their probabilities, $P_{\beta\alpha}$ and $\bar P_{\beta\alpha}$. The flavor fractions at Earth are then
\begin{equation}
f_{\beta,\oplus}=\frac{1}{f_{\rm surv}}\sum_\alpha\frac{P_{\beta\alpha}+\bar P_{\beta\alpha}}{2}\,f_{\alpha,S}\,,
\label{eq:neutrino-ternary-fractions}
\end{equation}
where $f_{\alpha,S}$ are the fractions at the source and $f_{\rm surv}$ is the part of the flux that survives the scattering, which follows from $\sum_\beta f_{\beta,\oplus}=1$. For the results at $50$ to $200\TeV$ we average the probabilities with equal weight in $\ln E_\nu$ before we divide by $f_{\rm surv}$. The neutrinos come from pions, which high-energy protons produce in collisions with gas and radiation near the black hole. We consider two sources. If the pions and the muons they produce both decay at high energy, the source gives $(f_{e,S},f_{\mu,S},f_{\tau,S})=(1/3,2/3,0)$~\cite{Learned:1994wg}. In a strong magnetic field the muons can lose their energy before they decay. Only the neutrinos from the pion decay then remain at high energy, and this muon-damped source gives $(0,1,0)$~\cite{Kashti:2005qa}. We use the oscillation parameters of NuFIT~7.0 with the atmospheric data of IceCube, Super-Kamiokande and KM3NeT/ORCA~\cite{Esteban:2026few}.

\subsection{Parameter space scan}
\label{sec:scan}

A mediator heavier than in Figs.~\ref{fig:allowed} and~\ref{fig:fermion_allowed} can give a larger potential. The relic coupling grows with the mediator mass (Eqs.~\eqref{eq:dwave} and~\eqref{eq:svF}), while the potential far above the pole depends only on the coupling and the DM mass (Eq.~\eqref{eq:xdef}). We therefore scan over the DM mass $m$ and the coupling $|Y_\ell|$ of one flavor at a time, and choose the mediator mass $M$ for which the relic line passes through each point. A lighter mediator also gives the observed abundance, because the relic is asymmetric, but the laboratory bounds on $|Y_\ell|$ are then at least as strong. The scan thus contains every allowed pair of $m$ and $|Y_\ell|$.

We impose all laboratory bounds of Section~\ref{sec:interaction}, the perturbativity limit, and the limits $m_{S_1}>10\MeV$ and $m_F>13\MeV$ from $N_{\rm eff}$. As in Figs.~\ref{fig:allowed} and~\ref{fig:fermion_allowed}, we take $m_{S_2}=m_{H^\pm}=600\GeV$ and $s_\theta=0.2$. Other mixing angles and heavy scalars between $400\GeV$ and $1\TeV$ raise the largest allowed $|Y_\ell|^2$ by at most $30\%$. The SN~1987A bound of Eq.~\eqref{eq:SNcrit} excludes none of the points with a potential above the reach. We do not impose the bound from the neutrino flux of NGC~1068, which depends on the unknown flux of the source.

\begin{table}[tbp]
\centering
\renewcommand{\arraystretch}{1.1}
\setlength{\tabcolsep}{3.6pt}
\begin{tabular}{|c|c|cccc|c|ccc|ccc|}
\hline\hline
 & & \multicolumn{4}{c|}{Largest potential} & \multicolumn{7}{c|}{Flavor fractions at Earth}\\
 & & & & & & & \multicolumn{3}{c|}{pion decay} & \multicolumn{3}{c|}{muon-damped}\\
DM & Coupling & $m$ [MeV] & $|Y_\ell|$ & $M/m$ & $x_0$ & & $\nu_e$ & $\nu_\mu$ & $\nu_\tau$ & $\nu_e$ & $\nu_\mu$ & $\nu_\tau$\\
\hline
\multicolumn{6}{|c|}{\multirow{2}{*}{no DM}} & NO & 0.32 & 0.34 & 0.33 & 0.21 & 0.41 & 0.38\\
\multicolumn{6}{|c|}{} & IO & 0.32 & 0.34 & 0.34 & 0.21 & 0.41 & 0.38\\
\hline
\multirow{6}{*}{Scalar} & \multirow{2}{*}{$Y_e$} & \multirow{2}{*}{12.2} & \multirow{2}{*}{0.245} & \multirow{2}{*}{36} & \multirow{2}{*}{1.7} & NO & 0.36 & 0.31 & 0.33 & 0.51 & 0.24 & 0.25\\
 & & & & & & IO & 0.31 & 0.35 & 0.34 & 0.31 & 0.37 & 0.32\\
\cline{2-13}
 & \multirow{2}{*}{$Y_\mu$} & \multirow{2}{*}{31} & \multirow{2}{*}{0.125} & \multirow{2}{*}{11} & \multirow{2}{*}{0.069} & NO & 0.32 & 0.34 & 0.34 & 0.18 & 0.43 & 0.39\\
 & & & & & & IO & 0.33 & 0.34 & 0.33 & 0.19 & 0.41 & 0.40\\
\cline{2-13}
 & \multirow{2}{*}{$Y_\tau$} & \multirow{2}{*}{10} & \multirow{2}{*}{0.281} & \multirow{2}{*}{46} & \multirow{2}{*}{3.4} & NO & 0.45 & 0.30 & 0.25 & 0.31 & 0.41 & 0.28\\
 & & & & & & IO & 0.28 & 0.38 & 0.33 & 0.06 & 0.51 & 0.43\\
\hline
\multirow{6}{*}{Fermion} & \multirow{2}{*}{$Y_e$} & \multirow{2}{*}{13} & \multirow{2}{*}{0.27} & \multirow{2}{*}{65} & \multirow{2}{*}{0.92} & NO & 0.34 & 0.33 & 0.33 & 0.42 & 0.27 & 0.31\\
 & & & & & & IO & 0.31 & 0.35 & 0.34 & 0.31 & 0.37 & 0.32\\
\cline{2-13}
 & \multirow{2}{*}{$Y_\mu$} & \multirow{2}{*}{13} & \multirow{2}{*}{0.131} & \multirow{2}{*}{31} & \multirow{2}{*}{0.22} & NO & 0.31 & 0.34 & 0.35 & 0.14 & 0.45 & 0.41\\
 & & & & & & IO & 0.34 & 0.33 & 0.33 & 0.19 & 0.40 & 0.41\\
\cline{2-13}
 & \multirow{2}{*}{$Y_\tau$} & \multirow{2}{*}{13} & \multirow{2}{*}{0.308} & \multirow{2}{*}{74} & \multirow{2}{*}{1.2} & NO & 0.41 & 0.31 & 0.27 & 0.28 & 0.42 & 0.30\\
 & & & & & & IO & 0.28& 0.38 & 0.34 & 0.08 & 0.50 & 0.43\\
\hline\hline
\end{tabular}
\caption{Largest allowed potential for one coupling at a time, with the DM mass $m$, the coupling $|Y_\ell|$, the mediator mass $M$ and $x_0$ of Eq.~\eqref{eq:xdef}. The last columns give the flavor fractions of Eq.~\eqref{eq:neutrino-ternary-fractions} at $50$ to $200\TeV$ for the pion-decay and the muon-damped source with normal (NO) and inverted ordering (IO), first without DM and then at the largest potential.}
\label{tab:scan}
\end{table}

Table~\ref{tab:scan} gives the largest allowed potential for each coupling and the resulting flavor fractions at Earth. The potential grows as $|Y_\ell|^2/m^2$ and is therefore largest for light DM. For fermion DM and for scalar DM coupled to $\nu_\tau$ the largest value lies at the $N_{\rm eff}$ limit. For scalar DM coupled to $\nu_e$ or $\nu_\mu$ it lies where the range of the NA62 searches for kaon decays ends. At these points the $W$ mass limits $Y_e$, CKM unitarity limits $Y_\mu$, and the $\tau$ decays limit $Y_\tau$. The gain over the mass ratios of Figs.~\ref{fig:allowed} and~\ref{fig:fermion_allowed} is largest for scalar DM coupled to $\nu_e$, where $x_0$ now exceeds $x_{95}$ by a factor of about $65$ instead of about three. For normal ordering the composition can lie outside the region projected for 2040~\cite{Bustamante:2026fxa} for DM masses up to about $110\MeV$ with a coupling to $\nu_e$ and up to about $30$ to $45\MeV$ with a coupling to $\nu_\tau$. With a coupling to $\nu_\mu$ this requires fermion DM below about $23\MeV$ or scalar DM close to $31\MeV$. For inverted ordering the mass range is smaller for $\nu_e$, larger for $\nu_\tau$ and absent for $\nu_\mu$.

\subsection{Flavor composition at Earth}
\label{sec:flavorresults}

\begin{figure}[tbp]
\centering
\includegraphics[width=\textwidth]{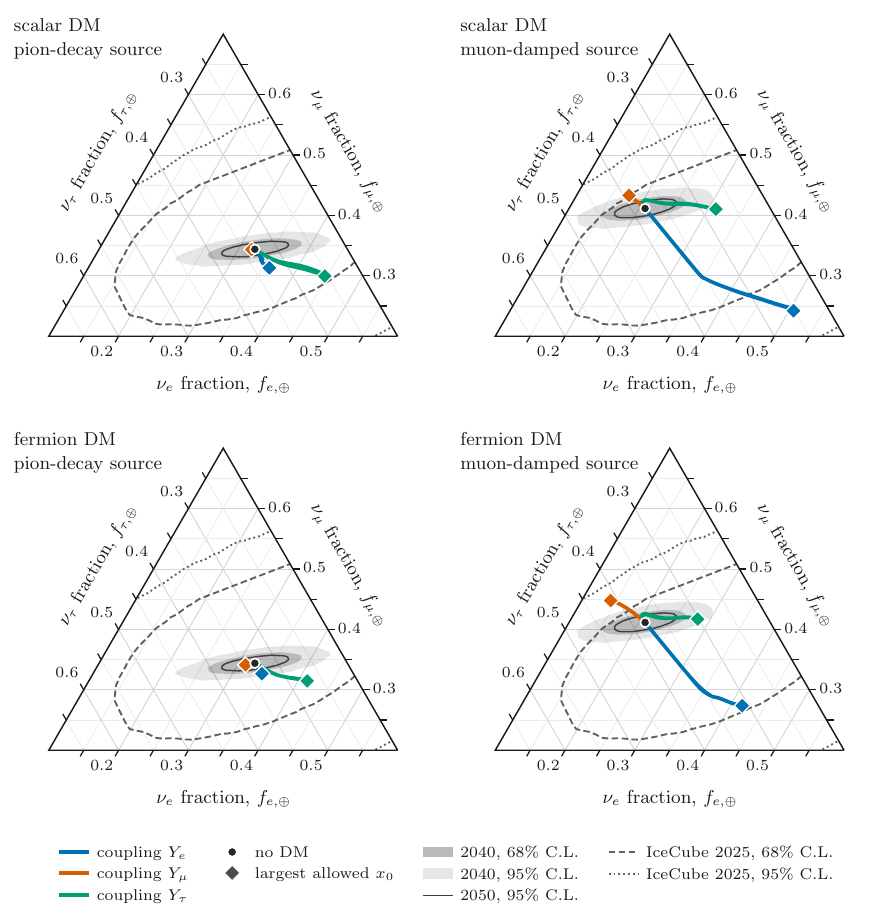}
\caption{Flavor composition at Earth at $50$ to $200\TeV$ for complex scalar DM (top) and Dirac fermion DM (bottom), for a pion-decay source (left) and a muon-damped source (right) with normal ordering. Each colored band contains the results for all allowed DM masses, mediator masses and couplings if the DM couples to a single flavor. The bands start at the composition without DM (dots) and end at the largest allowed potential (diamonds, Table~\ref{tab:scan}). The gray regions and the thin solid line show the projections for 2040 and 2050~\cite{Bustamante:2026fxa}, and the dashed and dotted lines show the IceCube measurement~\cite{IceCube:2025ole}.}
\label{fig:flavor}
\end{figure}

\begin{figure}[tbp]
\centering
\includegraphics[width=\textwidth]{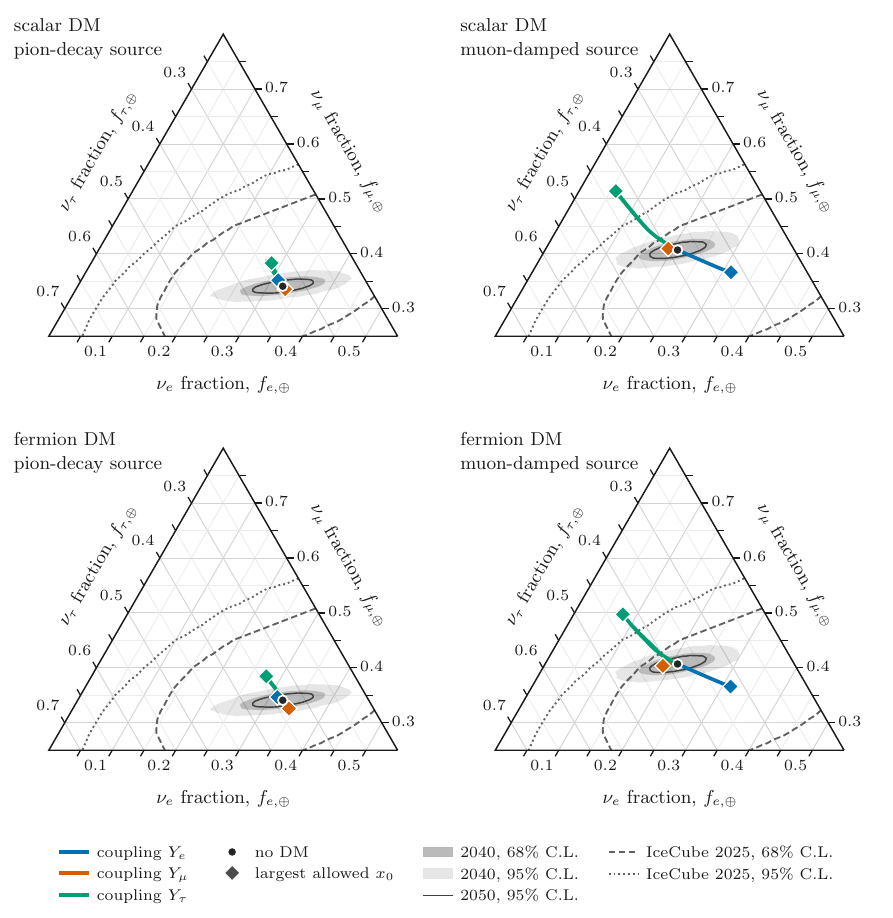}
\caption{Flavor composition at Earth at $50$ to $200\TeV$ for inverted ordering, for complex scalar DM (top) and Dirac fermion DM (bottom) and for a pion-decay source (left) and a muon-damped source (right). Each colored band contains the results for all allowed DM masses, mediator masses and couplings if the DM couples to a single flavor. The bands start at the composition without DM (dots) and end at the largest allowed potential (diamonds, Table~\ref{tab:scan}). The gray regions and the thin solid line show the projections for 2040 and 2050~\cite{Bustamante:2026fxa}, and the dashed and dotted lines show the IceCube measurement~\cite{IceCube:2025ole}.}
\label{fig:flavor_io}
\end{figure}

Figures~\ref{fig:flavor} and~\ref{fig:flavor_io} show the flavor composition at Earth for all points of the scan, for normal and inverted ordering, respectively. We compare it with the projections for neutrino telescopes in 2040 and 2050~\cite{Bustamante:2026fxa}, centered on the composition of the same source without DM, and with the measurement of IceCube~\cite{IceCube:2025ole}. Both apply to the diffuse flux. As in Ref.~\cite{Dev:2026kqu}, we assume that this flux comes from AGNs with the same spike as our benchmark. Sources with a weaker spike or without one would reduce the shift.

For each coupling the points lie on a narrow band. Far above the pole of Eq.~\eqref{eq:res} the composition at a given energy depends mainly on the source, on the flavor that couples and on $x_0$, and the scan determines how far it moves along the band. The bands therefore hold approximately for any model with the same spike in which the potential acts on a single flavor, falls as $1/E_\nu$ and is equal for neutrinos and antineutrinos. The composition also changes with the energy, because at higher energies the transitions between $\nu_1$ and $\nu_2$ become more frequent and the absorption becomes weaker. Between $10$ and $100\TeV$ this changes the flavor fractions by less than $0.05$ for most of the allowed points and by up to $0.1$ at the largest potentials.

The direction of the bands follows from Eq.~\eqref{eq:neutrino-spike-adiabatic-probability}. Once $x_0$ is of order $\Delta m^2_{21}/\Delta m^2_{31}\simeq0.03$, the potential redistributes the flux between $\nu_1$ and $\nu_2$. A potential on $\nu_e$ moves the $\nu_\mu$ of a muon-damped source from $\nu_2$ to $\nu_1$, the mass state with the largest $\nu_e$ content, and a potential on $\nu_\mu$ moves them away from $\nu_1$. A pion-decay source contains similar shares of $\nu_1$ and $\nu_2$ and changes little. Once $x_0$ is of order one, the coupled flavor emerges from the spike mostly as the heaviest mass state, which is $\nu_3$ for normal ordering and $\nu_2$ for inverted ordering.

For normal ordering $\nu_3$ contains almost no $\nu_e$, and the $\nu_e$ fraction at Earth grows if the source emits little of the coupled flavor. The shift is largest for a coupling to $\nu_e$, with which half of the neutrinos from a muon-damped source can arrive as $\nu_e$. With a coupling to $\nu_\tau$ the flux from a pion-decay source can arrive with $\nu_e$ as the largest component and $\nu_\tau$ as the smallest. A coupling to $\nu_\mu$ instead lowers the $\nu_e$ fraction of a muon-damped source. Scalar DM gives a larger shift than fermion DM for $Y_e$ and $Y_\tau$, while fermion DM gives the larger shift for $Y_\mu$.

For inverted ordering a potential on $\nu_\tau$ has the largest effect. The $\nu_\mu$ of a muon-damped source then emerge from the spike mostly as $\nu_3$, and the $\nu_e$ fraction falls to $0.06$. The present IceCube measurement already disfavors this composition at $95\%$ C.L., while it allows all points for normal ordering. A potential on $\nu_e$ has a smaller effect than for normal ordering. A potential on $\nu_\mu$ does not move the composition out of the 2040 region.

At the largest potentials the spike also absorbs neutrinos, up to $20\%$ at $50$ to $200\TeV$ for scalar DM and $5\%$ for fermion DM. The loss grows toward lower energies. For normal ordering and couplings to $\nu_e$ and $\nu_\tau$ the spike would absorb more than half of the $\nu_\mu$ flux of NGC~1068 at $1.5$ to $15\TeV$. If we require a loss of less than $30\%$, as in Section~\ref{sec:nuDM}, the largest potentials for these couplings are smaller but still exceed the 2040 reach. The shift also depends on where the neutrinos are produced. If they are produced at $100\,R_{\rm S}$ instead of $r_0\simeq10\,R_{\rm S}$, the largest shifts of the $\nu_e$ fraction are reduced to less than one third.

Future telescopes can thus test couplings to $\nu_e$ and $\nu_\tau$ for either ordering, and a coupling to $\nu_\mu$ mainly for fermion DM and normal ordering. The three couplings move the composition in different directions, and a measured shift could show which flavor couples to the DM if the source is known.

\section{Discussion and conclusion}
\label{sec:conclusion}

We have studied how neutrino-DM interactions can change the flavor composition of high-energy neutrinos that are produced in a DM spike near a supermassive black hole. We first derived the neutrino potential in a DM background  for the case of fermion, scalar and vector DM and for  spin-$(0,\,\frac{1}{2},\,1)$ mediators . Our results hold for any isotropic momentum distribution of the DM. They also hold for neutrino energies near the resonance, where the usually quoted limits of cold DM fail. We then studied the lepton-portal interaction models, in which either a light complex scalar or a gauge-singlet Dirac fermion is the DM. For the DM masses of interest the resonance lies at GeV energies, far below the energies of the observed neutrinos. The mixing at production is then independent of the neutrino energy, and the composition on Earth changes only slowly with it.

An observable change requires the high density of a DM spike, and the interaction that causes the change can also destroy the spike. The spike survives only if the DM does not annihilate. The DM must therefore be an asymmetric relic with an exactly conserved dark $U(1)$ quantum number. The symmetry can be a global $U(1)_D$ or its subgroup $\Z{n}$ with $n$ sufficiently large so that the symmetry acts practically as a $U(1)$. The light DM candidates of the minimal scotogenic model are their own antiparticles and do not meet this condition.

We have found regions of parameters with a stable DM spike that are consistent with the laboratory and cosmological bounds, and in which the coupling that sets the relic abundance also gives an observable $\nu-{\rm DM}$ potential. For normal ordering of the neutrino masses they lie at DM masses between about $10$ and $110\MeV$. They exist for scalar DM coupled to $\nu_e$ or $\nu_\tau$ and for fermion DM coupled to any one flavor. A coupling to $\nu_e$ can raise the $\nu_e$ fraction on Earth from $1/5$ to $1/2$ if the source is muon-damped. With a coupling to $\nu_\tau$ the neutrinos from a pion-decay source can arrive with $\nu_e$ as the largest component and $\nu_\tau$ as the smallest. For inverted ordering a coupling to $\nu_\tau$ has the largest effect, and the present IceCube measurement already disfavors the largest of these potentials if the source is muon-damped. The three couplings move the composition in different directions. If the source is known, a measured shift could therefore show which flavor couples to the DM. The shift becomes smaller if the neutrinos are produced farther from the black hole.

The dark fields that create the potential can also generate the neutrino masses. We have presented four radiative models with an exactly conserved dark $U(1)$ symmetry, three with Majorana neutrino masses and one with Dirac masses. The DM spike survives in each of these models, and each can reproduce the oscillation data as long as the $\nu-{\rm DM}$ potential arises from couplings to a single flavor.

Several measurements can test this scenario. More precise data on kaon and $\tau$ decays, the $W$ mass and CKM unitarity can probe the allowed regions further. For normal ordering and the largest potentials on $\nu_e$ and $\nu_\tau$ the spike also absorbs most of the TeV $\nu_\mu$ flux from NGC~1068. An independent estimate of the emitted flux would therefore test these couplings. Future neutrino telescopes are expected to measure the flavor composition much more precisely. Sources of known composition would help to distinguish an interaction with DM from a change of the conditions in the source. A shift from the composition expected for the source could be a signal of asymmetric DM. In our models the same dark fields generate the neutrino masses, so that neutrinos from the vicinity of a black hole could provide information on both the nature of DM and the origin of neutrino masses.

\acknowledgments
BD and AT wish to acknowledge the Center for Theoretical Underground Physics and Related Areas
(CETUP*) and the Institute for Underground Science at SURF for hospitality and for
providing a stimulating environment, where part of this work was done. KSB, SB and BD also thank the organizers of PPP 2026 at University of Kansas for local hospitality, where a part of this work was done and some preliminary results presented. 
The work of KSB and SB is supported in part by the U.S. Department of Energy under grant number
DE-SC0016013. The work of BD is partly supported by the U.S. Department of Energy
under grant No. DE-SC0017987 and by a Humboldt Fellowship from the Alexander von
Humboldt Foundation. We used Claude Opus~5.6 (Anthropic) for developing the numerical codes, making plots, and editing parts of the text. 

\appendix

\section{Derivation of the neutrino potential}
\label{app:potential}

In this appendix we derive the entries of Table~\ref{tab:potentials}. We present all steps for the case of a Dirac fermion DM $\psi$ with a scalar mediator $S$ in the $s$ and $u$-channels. Then we outline the changes that need to be made to derive the other entries of Table~\ref{tab:potentials}, and finally discuss the $t$-channel exchange diagram.

The interaction $-g_\alpha\,\bar\nu_\alpha P_R\,\psi\,S+{\rm h.c.}$ of Eq.~\eqref{eq:gen_int} generates the neutrino self-energy at one loop. The DM enters through the propagator of $\psi$, which in a medium has the additional part~\cite{Nieves:2018vxl}
\begin{equation}
iS_\psi^{\rm med}(q)=-2\pi\,(\slashed{q}+m_\psi)\,\delta(q^2-m_\psi^2)\left[\Theta(q^0)\,f_\psi(\vec q)+\Theta(-q^0)\,\bar f_\psi(-\vec q)\right].
\label{eq:Smed}
\end{equation}
The heavier mediator is assumed to be absent from the medium and has the vacuum propagator. After subtraction of the vacuum contribution the self-energy is
\begin{equation}
-i\,\Sigma_{\beta\alpha}(k)=\int\!\frac{\dd^4q}{(2\pi)^4}\,(-ig_\beta P_R)\,iS_\psi^{\rm med}(q)\,(-ig_\alpha^*P_L)\,\frac{i}{(k-q)^2-m_S^2+i\epsilon}\,.
\label{eq:Sigmaloop}
\end{equation}
The projectors remove the mass term from the numerator, since $P_R(\slashed{q}+m_\psi)P_L=\slashed{q}P_L$. The delta function $\delta(q^2-m_\psi^2)=\left[\delta(q^0-E_q)+\delta(q^0+E_q)\right]/(2E_q)$ puts $\psi$ on shell. We integrate over $q^0$ and replace $\vec q$ by $-\vec q$ in the term with $q^0=-E_q$. The result is
\begin{equation}
\Sigma_{\beta\alpha}(k)=-C_{\beta\alpha}\int\!\frac{\dd^3q}{(2\pi)^3}\,\frac{\slashed{q}P_L}{2E_q}\left[\frac{f_\psi(\vec q)}{(k-q)^2-m_S^2+i\epsilon}-\frac{\bar f_\psi(\vec q)}{(k+q)^2-m_S^2+i\epsilon}\right],
\label{eq:Sigmaonshell}
\end{equation}
where $C_{\beta\alpha}=g_\beta g_\alpha^*$ and $q^\mu=(E_q,\vec q)$. The first term describes the scattering on particles in the $u$-channel and the second term the scattering on antiparticles in the $s$-channel. The relative minus sign arises because the numerator changes sign under $q^\mu\to-q^\mu$.

The potential follows from the trace in Eq.~\eqref{eq:SigmaV}. This trace selects the function $b$ of Eq.~\eqref{eq:Sigmaform}, because ${\rm Tr}[\slashed{k}\,\slashed{k}\,P_L]=2k^2=0$ and ${\rm Tr}[\slashed{k}\,\slashed{u}\,P_L]=2\,k\cdot u=2E_\nu$. For $k^2=0$ and $q^2=m_\psi^2$ we have
\begin{equation}
{\rm Tr}\left[\slashed{k}\,\slashed{q}\,P_L\right]=2\,k\cdot q\,,\qquad (k\mp q)^2-m_S^2=-\left(\Delta\pm2\,k\cdot q\right),
\label{eq:tracekq}
\end{equation}
with $\Delta=m_S^2-m_\psi^2$. The symbol $\Re$ in Eq.~\eqref{eq:SigmaV} stands for the Hermitian part in flavor space. The matrix $C_{\beta\alpha}$ is Hermitian, so that $\Re$ acts only on the loop integral and selects its principal value, while the phases of the couplings remain in $C_{\beta\alpha}$. The potential is
\begin{align}
(V_\nu^{\rm DM})_{\beta\alpha}&=\frac{1}{2E_\nu}\,\Re\,{\rm Tr}\left[\slashed{k}\,\Sigma_{\beta\alpha}(k)\right]\nonumber\\
&=C_{\beta\alpha}\,{\rm PV}\!\int\!\frac{\dd^3q}{(2\pi)^3}\,\frac{k\cdot q}{2E_qE_\nu}\left[\frac{f_\psi(\vec q)}{\Delta+2\,k\cdot q}-\frac{\bar f_\psi(\vec q)}{\Delta-2\,k\cdot q}\right]\nonumber\\
&=C_{\beta\alpha}\,\mathcal{I}_\psi[f_\psi,\bar f_\psi;\Delta]\,.
\label{eq:Vpsi}
\end{align}
This is the integral of Eq.~\eqref{eq:Ib}. It holds for any momentum distribution of the DM. The potential of antineutrinos follows from $k^\mu\to-k^\mu$, which exchanges $f_\psi$ and $\bar f_\psi$, and from $C_{\beta\alpha}\to C_{\beta\alpha}^*$.

\paragraph{Angular integration.} For an isotropic distribution we choose the polar axis along $\vec k$ and denote by $z$ the cosine of the angle between $\vec k$ and $\vec q$. Then $k\cdot q=E_\nu(E_q-qz)$ and $d^3q=2\pi q^2\,dq\,dz$, and the integral becomes
\begin{equation}
\mathcal{I}_\psi[f_\psi,\bar f_\psi;\Delta]=\frac{1}{8\pi^2}\int_0^\infty\!\dd q\,\frac{q^2}{E_q}\;{\rm PV}\!\int_{-1}^{1}\!\dd z\,(E_q-qz)\left[\frac{f_\psi(q)}{\Delta+2\,k\cdot q}-\frac{\bar f_\psi(q)}{\Delta-2\,k\cdot q}\right].
\label{eq:Ipolar}
\end{equation}
To integrate over $z$ we separate the constant part of the integrand,
\begin{align}
{\rm PV}\!\int_{-1}^{1}\!\dd z\,\frac{E_q-qz}{\Delta\pm2E_\nu(E_q-qz)}
&=\pm\frac{1}{2E_\nu}\,{\rm PV}\!\int_{-1}^{1}\!\dd z\left[1-\frac{\Delta}{\Delta\pm2E_\nu(E_q-qz)}\right]\nonumber\\
&=\pm\frac{1}{E_\nu}\left[1-\frac{\Delta}{4E_\nu q}\ln\left|\frac{\Delta\pm2E_\nu E_q+2E_\nu q}{\Delta\pm2E_\nu E_q-2E_\nu q}\right|\right].
\label{eq:zint}
\end{align}
The square bracket in the last line is the function $h_\pm(q)$ of Eq.~\eqref{eq:hpm}. For the antiparticles the lower sign cancels the minus sign in Eq.~\eqref{eq:Ipolar}, and we obtain Eq.~\eqref{eq:Ib_iso}.

\paragraph{Cold limit.} For nonrelativistic DM we expand $h_\pm$ in the momentum $q$. Away from the pole, where $2E_\nu q\ll|\Delta\pm2E_\nu E_q|$, the logarithm is
\begin{equation}
\ln\left|\frac{\Delta\pm2E_\nu E_q+2E_\nu q}{\Delta\pm2E_\nu E_q-2E_\nu q}\right|=\frac{4E_\nu q}{\Delta\pm2E_\nu E_q}+\frac{2}{3}\left(\frac{2E_\nu q}{\Delta\pm2E_\nu E_q}\right)^{3}+\mathcal{O}(q^5)\,,
\label{eq:logexp}
\end{equation}
so that
\begin{equation}
h_\pm(q)=\pm\frac{2E_\nu E_q}{\Delta\pm2E_\nu E_q}-\frac{\Delta}{3}\,\frac{(2E_\nu q)^2}{(\Delta\pm2E_\nu E_q)^3}+\mathcal{O}(q^4)\,.
\label{eq:hexp}
\end{equation}
The factor $E_q$ in the numerator of the first term cancels the factor $1/E_q$ in Eq.~\eqref{eq:Ib_iso}. At leading order we keep this term and set $E_q=m_\psi$ in its denominator. A Dirac fermion has $d_\psi=2$, so that Eq.~\eqref{eq:densities} gives $\int_0^\infty \dd q\,q^2f_\psi(q)=\pi^2n_\psi$ and the same relation for the antiparticles. We obtain
\begin{equation}
(V_\nu^{\rm DM})_{\beta\alpha}=\frac{C_{\beta\alpha}}{4}\left[\frac{n_\psi}{\Delta+2m_\psi E_\nu}-\frac{\bar n_\psi}{\Delta-2m_\psi E_\nu}\right],
\label{eq:Vpsicold}
\end{equation}
in agreement with Eq.~\eqref{eq:Ib_cold}.

The next order in the DM velocity $v=q/m_\psi$ has two sources. The energy $E_q\simeq m_\psi(1+v^2/2)$ changes the denominator of the first term in Eq.~\eqref{eq:hexp}, and the second term of Eq.~\eqref{eq:hexp} contributes. With $\Delta=2m_\psi E_{\rm res}$ the two corrections multiply the term with $\bar n_\psi$ by
\begin{equation}
1+\langle v^2\rangle\left[\frac{E_\nu}{2(E_{\rm res}-E_\nu)}+\frac{E_\nu E_{\rm res}}{3(E_{\rm res}-E_\nu)^2}\right]=1+\frac{\langle v^2\rangle}{6}\,\frac{E_\nu\,(5E_{\rm res}-3E_\nu)}{(E_\nu-E_{\rm res})^2}\,,
\label{eq:coldnext}
\end{equation}
and the term with $n_\psi$ by the same factor with $E_{\rm res}\to-E_{\rm res}$. The cold limit therefore holds for $|E_\nu-E_{\rm res}|\gg\langle v^2\rangle^{1/2}E_{\rm res}$.

\paragraph{Other entries in the $s$ and $u$-channels.} The same steps apply to a complex scalar $\phi$ with a fermion mediator $F$. The additional part of the propagator of $\phi$ is $2\pi\,\delta(q^2-m_\phi^2)$ times the bracket of Eq.~\eqref{eq:Smed} with $f_\phi$ and $\bar f_\phi$. It has the opposite sign because $\phi$ is a boson. The numerator now comes from the propagator of $F$, and the projectors remove the mass $m_F$ from it. This gives
\begin{equation}
\Sigma_{\beta\alpha}(k)=C_{\beta\alpha}\int\!\frac{\dd^3q}{(2\pi)^3}\,\frac{1}{2E_q}\left[\frac{(\slashed{k}-\slashed{q})P_L\,f_\phi(\vec q)}{(k-q)^2-m_F^2+i\epsilon}+\frac{(\slashed{k}+\slashed{q})P_L\,\bar f_\phi(\vec q)}{(k+q)^2-m_F^2+i\epsilon}\right].
\label{eq:Sigmaphi}
\end{equation}
The trace with $\slashed{k}$ is $-2\,k\cdot q$ for the first term and $+2\,k\cdot q$ for the second. The denominators are $(k\mp q)^2-m_F^2=-(\Delta\pm2\,k\cdot q)$, and the potential is $C_{\beta\alpha}\,\mathcal{I}_\phi[f_\phi,\bar f_\phi;\Delta]$ with $\Delta=m_F^2-m_\phi^2$.

A vector field of mass $m_V$ and momentum $p$ enters with the polarization sum $-g_{\mu\nu}+p_\mu p_\nu/m_V^2$. We use $\gamma^\mu\slashed{a}\gamma_\mu=-2\slashed{a}$ and $\slashed{p}\,\slashed{a}\,\slashed{p}=2(p\cdot a)\,\slashed{p}-p^2\slashed{a}$, where $a^\mu$ is the momentum of the fermion in the loop. The polarization sum then multiplies $k\cdot q$ in Eq.~\eqref{eq:Vpsi} by
\begin{align}
&2+\frac{m_\psi^2}{m_X^2} && \text{for fermion DM with a vector mediator $X$,} \label{eq:tracepsiX}\\
&2+\frac{m_F^2}{m_B^2}-\frac{\Delta\pm2\,k\cdot q}{m_B^2} && \text{for vector DM with a fermion mediator $F$,} \label{eq:traceBF}
\end{align}
with the upper sign for particles and the lower sign for antiparticles. The last term of Eq.~\eqref{eq:traceBF} cancels the denominators in Eq.~\eqref{eq:Vpsi}. For an isotropic distribution $k\cdot q$ averages to $E_\nu E_q$, and with $d_B=3$ this term gives
\begin{equation}
-\frac{C_{\beta\alpha}}{m_B^2}\int\!\frac{\dd^3q}{(2\pi)^3}\,\frac{k\cdot q}{2E_qE_\nu}\left[f_B(\vec q)-\bar f_B(\vec q)\right]=-C_{\beta\alpha}\,\frac{n_B-\bar n_B}{6m_B^2}\,,
\label{eq:contact}
\end{equation}
which is the contact term of Table~\ref{tab:potentials}. For a real field both terms contain the same occupation, $\bar f_b=f_b$, and the density $n_b$ counts every particle once.

\paragraph{Exchange in the $t$-channel.} The mediator now couples to two neutrinos at one vertex and to the DM at the other, and it carries the momentum transfer, which vanishes in the forward scattering limit. For a scalar mediator $S$ of mass $m_S$ and a vector mediator $X$ of mass $m_X$ we write
\begin{align}
  \mathcal L_S &\supset -\tfrac12 m_S^2 S^2
     - S\left(\tfrac12\,\overline{\nu^c}\,y_S P_L\nu + \text{h.c.} + J_b\right),\label{eq:LagS} \\
  \mathcal L_X &\supset \tfrac12 m_X^2 X_\mu X^\mu
     - X_\mu\left(\bar\nu\, G_\nu\gamma^\mu P_L\nu + g_b J_b^\mu\right),\label{eq:LagX}
\end{align}
where $\nu^c$ is the charge-conjugate neutrino field, $y_S$ is a symmetric Majorana coupling matrix, $G_\nu$ is a Hermitian flavor matrix and $g_b$ is the vector charge of the DM. The scalar source, which includes its coupling to $S$, is
\begin{equation}
  J_b = h_\psi\,\bar\psi\psi,\quad \quad
        \kappa_\phi\,\phi^\dagger\phi\ \ (\kappa_\phi\phi^2/2),\quad \quad
        \kappa_B\,B_\mu^\dagger B^\mu\ \ (\kappa_B B_\mu B^\mu/2)
  \label{eq:Jb}
\end{equation}
for a Dirac fermion, a complex (real) scalar and a complex (real) vector, respectively. Their expectation values all involve the integral
\begin{equation}
  {\cal I}_b^+ [f_b,\bar f_b] \equiv d_b\int\!\frac{\dd^3q}{(2\pi)^3}\,
  \frac{f_b(\vec q)+\bar f_b(\vec q)}{E_q}
  \;\xrightarrow{\ \rm cold\ }\; \frac{n_b+\bar n_b}{m},
  \label{eq:Iplus}
\end{equation}
where for a real field only the single occupation $f_b$ is kept. Then
\begin{equation}
  \langle J_b\rangle = h_\psi m_\psi {\cal I}_\psi^+,\qquad
  \tfrac12\kappa_\phi {\cal I}_\phi^+,\qquad
  -\tfrac12\kappa_B {\cal I}_B^+, 
  \label{eq:Jbexp}
\end{equation}
respectively. The minus sign for the vector arises because its physical polarizations are spacelike. The number current $J_b^\mu$ is normalized to charge $+1$ for particles and $-1$ for antiparticles. It is $\bar\psi\gamma^\mu\psi$ for the fermion, $i\phi^\dagger\overleftrightarrow{\partial^\mu}\phi$ for the scalar and $J_B^\mu = i (B^{\dagger \mu\nu} B_\nu - B_\nu^\dagger B^{\mu\nu})$ for the vector, with $B^{\mu\nu} = \partial^\mu B^\nu - \partial^\nu B^\mu$. At zero momentum transfer the propagators reduce to the constants $1/m_S^2$ and $1/m_X^2$, so the DM enters only through $\langle J_b\rangle$ and $\langle J_b^\mu\rangle$. The scalar shifts the neutrino mass matrix~\cite{Babu:2019iml}, while the vector gives an additive potential~\cite{Nieves:2018vxl,Salla:2022dxc},
\begin{equation}
  \delta M_\nu = -\frac{y_S}{m_S^2}\,\langle J_b\rangle,
  \qquad
  V_\nu^{\rm DM} = \frac{G_\nu g_b}{m_X^2}
  \left(\langle J_b^0\rangle - \hat k\cdot\langle\vec J_b\rangle\right),
  \label{eq:tresult}
\end{equation}
with $\hat k = \vec k/|\vec k|$ the neutrino direction. In the DM rest frame $\langle\vec J_b\rangle = 0$ and $\langle J_b^0\rangle = n_b - \bar n_b$, so the vector potential vanishes when particles and antiparticles are equally abundant. For antineutrinos it changes its sign and $G_\nu$ becomes $G_\nu^*$.


\bibliographystyle{JHEP}
\bibliography{main}
\end{document}